\RequirePackage{iftex}
\ifpdf
\else
  \PassOptionsToPackage{dvipdfmx}{graphicx}
  \PassOptionsToPackage{dvipdfmx}{xcolor}
  \PassOptionsToPackage{dvipdfmx}{hyperref}
\fi
\documentclass[modern]{aastex701}

\usepackage{amsmath,amssymb,bm}
\usepackage{graphicx}
\graphicspath{{figures_apj/}}

\shorttitle{Gravity- and Shear-Driven Disk Turbulence}
\shortauthors{Wada}

\begin{document}

\title{Gravity- and Shear-Driven Turbulence in Multiphase Galactic Disks: Fluid Reynolds Stress and Bidirectional Cross-Scale Coupling}

\author[0000-0002-8779-8486]{Keiichi Wada}
\affiliation{Graduate School of Science and Engineering, Kagoshima University, 1-21-35 Korimoto, Kagoshima 890-0065, Japan}
\affiliation{Research Center for Space and Cosmic Evolution, Ehime University, 2-5 Bunkyo-cho, Matsuyama 790-8577, Japan}
\affiliation{Faculty of Science, Hokkaido University, Kita 10 Nishi 8, Kita-ku, Sapporo 060-0810, Japan}
\email[show]{wada@astrophysics.jp}

\begin{abstract}
What sustains supersonic turbulence in galactic gas disks remains unsettled.
We present three-dimensional global hydrodynamic simulations of a self-gravitating gas disk (radius $\sim 2\ \mathrm{kpc}$) with radiative cooling and heating that produce a multiphase medium, rather than a shearing box or a prescribed cooling time, and without star formation or stellar feedback, at grid spacings down to $1\ \mathrm{pc}$.
Thermal and gravitational instabilities produce a locally unstable but globally stable disk (effective Toomre $Q_{\mathrm{eff}} > 1$), in which supersonic non-circular motions ($\sigma_R \simeq 21$, $\sigma_z \simeq 10\ \mathrm{km\ s^{-1}}$) persist for tens of Myr.
At $1\ \mathrm{pc}$ resolution, the velocity power spectrum is close to a power law from $\sim 1\ \mathrm{kpc}$ to $\sim 50\ \mathrm{pc}$ with a slope near $-1.2$.
This confirms earlier two-dimensional global models in three dimensions.
The fluid Reynolds stress extracts energy from differential rotation, at $\sim 15\%$ of the rotational kinetic energy per orbit.
The gravitational stress is locally as large, but its sign differs from clump to clump and cancels over the disk, unlike in slowly cooling disks.
Self-gravity is essential: when it is replaced by a fixed axisymmetric field, turbulence decays.
Gravitational scattering by clumps plausibly keeps the velocity dispersion anisotropic, so shear keeps generating Reynolds stress; the direct gravitational work largely cancels, so its net sign is unsettled.
Across $200\ \mathrm{pc}$, the shear part of the kinetic energy flux runs to smaller scales, whereas smaller-scale motions generate most of the Reynolds stress and add positive stress to larger scales.
Galactic rotation and self-gravity alone can sustain a turbulent multiphase disk.
\end{abstract}

\section{Introduction}\label{sec:intro}

\subsection{Supersonic Non-Circular Motions in Multiphase Galactic Disks and the Limits of Stellar-Feedback Driving}\label{sec:intro_obs}

The interstellar medium (ISM) of spiral and dwarf galaxies shows nonthermal velocity dispersions that exceed the thermal sound speed in \ion{H}{1}, CO, and $\mathrm{H}\alpha$ line observations.
The velocity dispersion is $\sigma \approx 8\text{--}25\ \mathrm{km\ s^{-1}}$ in nearby disk galaxies and reaches $20\text{--}80\ \mathrm{km\ s^{-1}}$ in star-forming disks at high redshift \citep{Tamburro2009, Girard2021, Rizzo2024}.
In the Milky Way and the Large and Small Magellanic Clouds, the power spectrum of the emission intensity is a power law, which extends from about $20\ \mathrm{pc}$ to $1\ \mathrm{kpc}$ in the Large Magellanic Cloud \citep{ElmegreenScalo2004},
which suggests that the ISM of galactic disks is turbulent over a wide dynamic range.
Interstellar turbulence is responsible for angular momentum transport and radial mass transport through the Reynolds stress $T_{R\phi}^{\mathrm{Reyn}}$ and the gravitational (Newtonian) stress $T_{R\phi}^{\mathrm{grav}}$ \citep{LyndenBellKalnajs1972, SellwoodBalbus1999}; both are defined in Section~\ref{sec:sources_stress}.

However, the kinetic energy of supersonic turbulence is dissipated by shock compression and radiative cooling, so sustaining turbulent motions in galactic disks over long times requires a persistent energy source and a mechanism that converts that energy into turbulent motions \citep{MacLowKlessen2004}. Candidate sources discussed so far include stellar feedback from massive stars \citep{McKeeOstriker1977, JoungMacLow2006, KimOstriker2015}, as well as galactic differential rotation \citep{Fleck1981}, the magnetorotational instability \citep{SellwoodBalbus1999}, and gas self-gravity \citep{JogOstriker1988, WadaMeurerNorman2002, Agertz2009}. Even in outer \ion{H}{1} disks with little star formation and in low-mass spiral galaxies such as M33, $\sigma \approx 5\text{--}13\ \mathrm{km\ s^{-1}}$ is maintained \citep{Tamburro2009, Koch2018, Utomo2019}.
If the dissipation timescale is assumed to be constant, the local supernova injection rate cannot compensate for the dissipation in the outer disks \citep{Tamburro2009, Koch2018, Utomo2019}. The magnetorotational instability has been suggested as the energy source there \citep{Tamburro2009}, but in M33 it also falls short of the required energy \citep{Koch2018, Utomo2019}. In addition, three-dimensional stratified-box simulations show that, at gas surface densities $\Sigma_{\mathrm{gas}} \gtrsim 20\ M_\odot\ \mathrm{pc}^{-2}$, stellar feedback alone cannot reduce the star formation rate to the observed level, which suggests that additional turbulent driving from larger scales, acting in the plane of the disk, may be needed \citep{Brucy2020, Brucy2023}. 

At cloud scales of about $100\ \mathrm{pc}$, the surface density, line width, and internal pressure of molecular gas in nearby star-forming galaxies vary systematically with the kpc-scale environment, and the line width follows the surface density as expected for gas with comparable kinetic and self-gravitational energies \citep{SchinnererLeroy2024}. In M83, the CO velocity dispersion measured at a resolution of $40\ \mathrm{pc}$, which resolves individual clouds, decreases with galactocentric radius \citep{Koda2023}. Observations of M51, the Milky Way, and M83 have led to the conclusion that the evolution of molecular clouds and of the bulk molecular gas is driven by galactic dynamics rather than regulated by stellar feedback \citep{Koda2009, Koda2016, Koda2025}; in M83, the physical state of the gas changes from the interarm regions to the bar and spiral arms even where no stars form \citep{Koda2025}. The relative roles of stellar feedback and of such dynamical driving, which is a fundamental property of a galactic gas disk and is present even without stellar feedback, are a subject of recent debate \citep[e.g.,][]{Brucy2020, Brucy2023}. It is difficult, however, to identify the energy source of the turbulent motions from observations alone, and how such in-plane driving is generated and maintained in global galactic disks without stellar feedback remains unclear.

\subsection{Earlier Two-Dimensional Studies, the Criticisms of MK04, and Open Issues in Previous Three-Dimensional Models}\label{sec:intro_mk04}

\citet{WadaNorman1999} and \citet{WadaMeurerNorman2002} performed nonlinear simulations of two-dimensional global multiphase gas disks without stellar feedback \citep[see][for models with stellar feedback]{WadaNorman2001}. They showed that thermal instability and gravitational instability spontaneously form a multiphase medium consisting of cold, dense structures and hot, low-density cavities, and that a broadband continuous velocity power spectrum and a quasi-steady effective $Q_{\mathrm{eff}} > 1$ are maintained.
Here, $Q_{\mathrm{eff}}$ is an effective stability parameter for multiphase disks that extends the Toomre stability parameter \citep{Toomre1964} (see Section~\ref{sec:evol_q}). These results show that turbulent, supersonic non-circular motions arise naturally in a galactic gas disk that contains locally unstable structures but is globally in a dynamically quasi-steady state. Three-dimensional simulations also showed that in such a multiphase turbulent gas the density distribution function becomes approximately log-normal, and that the mass fraction of dense gas and the star formation rate are regulated \citep{WadaNorman2007}.

Regarding this picture of gravity-driven turbulence, \citet{MacLowKlessen2004} (hereafter MK04; their Section~VI.C.2 and Equations~(42)--(44) and (46)) raised three criticisms: (i) a positive correlation of the gravitational stress $T_{R\phi}^{\mathrm{grav}}$, which is needed to extract energy from differential rotation, has not been demonstrated; (ii) for parameters typical of the Milky Way, the energy input estimated from the gravitational stress falls short of the dissipation rate of the turbulence; and (iii), in view also of the criticism of two-dimensional models by \citet{SanchezSalcedo2001}, the results may be distorted by the omission of the stellar component and by the artificial support of dense structures that cannot collapse below the grid scale. Criticism (ii) rests on MHD numerical experiments showing that turbulence in a non-rotating, uniform, isothermal periodic box decays rapidly with or without a magnetic field \citep{MacLow1998, StoneOstrikerGammie1998}, and on a calibration of the dissipation rate from driven simulations \citep{MacLow1999}. These give the following estimates of the dissipation rate and the dissipation timescale $\tau_d$:
\begin{equation}
  \dot{e}_{\mathrm{diss}} \simeq -\frac{1}{2}\frac{\rho\sigma^3}{L_d}, \qquad
  \tau_d \equiv \frac{e_{\mathrm{kin}}}{|\dot{e}_{\mathrm{diss}}|} \simeq \frac{L_d}{\sigma},
  \label{eq:mk04_diss}
\end{equation}
where $\sigma$ is the three-dimensional rms velocity, $L_d$ is the driving scale of the turbulence, and $e_{\mathrm{kin}}$ is the kinetic energy density.

Later numerical studies examined turbulence driven by self-gravity and shear and the formation of bound clouds at $Q_g \lesssim 1.4$ in two-dimensional isothermal local disk models of stars and gas \citep{KimOstriker2007}. Other studies followed the formation of multiphase structure in three-dimensional global disks \citep{WadaNorman2007, Agertz2009}, analyzed three-dimensional turbulence spectra with a barotropic equation of state \citep{Bournaud2010}, compared runs with and without feedback \citep{Goldbaum2015, Goldbaum2016}, and investigated the turbulent cascade in isothermal disks \citep{Fensch2023}. However, for three-dimensional global disks without stellar feedback that become multiphase through radiative cooling and heating, it is not understood at which wavelengths the turbulent power first develops, how the spectral slope changes with scale, or which process supplies the energy that sustains the motions. Three issues in particular remained in the earlier theoretical studies.

First, for non-fragmenting gravitoturbulence with slow single-phase $\beta$ cooling ($\beta \equiv t_{\mathrm{cool}}\Omega > 3 $) \citep{Gammie2001}, three-dimensional simulations with $\beta \approx 10\text{--}100$ showed that the gravitational stress of spiral waves exceeds the fluid stress \citep{ShiChiang2014, Riols2017, BethuneLatterKley2021, ZierSpringel2023}. In contrast, for three-dimensional multiphase disks with $\beta \ll 1$, which are subject to thermal instability \citep{Field1965, Wolfire1995, KoyamaInutsuka2002} and fragment into compact dense clumps, the relative roles of $T_{R\phi}^{\mathrm{grav}}$ and the fluid Reynolds stress $T_{R\phi}^{\mathrm{Reyn}}$ have not been measured quantitatively. Second, one-dimensional axisymmetric viscous-inflow models \citep{KrumholzBurkert2010, Forbes2014}
and the model that adds star formation feedback to them
 \citep{Krumholz2018} attributed the gravitational maintenance of turbulence to a large-scale inward mass flow $\dot{M}$. These analyses adopt azimuthal averaging and a steady potential, and therefore do not explicitly include the direct work $-\rho\boldsymbol{v}\cdot\nabla\Phi_{\mathrm{non}}$ done by the non-axisymmetric self-gravitational potential $\Phi_{\mathrm{non}}$. Third, the existence or slope of a power-law spectrum alone determines neither the presence of a cascade nor the direction of the kinetic-energy flux and of the supply of Reynolds stress (defined in Section~\ref{sec:scales_bidirectional}).
In supersonic fluids, shock discontinuities alone can produce $E(k) \propto k^{-2}$ \citep{MacLow1998, MacLow1999}.
Indeed, simulations of isothermal supersonic turbulence yield velocity spectra close to $k^{-2}$ regardless of how the driving is applied \citep{Federrath2013, Beattie2025}.
Furthermore, in disks that fragment into clumps, kinetic energy can be dissipated through gravitational scattering and inelastic encounters between clumps, and it has therefore been pointed out that a cascade between scales has not yet been identified \citep{SanchezSalcedo2001}.

\subsection{Approach of This Study and the Seven Questions Addressed}\label{sec:intro_approach}

In light of these earlier studies, we take the following approach in this paper. First, we solve the whole kpc-scale disk in three dimensions and follow its time evolution up to a quasi-steady state with an Eulerian grid spacing of $4\ \mathrm{pc}$. Over shorter time intervals, we refine the grid spacing further to $2\ \mathrm{pc}$ and $1\ \mathrm{pc}$. This allows us to resolve the structure of the velocity field over a wide dynamic range.

Second, we do not assume an isothermal or barotropic relation. Instead, we solve the ideal-gas ($\gamma = 5/3$) energy equation in a time-dependent manner, including radiative cooling over $20$--$10^8\ \mathrm{K}$ and photoelectric heating and cosmic-ray heating. The multiphase structure arises within the calculation from thermal instability and self-gravity. The external potential is a fixed axisymmetric field, and the radiative cooling uses a solar-metallicity cooling function.

Third, we directly measure the gains and losses of energy in three ways: 1) budgets of stress and energy from volume integrals, 2) budgets at each scale coarse-grained with filter width $\ell$, and 3) three-dimensional tracer particles that follow the work done by gravity along fluid elements. In addition, we test whether the non-circular motions and the production of Reynolds stress persist in a control run in which the self-gravity is replaced by its fixed axisymmetric component. We include no stellar feedback, so as to isolate what gravity and rotation alone can do.

The rest of this paper is organized as follows. After describing the numerical methods and models in Section~\ref{sec:methods}, the following sections answer the seven questions below in turn.
\begin{enumerate}
  \item \textbf{Maintenance of multiphase structure and non-circular motions} (Section~\ref{sec:evolution}): In a three-dimensional disk without stellar feedback, are the multiphase structure and the supersonic non-circular motions maintained in a quasi-steady state? Do the results of two-dimensional simulations \citep{WadaNorman1999, WadaMeurerNorman2002} also hold in three dimensions?
  \item \textbf{Velocity spectrum} (Section~\ref{sec:velocity}): Over what range of scales is the velocity spectrum of the non-circular motions a power law, and what is its slope? How far does the power law extend when the grid spacing is refined to $1\ \mathrm{pc}$?
  \item \textbf{The stress that extracts energy from shear} (Sections~\ref{sec:sources_stress} and \ref{sec:sources_production}): Regarding criticism (i) of MK04, which stress extracts energy from differential rotation: the gravitational stress or the fluid Reynolds stress? Why is the Reynolds stress positive?
  \item \textbf{Direct work by non-axisymmetric self-gravity} (Sections~\ref{sec:sources_gravity} and \ref{sec:sources_gravity_tracers}): How much work does the non-axisymmetric self-gravity do directly on the flow? Is the turbulence maintained when the non-axisymmetric component of the self-gravity is removed?
  \item \textbf{Transport between scales} (Section~\ref{sec:scales_bidirectional}): In which direction are kinetic energy and Reynolds stress transported between scales? Does the power-law spectrum represent a cascade? How much kinetic energy is transferred across the resolved scales, a quantity that \citet{SanchezSalcedo2001} noted had not been measured in the earlier models?
  \item \textbf{Numerical constraints} (Section~\ref{sec:scales_convergence_summary}, Appendix~\ref{app:jeans}): Regarding criticism (iii) of MK04, do the Jeans floor in the dense clumps and the finite resolution change the answers above?
  \item \textbf{The MK04 dissipation-rate expression} (Section~\ref{sec:scales_mk04_failure}): Regarding criticism (ii) of MK04, over what range of scales does Equation~(\ref{eq:mk04_diss}) agree with the measurements? Can a single driving scale represent the turbulence?
\end{enumerate}

\section{Numerical Methods and Models}\label{sec:methods}

\subsection{Governing Equations, Multiphase Thermodynamics, and Background Rotation}\label{sec:methods_eq}

We use a three-dimensional finite-volume hydrodynamics code in conservative form on Cartesian coordinates $(x, y, z)$, which is extended from the public code \texttt{Athena++} \citep[version 24.0;][]{Stone2020}.
We solve the following equations in a fixed axisymmetric external gravitational potential $\Phi_{\mathrm{ext}}(R, z)$, where $R \equiv \sqrt{x^2 + y^2}$, and the self-gravitational potential of the gas $\Phi_{\mathrm{sg}}(\boldsymbol{x}, t)$:
\begin{align}
  \frac{\partial \rho}{\partial t} + \nabla\cdot(\rho\boldsymbol{v}) &= 0, \label{eq:continuity} \\
  \frac{\partial (\rho\boldsymbol{v})}{\partial t} + \nabla\cdot\left(\rho\boldsymbol{v}\boldsymbol{v} + P\mathsf{I}\right) &= -\rho\nabla(\Phi_{\mathrm{ext}} + \Phi_{\mathrm{sg}}), \label{eq:momentum} \\
  \frac{\partial E}{\partial t} + \nabla\cdot\left[(E + P)\boldsymbol{v}\right] &= -\rho\boldsymbol{v}\cdot\nabla(\Phi_{\mathrm{ext}} + \Phi_{\mathrm{sg}}) + n_{\mathrm{H}}\Gamma - n_{\mathrm{H}}^2\Lambda(T), \label{eq:energy} \\
  \nabla^2 \Phi_{\mathrm{sg}} &= 4\pi G\rho. \label{eq:poisson}
\end{align}
Here $E \equiv P/(\gamma - 1) + \frac{1}{2}\rho v^2$ is the total energy density, and we adopt a ratio of specific heats $\gamma = 5/3$, a mean molecular weight $\mu = 1.27$, and a hydrogen number density $n_{\mathrm{H}} = \rho/(1.4\,m_{\mathrm{H}})$.
We use second-order piecewise linear reconstruction, the HLLC Riemann solver, and third-order Runge--Kutta time integration.
The Poisson equation is solved at every substep with the multigrid method \citep{TomidaStone2023}.
The boundary condition for the self-gravity is an isolated boundary based on a multipole expansion up to $l_{\max} = 4$.
The boundary condition for the fluid is a diode boundary, which allows outflow and forbids inflow.

\begin{figure*}[htbp]
\centering
\includegraphics[width=0.98\textwidth]{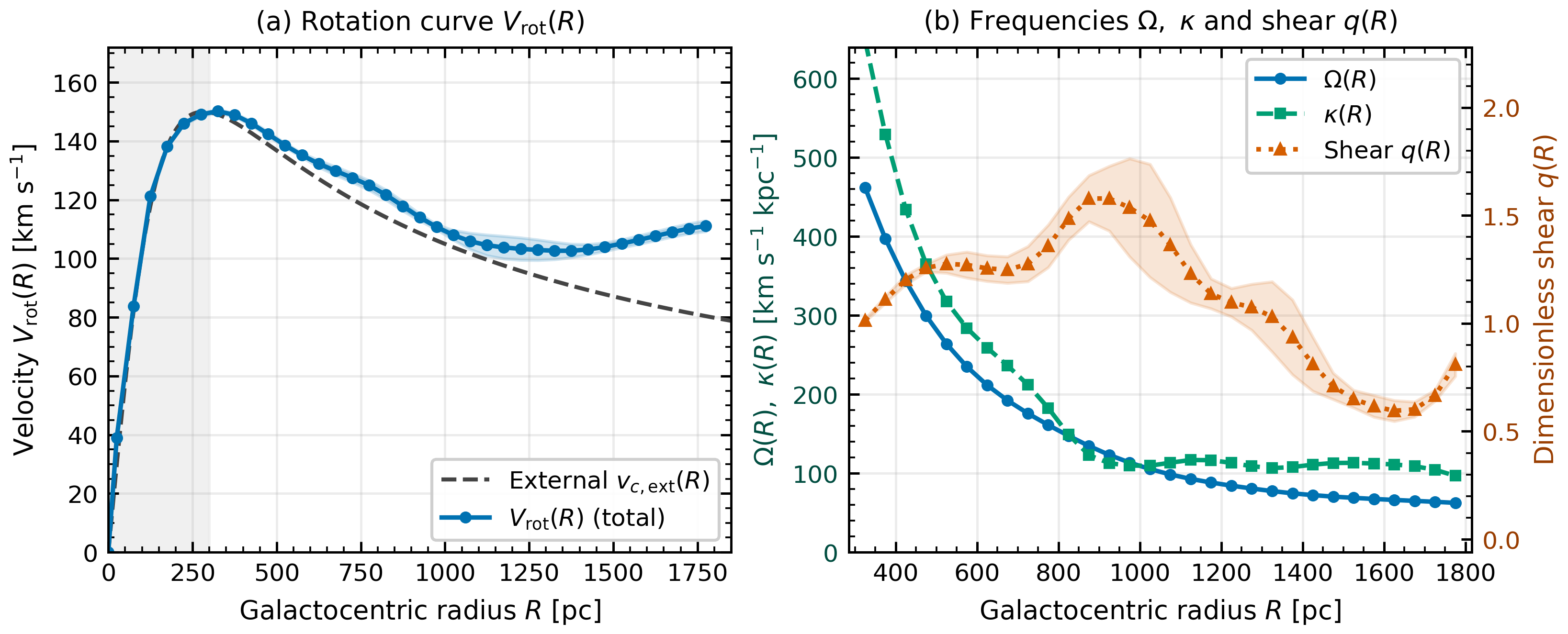}
\caption{Background rotation in the main $4\ \mathrm{pc}$ run (\texttt{R4}). The curves are averages over the 21 outputs in the main analysis interval $t = 41.0\text{--}82.0\ \mathrm{Myr}$ in radial bins of width $\Delta R = 50\ \mathrm{pc}$. The light bands show the standard error of the time average ($\pm 1\,\mathrm{SE}$), estimated from the variation among the 21 outputs. (a) Circular velocity in the midplane for the external potential alone, $v_{c,\mathrm{ext}}(R)$ (black dashed line), and mass-weighted mean rotation velocity including the gas self-gravity, $V_{\mathrm{rot}}(R)$ (blue solid line with circles). The gray shading marks the excluded central region $R < 300\ \mathrm{pc}$; the curve at $R < 200\ \mathrm{pc}$ is taken from the time average of the high-cadence reference run \texttt{R4-hi}. (b) Angular velocity $\Omega(R)$ (blue solid line with circles, left axis), epicyclic frequency $\kappa(R)$ (green dashed line with squares, left axis), and dimensionless shear rate $q(R) \equiv -\mathrm{d}\ln\Omega/\mathrm{d}\ln R$ (orange dotted line with triangles, right axis) in the main analysis region.\label{fig:methods_rotation_profile}}
\end{figure*}

The external gravitational potential $\Phi_{\mathrm{ext}}(R, z)$ is the sum of a spherical potential with a core and a vertical potential of the stellar disk:
\begin{equation}
  \Phi_{\mathrm{ext}}(R, z) = -\left(\frac{27}{4}\right)^{1/2}\frac{v_{\max}^2 a}{\sqrt{R^2 + z^2 + a^2}} + 4\pi G\rho_\star z_\star^2 \ln\cosh\left(\frac{z}{z_\star}\right),
  \label{eq:phi_ext}
\end{equation}
with $v_{\max} = 150\ \mathrm{km\ s^{-1}}$, $a = 200\ \mathrm{pc}$, $\rho_\star = 1.0\ M_\odot\ \mathrm{pc}^{-3}$, and $z_\star = 100\ \mathrm{pc}$.
In the midplane, the first term reduces to the potential used in the two-dimensional models of \citet{WadaNorman2001} and \citet{WadaMeurerNorman2002}.
The second term is added in this work.
The circular velocity in the midplane for the external potential, $v_{c,\mathrm{ext}}(R)$, reaches its maximum at $R = \sqrt{2}\,a \simeq 283\ \mathrm{pc}$.
For the analysis we use the region $300 \le R < 1800\ \mathrm{pc}$ and $|z| < 256\ \mathrm{pc}$ (the main analysis region), which leaves out the central part, where the rotation is close to rigid-body rotation, and the neighborhood of the outer edge of the initial disk, $R_{\mathrm{disk}} = 2000\ \mathrm{pc}$.
Figure~\ref{fig:methods_rotation_profile} shows the rotation velocity $V_{\mathrm{rot}}(R) = R\Omega(R)$, the angular velocity $\Omega(R)$, the epicyclic frequency $\kappa(R)$, and the dimensionless shear rate $q(R) \equiv -\mathrm{d}\ln\Omega/\mathrm{d}\ln R$, averaged over the main analysis interval $t = 41.0\text{--}82.0\ \mathrm{Myr}$ of the main $4\ \mathrm{pc}$ run \texttt{R4}.

For radiative cooling, we use a tabulated cooling function $\Lambda(T_g)$ of the gas temperature $T_g$ for solar metallicity over $20 \le T_g \le 10^8\ \mathrm{K}$ \citep{WadaPapadopoulosSpaans2009}.
We do not solve a non-equilibrium chemical network; the time-dependent internal energy equation is integrated with a subcycled implicit method.
The heating rate $\Gamma = \Gamma_{\mathrm{PE}} + \Gamma_{\mathrm{CR}}$ is a simplified model.
The photoelectric term is based on the coefficient of dust photoelectric heating and the low-temperature efficiency $\varepsilon = 0.05$ of \citet{Wolfire1995}.
It assumes a spatially uniform incident far-ultraviolet (FUV) radiation field $G_0 = 1.0$ in Habing units, which is attenuated by the column density of the local cell, $N_{\mathrm{H}} = n_{\mathrm{H}}\Delta x$, and the term is switched off at $T_g > 10^4\ \mathrm{K}$.
The cosmic-ray term has a constant heating rate.
The two terms are
\begin{equation}
  \Gamma_{\mathrm{PE}} = 1.0\times 10^{-24}\,\varepsilon\,G_0 \exp(-\sigma_{\mathrm{FUV}} N_{\mathrm{H}})\ \mathrm{erg\ s^{-1}} \quad (T_g \le 10^4\ \mathrm{K}), \qquad
  \Gamma_{\mathrm{CR}} = \zeta_{\mathrm{CR}}\,\Delta Q,
  \label{eq:heating}
\end{equation}
where $\Gamma_{\mathrm{PE}} = 0$ at $T_g > 10^4\ \mathrm{K}$.
We set $\sigma_{\mathrm{FUV}} = 10^{-21}\ \mathrm{cm^2}$, $\zeta_{\mathrm{CR}} = 10^{-16}\ \mathrm{s^{-1}}$, and $\Delta Q = 10\ \mathrm{eV}$; these are parameters of our model.
We include neither stellar feedback nor the consumption of gas by star formation.
To avoid artificial gravitational fragmentation, we satisfy the Jeans condition of \citet{Truelove1997} with $N_{\mathrm{J}} = 4$ cells per Jeans length. For this purpose we impose, in addition to a minimum temperature $T_{\mathrm{min}} = 20\ \mathrm{K}$, the pressure floor
\begin{equation}
  P \ge P_{\mathrm{J}}(\rho, \Delta x) \equiv \frac{N_{\mathrm{J}}^2 G\rho^2 \Delta x^2}{\pi}.
  \label{eq:jeans_floor}
\end{equation}
We recorded two quantities and examine them in Appendix~\ref{app:jeans}.
The first is the heat injected by the floor.
The second is the difference between the cell-centered product of velocity and gravity, $\sum \rho\bm{v}\cdot\bm{g}_{\mathrm{sg}}\,\Delta V$ (where $\bm{g}_{\mathrm{sg}} = -\nabla\Phi_{\mathrm{sg}}$), and the rate of decrease of the gravitational energy computed from the mass fluxes at the cell interfaces; this difference is an apparent work that has no counterpart in the interface mass fluxes.

The code units are $1\ \mathrm{pc}$ for length, $1\ \mathrm{km\ s^{-1}}$ for velocity, and $1\ M_\odot$ for mass, in which the gravitational constant is $G = 4.3009\times 10^{-3}\ \mathrm{pc}\ (\mathrm{km\ s^{-1}})^2\ M_\odot^{-1}$.
The time unit of the code is $1\ \mathrm{pc}/(1\ \mathrm{km\ s^{-1}}) = 0.9778\ \mathrm{Myr}$; all times below are given in $\mathrm{Myr}$.
To keep the numbers in the tables and the text short, we express the disk-integrated rates of work, of energy change, and of stress change in units of $\dot{E}_0 \equiv 6.44\times 10^{39}\ \mathrm{erg\ s^{-1}}$.

\subsection{Simulation Runs}\label{sec:methods_runs}

\begin{deluxetable*}{>{\raggedright\arraybackslash}p{2.60cm}c>{\raggedright\arraybackslash}p{3.70cm}cc>{\raggedright\arraybackslash}p{3.90cm}}
\tabletypesize{\scriptsize}
\setlength{\tabcolsep}{2.8pt}
\tablecaption{Three-dimensional Runs and Their Roles in the Analysis\label{tab:models}}
\tablewidth{\textwidth}
\tablehead{
\colhead{Run} & \colhead{$\Delta x$} & \colhead{Self-gravity and initial state} & \colhead{Time span $t$ ($\mathrm{Myr}$)} & \colhead{$\Delta t_{\mathrm{out}}$ ($\mathrm{Myr}$)} & \colhead{Main role in the analysis (sections)}
}
\startdata
Main (\texttt{R4}) & $4\ \mathrm{pc}$ & Full self-gravity ($\Phi_{\mathrm{ext}} + \Phi_{\mathrm{sg}}$) & $0 \to 102.67$ & $2.05$ & Long-term evolution; growth history of the spectra (\S\ref{sec:evolution}--\ref{sec:scales}) \\
High-cadence reference (\texttt{R4-hi}) & $4\ \mathrm{pc}$ & Full self-gravity (branched from \texttt{R4} at $t_0 = 65.16\ \mathrm{Myr}$) & $65.16 \to 69.07$ & $0.244$ & Coarse-grained budgets that include time derivatives (\S\ref{sec:sources}--\ref{sec:discussion}) \\
Fixed axisymmetric control (\texttt{R4-axi}) & $4\ \mathrm{pc}$ & Fixed axisymmetric field $\bar{\Phi}_{\mathrm{sg}}(R,|z|)$ ($t_0 = 65.16\ \mathrm{Myr}$) & $65.16 \to 72.98$ & $0.244$ & Control without non-axisymmetric gravity; loss of clump confinement (\S\ref{sec:sources}--\ref{sec:scales}) \\
Synchronized $4\ \mathrm{pc}$ comparison (\texttt{R4-sync}) & $4\ \mathrm{pc}$ & Full self-gravity (branched from \texttt{R4} at $t_0 = 76.93\ \mathrm{Myr}$) & $76.93 \to 78.94$ & $0.49$ & Comparison with \texttt{R2} at the same times (\S\ref{sec:evolution}--\ref{sec:scales}, App.~\ref{app:jeans}) \\
$2\ \mathrm{pc}$ refined (\texttt{R2}) & $2\ \mathrm{pc}$ & Full self-gravity (refined from \texttt{R4} at $t_0 = 76.93\ \mathrm{Myr}$) & $76.93 \to 79.96$ & $0.49$ & Short-term refinement; budgets with masks (\S\ref{sec:evolution}--\ref{sec:scales}, App.~\ref{app:jeans}) \\
$1\ \mathrm{pc}$ refined (\texttt{R1}) & $1\ \mathrm{pc}$ & Full self-gravity (refined from \texttt{R2} at $t_0 = 78.89\ \mathrm{Myr}$) & $78.89 \to 80.13$ & $0.2\text{--}0.4$ & Phase diagram at $1\ \mathrm{pc}$; extension of the spectrum (\S\ref{sec:evolution}--\ref{sec:velocity}); stress budget, energy flux, and gravitational work (\S\ref{sec:sources_gravity}, \S\ref{sec:scales_convergence_summary}, App.~\ref{app:jeans}) \\
Particles, reference (\texttt{T4-full}) & $4\ \mathrm{pc}$ & Full self-gravity ($5.32\times 10^5$ particles) & $65.16 \to 69.07$ & $0.020$ & Work rate on gas outside clumps; fate of particles that leave dense gas (\S\ref{sec:sources_gravity_tracers}) \\
Particles, control (\texttt{T4-axi}) & $4\ \mathrm{pc}$ & Fixed axisymmetric field (same initial particles as \texttt{T4-full}) & $65.16 \to 69.07$ & $0.020$ & Control for the work rate on particles and for particles that leave dense gas (\S\ref{sec:sources_gravity_tracers}) \\
Late particles (\texttt{T4-late}) & $4\ \mathrm{pc}$ & Full self-gravity ($5.14\times 10^5$ particles) & $76.93 \to 78.89$ & $0.020$ & Late-time check of the statistics of particles that leave dense gas (\S\ref{sec:sources_gravity_tracers}) \\
\enddata
\tablecomments{All runs are three-dimensional and hydrodynamic. \texttt{R4-sync} has outputs at the four times of \texttt{R2} used for the budgets ($t = 77.51\text{--}78.89\ \mathrm{Myr}$) and a last output at $78.94\ \mathrm{Myr}$ used for Figures~\ref{fig:res_4_2_1pc_maps} and \ref{fig:phase_diagram_3d_1pc}.}
\end{deluxetable*}

Table~\ref{tab:models} lists all the runs used in this study.
We apply static mesh refinement (SMR) to a computational box of side $8192\ \mathrm{pc}$ with a coarsest cell size of $64\ \mathrm{pc}$.
In the $4\ \mathrm{pc}$ runs, the region $|x|,|y| \le 2048\ \mathrm{pc}$, $|z| \le 64\ \mathrm{pc}$ is resolved with $\Delta x = 4\ \mathrm{pc}$, and $|z| \le 256\ \mathrm{pc}$ with $8\ \mathrm{pc}$.
The initial gas disk is in rotational equilibrium.
Its surface density has an exponential scale length of $1\ \mathrm{kpc}$, a central smoothing radius of $100\ \mathrm{pc}$, and an outer truncation radius $R_{\mathrm{disk}} = 2000\ \mathrm{pc}$; the total gas mass is $1.2\times 10^9\ M_\odot$, a fraction $f_{\mathrm{gas}} \simeq 0.2\text{--}0.3$ of the dynamical mass; its initial temperature is $8000\ \mathrm{K}$, and its vertical profile is a Gaussian with a scale height of $30\ \mathrm{pc}$.
The disk is surrounded by a tenuous hot halo with $n_{\mathrm{H}} = 10^{-3}\ \mathrm{cm^{-3}}$ and $T_g = 10^6\ \mathrm{K}$, and the run starts from random density perturbations of $1\%$.
We use three sets of runs, which differ in spatial resolution and time span, for different purposes.

First, the long main $4\ \mathrm{pc}$ run \texttt{R4}, which covers about $103\ \mathrm{Myr}$, is the primary data set for following the long-term evolution of the multiphase structure and the spectra.
As the main analysis interval we take $t = 41.0\text{--}82.0\ \mathrm{Myr}$ (a span of about $41\ \mathrm{Myr}$), which precedes the time when the outer gas approaches the horizontal SMR boundary at $2\ \mathrm{kpc}$ (Section~\ref{sec:disc_limitations} gives the corresponding numbers of orbits).
In the first half of this interval, the velocity power at large scales (wavelengths of $500\text{--}1000\ \mathrm{pc}$) is still increasing, and the whole spectrum becomes quasi-steady only after about $64\ \mathrm{Myr}$ (Section~\ref{sec:velocity}).
In addition, we ran the high-cadence reference run \texttt{R4-hi} from $t_0 = 65.16\ \mathrm{Myr}$ with an output interval $\Delta t_{\mathrm{out}} = 0.244\ \mathrm{Myr}$, and we use all 15 saved outputs at $t = 65.65\text{--}69.07\ \mathrm{Myr}$ (a span of $3.42\ \mathrm{Myr}$).
With this cadence, the displacement by rotation between successive outputs is at most $35\ \mathrm{pc}$ even in the inner disk, which allows us to evaluate the time derivatives and the coarse-grained budgets.

Second, we ran the control run \texttt{R4-axi} to $t = 72.98\ \mathrm{Myr}$, in which the three-dimensional self-gravitational potential at the same $t_0 = 65.16\ \mathrm{Myr}$ is replaced by its azimuthal average, the fixed axisymmetric component $\bar{\Phi}_{\mathrm{sg}}(R, |z|)$.
In this fixed axisymmetric field, $g_\phi = 0$ and the mean radial gravitational force nearly agrees with that of the full self-gravity.
The non-axisymmetric self-gravity with $m \ge 1$ is thus removed while the centrifugal balance is kept. The side effects of this replacement are described in Section~\ref{sec:sources_gravity}.

Third, to examine the effects of the cell size and the Jeans floor, we refined \texttt{R4} at $t_0 = 76.93\ \mathrm{Myr}$ to $\Delta x = 2\ \mathrm{pc}$ in $|z| < 64\ \mathrm{pc}$ (\texttt{R2}), and ran a $4\ \mathrm{pc}$ comparison run with outputs at the same four times (\texttt{R4-sync}).
We further refined \texttt{R2} at $t_0 = 78.89\ \mathrm{Myr}$ to $\Delta x = 1\ \mathrm{pc}$ in $|z| < 32\ \mathrm{pc}$ (\texttt{R1}).
The time elapsed after the refinement is at most $3.0\ \mathrm{Myr}$ at $2\ \mathrm{pc}$ ($2.0\ \mathrm{Myr}$ for the outputs used in the budgets) and at most $1.2\ \mathrm{Myr}$ at $1\ \mathrm{pc}$, which is shorter than the crossing time at large scales (about $4\text{--}13\ \mathrm{Myr}$ at scales of $100\ \mathrm{pc}$ and larger).
These runs therefore do not show the long-term relaxation of the large-scale field.
The stress budget at $1\ \mathrm{pc}$ (Section~\ref{sec:scales_convergence_summary} and Appendix~\ref{app:jeans}) uses the three outputs at $t = 79.48$, $79.87$, and $80.13\ \mathrm{Myr}$, that is, $0.59$, $0.98$, and $1.24\ \mathrm{Myr}$ after the refinement.
To keep the time step tractable after the refinement, we limit the temperature and the speed of the gas in the refined runs: to $10^7\ \mathrm{K}$ and $1000\ \mathrm{km\ s^{-1}}$ in \texttt{R2} and in \texttt{R1} until $t = 79.30\ \mathrm{Myr}$, and to $5\times10^6\ \mathrm{K}$ and $500\ \mathrm{km\ s^{-1}}$ in \texttt{R1} afterward.\footnote{These limits act on a negligible amount of gas: in the last output of \texttt{R1}, the cells whose temperature or speed has reached the limit contain only $1.5\times10^{-12}$ of the gas mass in the main analysis region, and the terms of the stress budget computed without these cells differ by less than $10^{-9}\,\dot{E}_0$.}
They directly test the short-term changes of the small-scale dense structures, which respond on free-fall times of $0.4\ \mathrm{Myr}$ or less, and of the coarse-grained stress terms.

\subsection{Roles of the Eulerian Analysis and the Three-dimensional Lagrangian Particles}\label{sec:methods_diagnostics}

The analysis on the Eulerian grid captures the time variation of physical quantities at fixed positions.
However, it cannot follow, in a Lagrangian manner, how the formation and destruction of clumps and filaments are related to the low-density gas.
We therefore combine it with an analysis of three-dimensional Lagrangian tracer particles, which can follow the work done by gravity along fluid elements and the exchange of physical quantities between high-density and low-density regions.
For the energy and stress budgets of the whole main analysis region and for the power spectra, we use the Eulerian analysis, which covers all cells.

Hereafter, the errors attached to time averages are standard errors (SE) estimated from the variation among outputs and corrected for autocorrelation (the effective sample size is defined in Appendix~\ref{app:filtering_favre}).
These errors represent the uncertainty of the mean due to the variation in time within a single run.
They do not include the differences that would arise from other initial conditions of the disk or other arrangements of the large structures.
The statistics of the main analysis use the 21 outputs in the main analysis interval of the long run \texttt{R4} ($t = 41.0\text{--}82.0\ \mathrm{Myr}$) and the 15 outputs of the high-cadence run \texttt{R4-hi} ($t = 65.65\text{--}69.07\ \mathrm{Myr}$); the subset of the latter used for the budgets that include time derivatives is given in Appendix~\ref{app:filtering_favre}.

In the Eulerian analysis of the stresses and budgets in Sections~\ref{sec:sources}--\ref{sec:scales}, we use the non-circular velocity $\delta\boldsymbol{v}$, from which only the smoothed annular rotation velocity $V_{\mathrm{rot}}(R)$ is subtracted.
We combine two methods: Gaussian Favre filtering with filter widths $\ell = 50$, $100$, and $200\ \mathrm{pc}$ (Appendix~\ref{app:filtering_favre}), and subtraction of a local linear velocity field in patches of side $L = 200\ \mathrm{pc}$, which we use only to estimate the share of the non-circular kinetic energy in motions within the patches ($46\%$; Appendix~\ref{app:filtering_patches}).

For the velocity power spectrum $E(k)$ in Section~\ref{sec:velocity}, we use a different velocity field: we start from the mass-weighted vertical mean in-plane velocity and subtract the annular mass-weighted means of both the azimuthal and the radial velocity, taken in annuli of width $\Delta R = \Delta x$.
This gives the residual in-plane velocity $\boldsymbol{U}_{\mathrm{mass}}$.
Our reference definition is unweighted: no factor $\sqrt{\Sigma}$ is applied in the horizontal Fourier transform.
The spectrum is normalized as $\int E(k)\,\mathrm{d}k = \frac{1}{2}\langle|\boldsymbol{U}_{\mathrm{mass}}|^2\rangle_W$ with the linear wavenumber $k = 1/\lambda$. Here $W(R)$ is a radial window function, a $\cos^2$ taper over $200\ \mathrm{pc}$ at each end of $300 \le R < 1800\ \mathrm{pc}$ and unity in between, and $\langle\ \rangle_W$ is the average over the region weighted by this window.

To measure the rate of work per unit mass done on individual fluid elements by gravity and pressure, and to find where fluid elements go after they leave dense gas, we follow passive tracer particles advected by the flow.
The particle velocities are obtained by cloud-in-cell (CIC) interpolation, and the particles are integrated with the second-order Heun method at every output interval $\Delta t_\mathrm{out} = 0.020\ \mathrm{Myr}$.
The saved particle tracks cover $t = 65.16\text{--}69.05\ \mathrm{Myr}$ (200 outputs) in \texttt{T4-full} and \texttt{T4-axi} and $76.93\text{--}78.88\ \mathrm{Myr}$ (101 outputs) in \texttt{T4-late}.
The particles are initially distributed in proportion to the gas mass.
The results for a distribution uniform in volume are described in Section~\ref{sec:sources_gravity_tracers}.

\section{Evolution toward a Quasi-Steady State and Multiphase Structure}\label{sec:evolution}

\subsection{Gravitational Stability of the Multiphase Disk and Long-term Trends}\label{sec:evol_q}

\begin{figure*}[htbp]
\centering
\includegraphics[height=0.77\textheight,keepaspectratio]{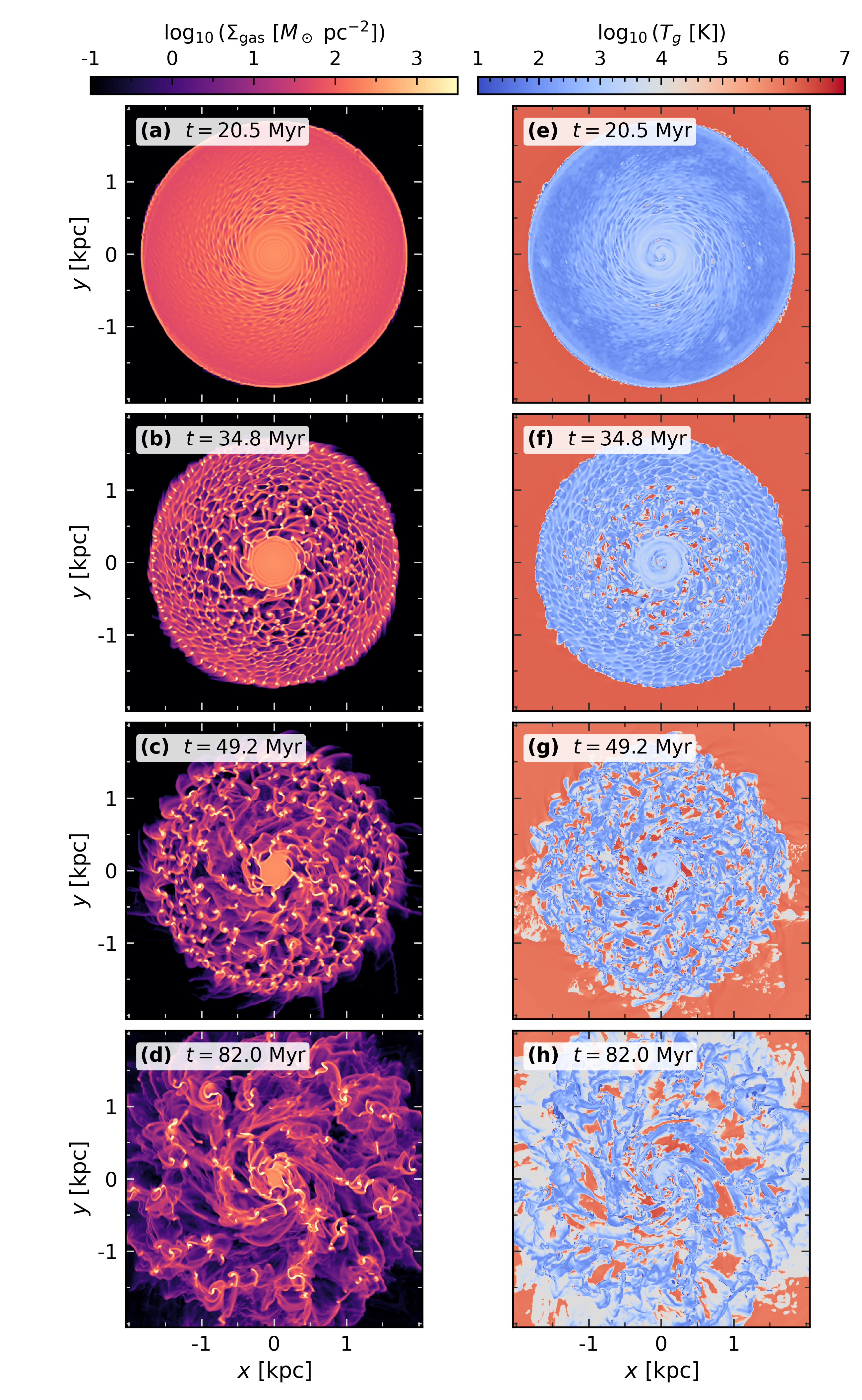}
\caption{Evolution of the main $4\ \mathrm{pc}$ run (\texttt{R4}; the disk rotates counterclockwise) at four times, from the formation stage through the development stage to the late stage ($t = 20.5$, $34.8$, $49.2$, and $82.0\ \mathrm{Myr}$ from top to bottom). Left column (a--d): gas surface density, $\log_{10}(\Sigma_{\mathrm{gas}}\ [M_\odot\ \mathrm{pc^{-2}}])$. Right column (e--h): gas temperature in the layer just above the midplane ($0 < z < 4\ \mathrm{pc}$), $\log_{10}(T_g\ [\mathrm{K}])$. Blue shows the cold dense phase, pale gray the warm phase with $T_g \sim 10^4\ \mathrm{K}$, and red the hot low-density cavities in the disk plane.\label{fig:evol4pc_sigma}\label{fig:evol4pc_T}}
\end{figure*}

Figure~\ref{fig:evol4pc_sigma} shows the evolution of the gas surface density $\Sigma_{\mathrm{gas}}$ and the gas temperature $T_g$ at the midplane in the main $4\ \mathrm{pc}$ run \texttt{R4}.
Once the initial cooling lowers the temperature to the order of $10^2\ \mathrm{K}$, thermal instability and gravitational instability grow, and fine spiral wakes with wavelengths of $\sim 100\ \mathrm{pc}$ appear by $t = 20.5\ \mathrm{Myr}$.
By $t = 34.8\ \mathrm{Myr}$, the intersections of the filaments have collapsed under gravity, and the gas is reorganized into many compact dense clumps and hot low-density cavities in the disk plane.
Throughout the main analysis interval $t = 41.0\text{--}82.0\ \mathrm{Myr}$, the disk keeps a multiphase structure in which time-dependent flocculent spiral arms, dense clumps, and low-density cavities coexist.
These features are similar to those in the two-dimensional calculations of \citet{WadaNorman1999} and in the three-dimensional calculations of \citet{WadaNorman2007} \citep[see][for two-dimensional models with stellar feedback]{WadaNorman2001}.

\begin{figure*}[htbp]
\centering
\includegraphics[width=0.96\textwidth]{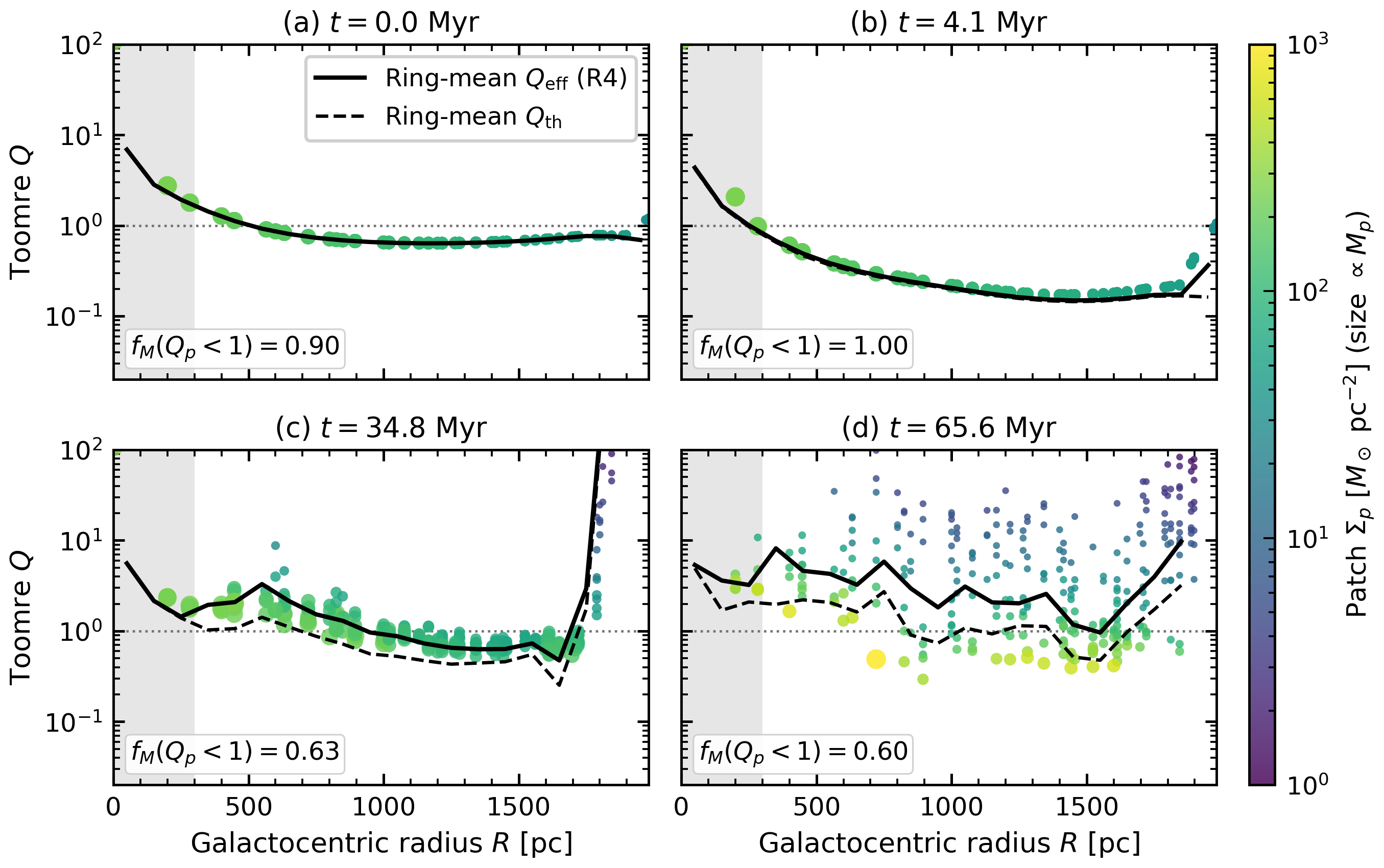}
\caption{Radial distribution of the Toomre $Q$ in the main $4\ \mathrm{pc}$ run (\texttt{R4}) at four representative times ($t = 0.0$, $4.1$, $34.8$, and $65.6\ \mathrm{Myr}$). The black solid line is $Q_{\mathrm{eff}}$ averaged in annuli of width $100\ \mathrm{pc}$, and the black dashed line is $Q_{\mathrm{th}}$, which includes only the thermal sound speed (Equation~(\ref{eq:q_eff})). The points show the local $Q_p$ (Equation~(\ref{eq:q_patch})) of each valid patch of side $200\ \mathrm{pc}$ ($\Sigma_p > 1\ M_\odot\ \mathrm{pc}^{-2}$ and $\kappa^2 > 0$). The color gives the surface density of the patch, $\Sigma_p$, and the area of the circle is proportional to the mass of the patch, $M_p$. The value $f_M(Q_p < 1)$ at the lower left of each panel is the mass fraction of the patches with $Q_p < 1$ among all valid patches whose centers lie in $300 \le R_p < 1800\ \mathrm{pc}$.\label{fig:q4pc_evolution}}
\end{figure*}

\begin{figure*}[htbp]
\centering
\includegraphics[width=0.98\textwidth]{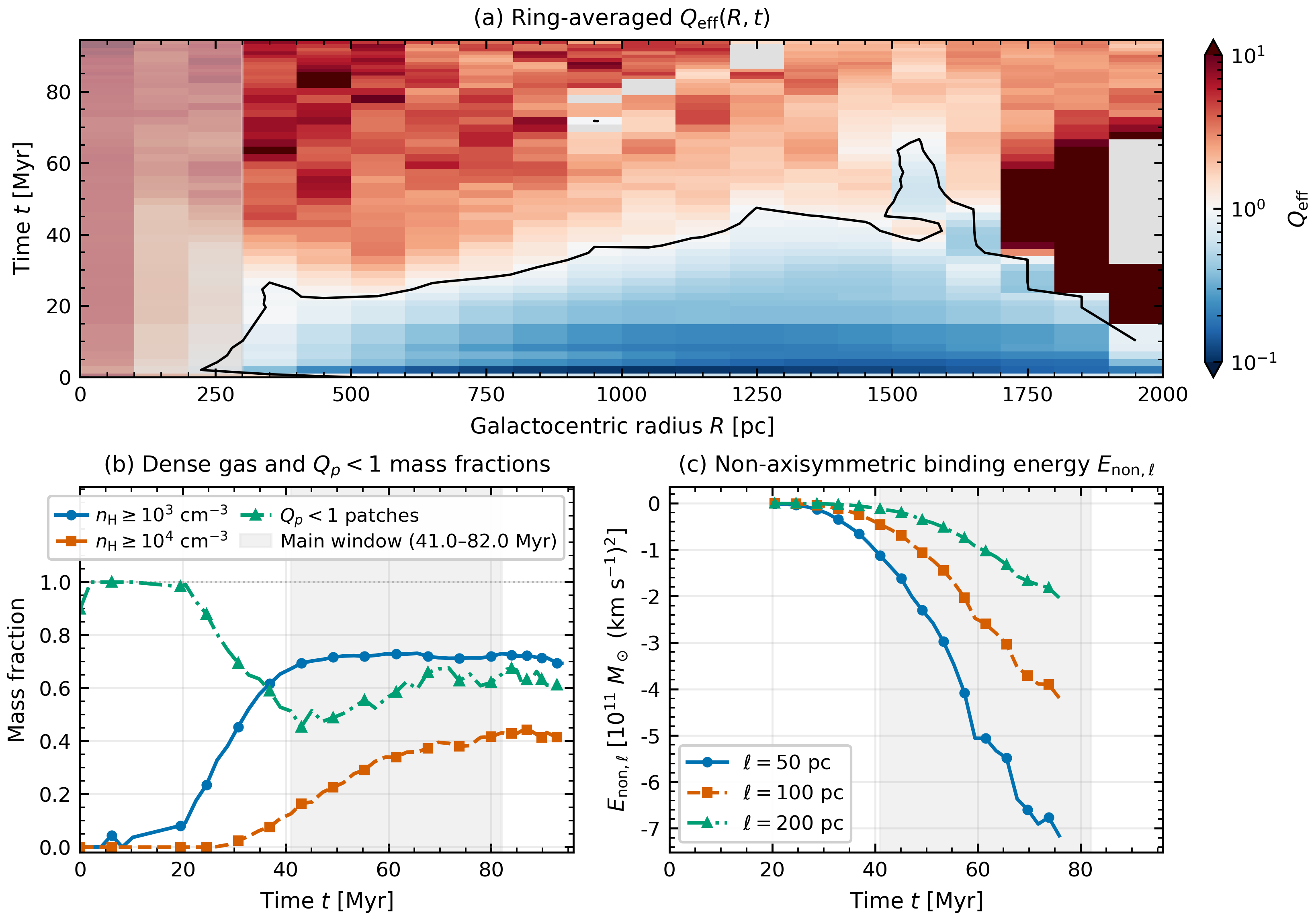}
\caption{Stability parameters and long-term trends in the main $4\ \mathrm{pc}$ run (\texttt{R4}). Panels (b) and (c) share the time axis $t = 0\text{--}96\ \mathrm{Myr}$; the data extend to $93.7\ \mathrm{Myr}$, and $E_{\mathrm{non},\ell}$ in panel (c) covers $20.5\text{--}75.8\ \mathrm{Myr}$. (a) Space-time diagram of $Q_{\mathrm{eff}}(R, t)$ averaged in annuli of width $100\ \mathrm{pc}$. The black solid line is the contour $Q_{\mathrm{eff}} = 1$, and $R < 300\ \mathrm{pc}$ is the excluded central region. (b) Mass fractions of dense gas ($n_{\mathrm{H}} \ge 10^3\ \mathrm{cm^{-3}}$) and of dense clumps ($n_{\mathrm{H}} \ge 10^4\ \mathrm{cm^{-3}}$) in the main analysis region ($300 \le R < 1800\ \mathrm{pc}$, $|z| < 256\ \mathrm{pc}$), relative to the total gas mass in the same region. Also shown is the mass fraction of the patches with $Q_p < 1$, relative to the total mass of the valid patches (side $200\ \mathrm{pc}$, $\Sigma_p > 1\ M_\odot\ \mathrm{pc}^{-2}$, $\kappa^2 > 0$) whose centers lie in $300 \le R_p < 1800\ \mathrm{pc}$. The gray band marks the main analysis interval $t = 41.0\text{--}82.0\ \mathrm{Myr}$. (c) Coarse-grained self-gravitational binding energy of the non-axisymmetric component, $E_{\mathrm{non},\ell}(t)$ (Equation~(\ref{eq:enon_ell})), for filter widths $\ell = 50$, $100$, and $200\ \mathrm{pc}$. It is computed from the non-axisymmetric density fluctuation smoothed with a Gaussian filter, using the Green's function for an isolated boundary.\label{fig:q4pc_summary}}
\end{figure*}

To place the evolution of our model in context, we first examine the gravitational stability of the disk (Figures~\ref{fig:q4pc_evolution} and \ref{fig:q4pc_summary}).

The Toomre stability parameter is usually computed from the azimuthal average in each annulus.
In a disk that has evolved nonlinearly into clumps and spiral arms (Figure~\ref{fig:evol4pc_sigma}), however, this average does not necessarily represent the local stability.
Because dense clumps and low-density cavities coexist in one annulus, the annular-mean surface density is much smaller than the surface density of the clumps and arms.
In addition, the velocity dispersion in an annulus includes the differences of the large-scale flow between distant places.
An annular-mean parameter above unity therefore does not mean that the disk is stable at that radius.

In this paper, we therefore use a local parameter computed in square patches of side $200\ \mathrm{pc}$, in addition to the annular-mean parameter.

The annular-mean parameters are defined in annuli of width $100\ \mathrm{pc}$ as
\begin{equation}
Q_{\mathrm{eff}} \equiv \frac{\kappa \sqrt{c_s^2 + \sigma_R^2}}{\pi G \Sigma_{\mathrm{gas}}}, \qquad
Q_{\mathrm{th}} \equiv \frac{\kappa c_s}{\pi G \Sigma_{\mathrm{gas}}},  \label{eq:q_eff}
\end{equation}
where $\kappa$ is the epicyclic frequency derived from the mean rotation curve, $\Sigma_{\mathrm{gas}}$ is the annular-mean gas surface density, and $c_s$ and $\sigma_R$ are the mass-weighted means of the thermal sound speed and the radial velocity dispersion in the annulus.
$Q_{\mathrm{th}}$ counts only the thermal pressure, and $Q_{\mathrm{eff}}$ also includes the support by non-circular motions.

The parameter of each patch is defined as
\begin{equation}
Q_p \equiv \frac{\kappa(R_p)\sqrt{c_{s,p}^2 + \sigma_p^2}}{\pi G \Sigma_p}, \qquad
\sigma_p^2 \equiv \frac{1}{2}\left[\mathrm{var}(u_x) + \mathrm{var}(u_y)\right],
\label{eq:q_patch}
\end{equation}
where $R_p$ is the galactocentric radius of the center of the patch, $\kappa(R_p)$ is the epicyclic frequency at that radius, $\Sigma_p$ is the mean gas surface density in the patch, and $c_{s,p}$ is the mass-weighted mean thermal sound speed in the patch.
The vector $\bm{u} = (u_x, u_y)$ is the in-plane velocity after subtraction of the annular-mean rotation velocity, and $\mathrm{var}(\cdot)$ is the mass-weighted variance in the patch.
The quantity $\sigma_p$ is the velocity dispersion per dimension in the patch and corresponds to $\sigma_R$ in Equation~(\ref{eq:q_eff}).
We use only the patches that satisfy $\Sigma_p > 1\ M_\odot\ \mathrm{pc}^{-2}$ and $\kappa^2(R_p) > 0$.

The annular-mean $Q_{\mathrm{eff}}$ falls below unity just after the initial cooling and then rises from the inner disk outward, as the spiral arms and clumps heat the disk dynamically.
Its time averages over the main analysis interval, measured in five radial bands of width $300\ \mathrm{pc}$, are $4.7$, $3.7$, $2.2$, $1.7$, and $1.6$ from the inside outward.
Individual $100\ \mathrm{pc}$ annuli, however, temporarily fall below unity even at late times (Figures~\ref{fig:q4pc_evolution}(d) and \ref{fig:q4pc_summary}(a)).
In the patches of side $200\ \mathrm{pc}$, in contrast, about $45\text{--}68\%$ of the mass lies in patches with $Q_p < 1$ throughout the same interval (Figures~\ref{fig:q4pc_evolution}(c), \ref{fig:q4pc_evolution}(d), and \ref{fig:q4pc_summary}(b)).

On the other hand, our model does not include star formation and does not reach a strict steady state; some quantities keep changing slowly.
Figures~\ref{fig:q4pc_summary}(b) and \ref{fig:q4pc_summary}(c) show that the mass fraction of the gas with $n_{\mathrm{H}} \ge 10^3\ \mathrm{cm^{-3}}$ settles at about $71\text{--}73\%$ for $t \gtrsim 49\ \mathrm{Myr}$.
In contrast, the mass fraction in the dense clumps with $n_{\mathrm{H}} \ge 10^4\ \mathrm{cm^{-3}}$ increases from $12.5\%$ at $t = 41.0\ \mathrm{Myr}$ ($16.4\%$ at $43.0\ \mathrm{Myr}$) to about $42\%$ at late times.
As a result, the coarse-grained self-gravitational binding energy of the non-axisymmetric component, $E_{\mathrm{non},\ell}(t)$, also keeps becoming more negative.
We define it as
\begin{equation}
E_{\mathrm{non},\ell} \equiv \frac{1}{2}\int \overline{\delta\rho}_\ell\,\Phi[\overline{\delta\rho}_\ell]\,\mathrm{d}V, \qquad
\Phi[f](\bm{x}) \equiv -G\int \frac{f(\bm{x}')}{|\bm{x} - \bm{x}'|}\,\mathrm{d}V',
\label{eq:enon_ell}
\end{equation}
where $\delta\rho \equiv \rho - \langle\rho\rangle_\phi$ is the non-axisymmetric part of the density, $\langle\rho\rangle_\phi(R, z)$ is the azimuthal average of the density, and the overline with subscript $\ell$ denotes smoothing with a Gaussian filter of width $\ell$.
The integrals are taken over $|x|, |y| < 1800\ \mathrm{pc}$ and $|z| < 256\ \mathrm{pc}$.
Without the smoothing, $E_{\mathrm{non},\ell}$ becomes the binding energy $E_{\mathrm{non}}$ of the non-axisymmetric density.
In the budget measurements of Section~\ref{sec:sources}, we explicitly evaluate the rate of change of this binding energy, $\mathrm{d}E_{\mathrm{non}}/\mathrm{d}t < 0$, over the main analysis interval $t = 41.0\text{--}82.0\ \mathrm{Myr}$.

\subsection{Multiphase Structure of Density and Temperature and Its Dependence on Resolution}\label{sec:evol_multiphase}

\begin{figure*}[htbp]
\centering
\includegraphics[width=0.98\textwidth]{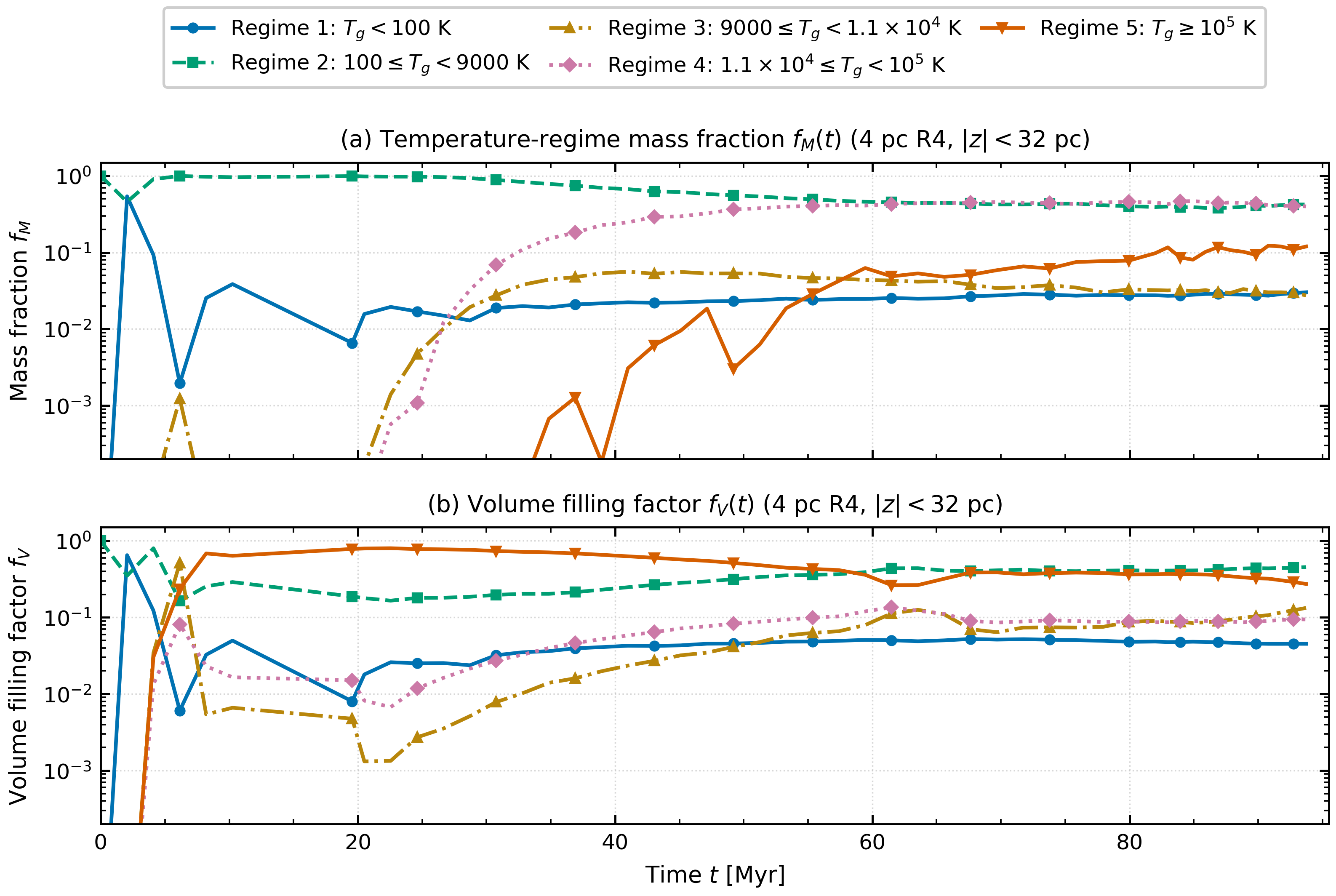}
\caption{Evolution of (a) the mass fraction $f_M(t)$ and (b) the volume filling factor $f_V(t)$ of the gas in five temperature regimes in \texttt{R4} ($300 \le R < 1800\ \mathrm{pc}$, $|z| < 32\ \mathrm{pc}$). The regimes are the same as in \citet{WadaNorman2001}: Regime~1, $T_g < 100\ \mathrm{K}$; Regime~2, $100 \le T_g < 9000\ \mathrm{K}$; Regime~3, $9000 \le T_g < 1.1\times 10^4\ \mathrm{K}$; Regime~4, $1.1\times 10^4 \le T_g < 10^5\ \mathrm{K}$; and Regime~5, $T_g \ge 10^5\ \mathrm{K}$.\label{fig:temp_fractions_4_2_1}}
\end{figure*}

Figure~\ref{fig:temp_fractions_4_2_1} shows the mass fraction $f_M$ and the volume filling factor $f_V$ of the gas in each of the five temperature regimes at $|z| < 32\ \mathrm{pc}$.
In the main analysis interval, the volume filling factor (Figure~\ref{fig:temp_fractions_4_2_1}(b)) is about $40\%$ for Regime~2 ($100 \le T_g < 9000\ \mathrm{K}$) and $26\text{--}63\%$ for the hot phase, Regime~5 ($T_g \ge 10^5\ \mathrm{K}$).
These values hardly change when the cell size is refined from $4\ \mathrm{pc}$ in \texttt{R4-sync} to $2\ \mathrm{pc}$ in \texttt{R2} and $1\ \mathrm{pc}$ in \texttt{R1}. The mass fraction of Regime~4 ($1.1\times 10^4 \le T_g < 10^5\ \mathrm{K}$) reaches about $47\%$ in the $4\ \mathrm{pc}$ run (Figure~\ref{fig:temp_fractions_4_2_1}(a)). This gas is not shock-heated gas; it is the gas inside the dense clumps, which is supported by the Jeans temperature floor $T_{\mathrm{J}} \propto \rho\Delta x^2$ of Equation~(\ref{eq:jeans_floor}).
When the cell size is refined and $T_{\mathrm{J}}$ at a given density is lowered, the mass fraction of Regime~4 decreases monotonically as $47.1\% \to 37.3\% \to 29.8\%$, and that of the cold phase, Regime~1 ($T_g < 100\ \mathrm{K}$), increases as $2.8\% \to 8.0\% \to 15.3\%$ (the values of the refined runs are not shown in the figure).

\begin{figure*}[htbp]
\centering
\includegraphics[width=1.0\textwidth]{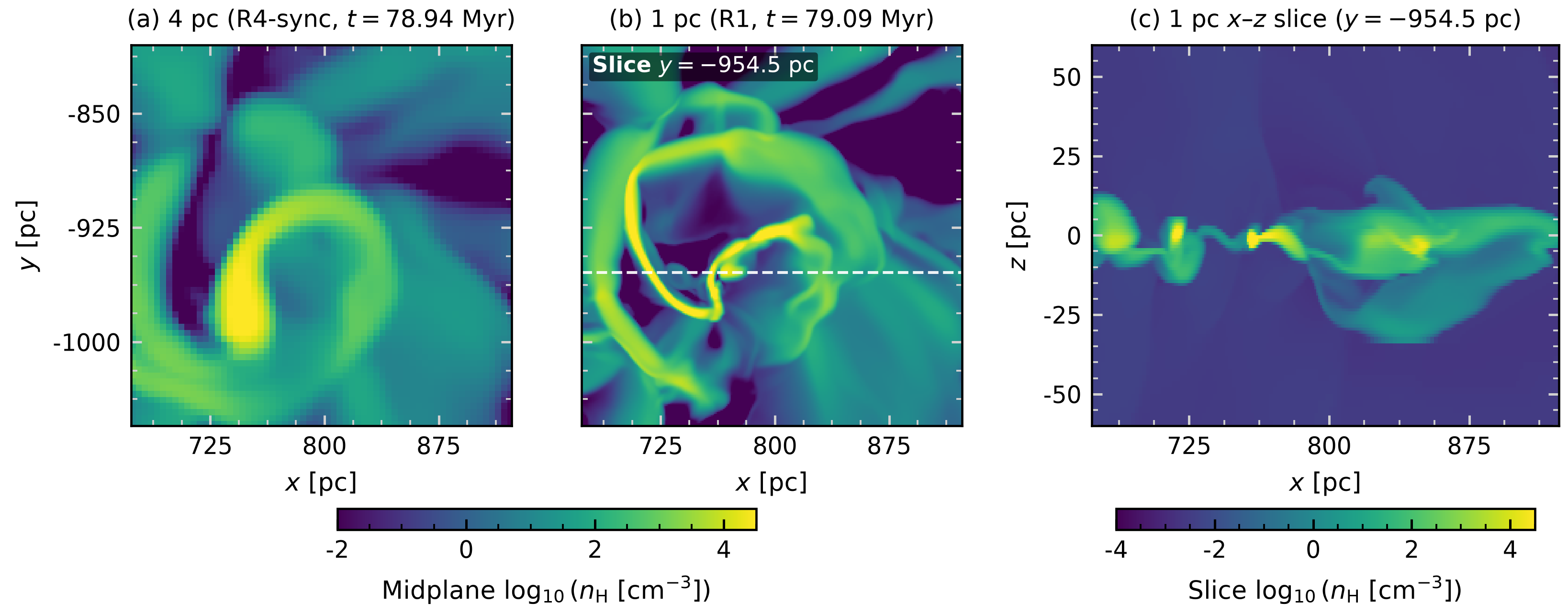}
\caption{Hydrogen number density, $\log_{10} n_{\mathrm{H}}$, before and after the refinement, in a region inside the main analysis region ($R = 1050\text{--}1400\ \mathrm{pc}$). Panels (a) and (b) show the layer just above the midplane ($0 < z < \Delta x$) in the same horizontal region of $250\ \mathrm{pc}$ on a side ($673 \le x \le 923\ \mathrm{pc}$, $-1055 \le y \le -805\ \mathrm{pc}$), with a common color scale: (a) the $4\ \mathrm{pc}$ comparison run (\texttt{R4-sync}, $t = 78.94\ \mathrm{Myr}$) and (b) the $1\ \mathrm{pc}$ run (\texttt{R1}, $t = 79.09\ \mathrm{Myr}$). The white dashed line in panel (b) marks the position of the vertical slice, $y = -954.5\ \mathrm{pc}$. (c) Vertical slice of the $1\ \mathrm{pc}$ run at $y = -954.5\ \mathrm{pc}$ for $z \in [-60, 60]\ \mathrm{pc}$, over the same range of $x$ as in panels (a) and (b). The two outputs differ in time by $0.15\ \mathrm{Myr}$, so the differences between panels (a) and (b) are not due to the cell size alone.\label{fig:res_4_2_1pc_maps}}
\end{figure*}

\begin{figure*}[htbp]
\centering
\includegraphics[width=0.98\textwidth]{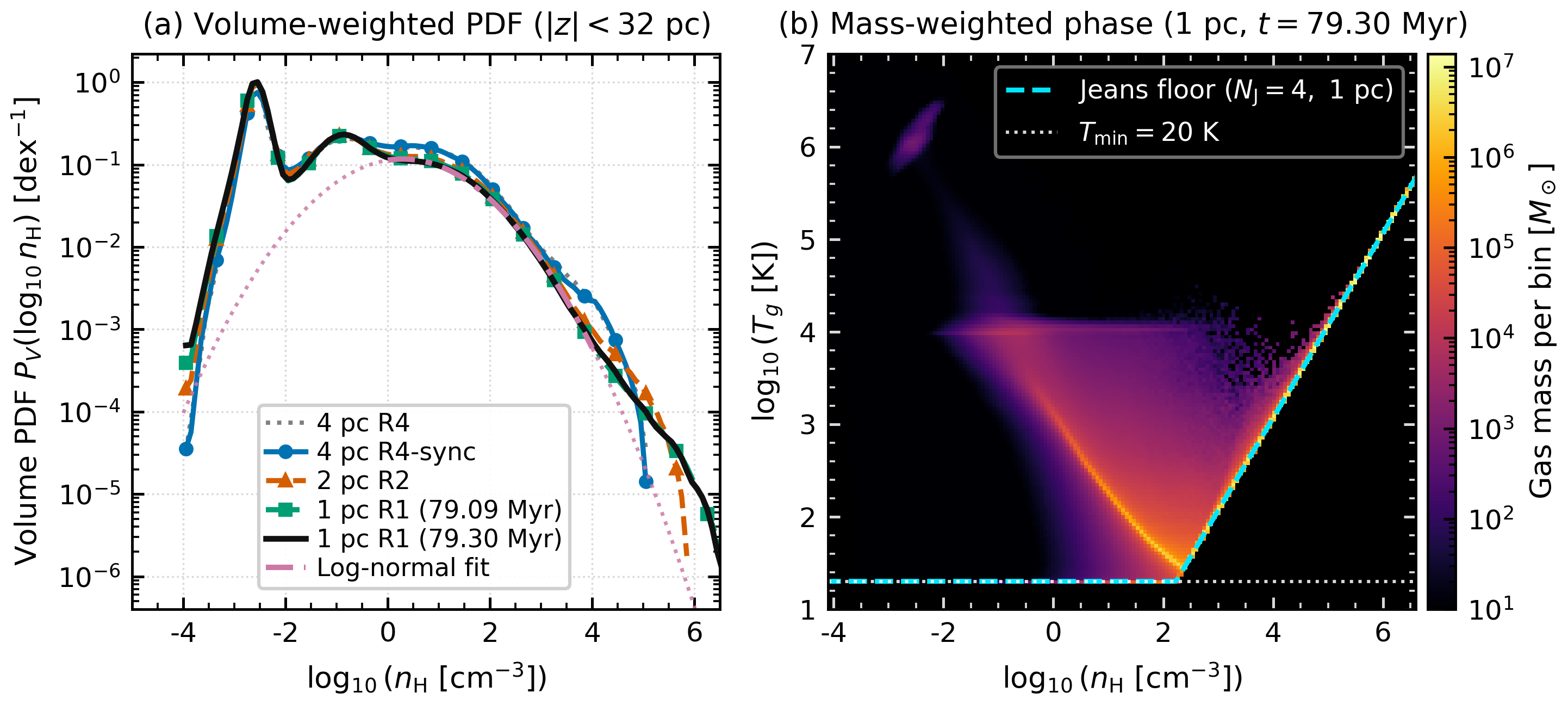}
\caption{(a) Volume-weighted probability density function (PDF) of the density, $P_V(\log_{10} n_{\mathrm{H}})$, in the slab $300 \le R < 1800\ \mathrm{pc}$, $|z| < 32\ \mathrm{pc}$ of the main analysis region. The PDFs are shown for the $4\ \mathrm{pc}$ runs (\texttt{R4} at $t = 75.85\ \mathrm{Myr}$ and \texttt{R4-sync} at $t = 78.94\ \mathrm{Myr}$), the $2\ \mathrm{pc}$ run (\texttt{R2} at $t = 78.89\ \mathrm{Myr}$), and the $1\ \mathrm{pc}$ run (\texttt{R1} at $t = 79.09$ and $79.30\ \mathrm{Myr}$). The magenta dash-dotted line is a lognormal fit to \texttt{R1} at $t = 79.30\ \mathrm{Myr}$ over $0 < \log_{10} n_{\mathrm{H}} < 4$ ($\mu_{\mathrm{LN}} = 0.29\ \mathrm{dex}$, $\sigma_{\mathrm{LN}} = 1.14\ \mathrm{dex}$); the dotted line is its extrapolation outside this range. (b) Mass-weighted phase diagram of density and temperature in the $1\ \mathrm{pc}$ run (\texttt{R1}, $t = 79.30\ \mathrm{Myr}$). The cyan dashed line is the Jeans temperature floor for $N_{\mathrm{J}} = 4$ and $\Delta x = 1\ \mathrm{pc}$, and the white dotted line is $T_{\mathrm{min}} = 20\ \mathrm{K}$.\label{fig:phase_radial}\label{fig:phase_diagram_3d_1pc}}
\end{figure*}

Figure~\ref{fig:res_4_2_1pc_maps} compares the density near the midplane in the $4\ \mathrm{pc}$ comparison run \texttt{R4-sync} and in the $1\ \mathrm{pc}$ run \texttt{R1} in the same horizontal region of $250\ \mathrm{pc}$ on a side, together with a vertical slice.
The dense gas that appears as a thick smooth arc on the $4\ \mathrm{pc}$ grid (Figure~\ref{fig:res_4_2_1pc_maps}(a)) is resolved into thin curved filaments with dense knots on the $1\ \mathrm{pc}$ grid, and the low-density gas inside the arc becomes visible (Figure~\ref{fig:res_4_2_1pc_maps}(b)).
In the vertical slice (Figure~\ref{fig:res_4_2_1pc_maps}(c)), thin dense sheets and knots lie within about $10\ \mathrm{pc}$ of the midplane, embedded in a thicker layer of lower density, and are surrounded above and below by hot tenuous halo gas.
(The mass-weighted height of all the gas in the high-cadence reference run \texttt{R4-hi} is $10\text{--}15\ \mathrm{pc}$.)

In the volume-weighted density PDF (Figure~\ref{fig:phase_radial}(a)), the distributions at low and intermediate densities, $n_{\mathrm{H}} \lesssim 10^2\ \mathrm{cm^{-3}}$, which occupy more than $97\%$ of the disk volume, agree well among the three resolutions of $4$, $2$, and $1\ \mathrm{pc}$.
Over $0 < \log_{10} n_{\mathrm{H}} < 4$, the PDF is approximated by a lognormal distribution with a mean $\mu_{\mathrm{LN}} = 0.29\ \mathrm{dex}$ and a standard deviation $\sigma_{\mathrm{LN}} = 1.14\ \mathrm{dex}$.
At $\log_{10} n_{\mathrm{H}} > 4$, in contrast, a high-density tail extends because of the contraction by self-gravity, and the central density of the dense clumps rises from $10^5$ to $10^6\ \mathrm{cm^{-3}}$ with the refinement.
The mass-weighted phase diagram of the $1\ \mathrm{pc}$ run (Figure~\ref{fig:phase_radial}(b)) shows the thermal equilibrium curve that runs from the warm phase at $T_g \sim 10^4\ \mathrm{K}$ toward $20\ \mathrm{K}$.
It also shows the gas inside the dense clumps lying on the Jeans temperature floor (cyan dashed line).
\section{Turbulent Velocity Field and Energy Spectra}\label{sec:velocity}

\begin{figure*}[htbp]
\centering
\includegraphics[width=0.98\textwidth]{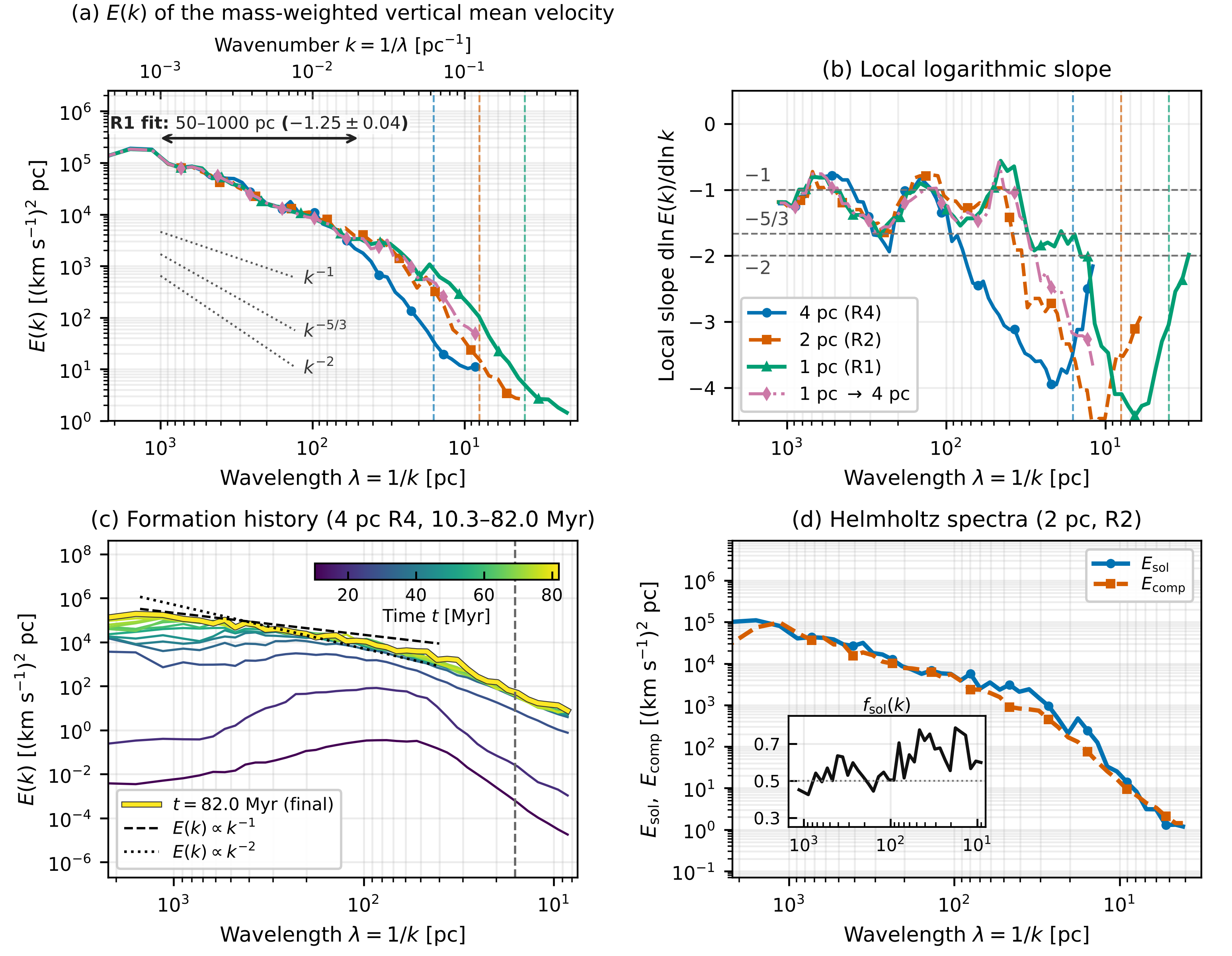}
\caption{Energy spectra $E(k)$ of the residual mass-weighted vertical mean in-plane velocity $\boldsymbol{U}_{\mathrm{mass}}$ ($|z| < 256\ \mathrm{pc}$; no surface-density weight is applied) in the main analysis region ($300 \le R < 1800\ \mathrm{pc}$). (a) $E(k)$ near $t = 80\ \mathrm{Myr}$ for $4\ \mathrm{pc}$ (\texttt{R4}, $t = 79.95\ \mathrm{Myr}$), $2\ \mathrm{pc}$ (\texttt{R2}, $t = 79.96\ \mathrm{Myr}$, $3.0\ \mathrm{Myr}$ after its refinement), and $1\ \mathrm{pc}$ (\texttt{R1}, $t = 80.13\ \mathrm{Myr}$, $1.2\ \mathrm{Myr}$ after its refinement, and the same data coarse-grained to $4\ \mathrm{pc}$). The horizontal double-headed arrow at the top shows the range of the fit for \texttt{R1}, $\lambda = 50\text{--}1000\ \mathrm{pc}$. In panels (a) and (b), the vertical dashed lines mark the minimum Jeans wavelength, $4\Delta x$, of each run. (b) Local logarithmic slope $\mathrm{d}\ln E(k)/\mathrm{d}\ln k$ evaluated in a sliding window $[\lambda/1.6,\ 1.6\lambda]$ (width of about $0.41\ \mathrm{dex}$). (c) Growth of $E(k)$ in the main $4\ \mathrm{pc}$ run (\texttt{R4}) at 14 times in $t = 10.3\text{--}82.0\ \mathrm{Myr}$. The vertical dashed line marks $4\Delta x$. (d) Spectra of the solenoidal component, $E_{\mathrm{sol}}(k)$ (blue), and of the compressive component, $E_{\mathrm{comp}}(k)$ (orange), from the two-dimensional Helmholtz decomposition of the same residual in-plane velocity in \texttt{R2} ($t = 79.96\ \mathrm{Myr}$). The inset shows the solenoidal fraction $f_{\mathrm{sol}}(k) \equiv E_{\mathrm{sol}}/(E_{\mathrm{sol}}+E_{\mathrm{comp}})$.\label{fig:espec_4_2_1}\label{fig:espec_timeseries}}
\end{figure*}

We now examine the energy spectrum of the non-circular velocity field in the multiphase disk and its dependence on resolution and time (Figure~\ref{fig:espec_4_2_1}).

Figure~\ref{fig:espec_4_2_1}(a) and Figure~\ref{fig:espec_4_2_1}(b) show the following.
First, the spectrum of the run with a cell size of $1\ \mathrm{pc}$ (\texttt{R1}) is close to a power law at wavelengths of $50\text{--}1000\ \mathrm{pc}$, with a slope of $-1.25 \pm 0.04$ (the error is the formal standard error of the fit to the wavenumber bins).
Second, at $100\text{--}1000\ \mathrm{pc}$, where the slope can be measured in all three runs, it does not change much with the cell size.
Third, the wavelength at which the spectrum starts to steepen becomes shorter as the cell size decreases.
The decline seen below a wavelength of about $60\ \mathrm{pc}$ in the $4\ \mathrm{pc}$ run does not appear at the same wavelengths in the $1\ \mathrm{pc}$ run, and is therefore numerical.
When the data of the $1\ \mathrm{pc}$ run are coarse-grained to cells of $4\ \mathrm{pc}$ (the curves labeled ``1 pc $\rightarrow$ 4 pc'' in Figures~\ref{fig:espec_4_2_1}(a) and \ref{fig:espec_4_2_1}(b)), the spectrum still follows that of the $1\ \mathrm{pc}$ run down to a wavelength of a few tens of parsecs and stays above that of the $4\ \mathrm{pc}$ run.
The decline in the $4\ \mathrm{pc}$ run is therefore not caused by sampling the velocity field on a $4\ \mathrm{pc}$ grid; it arises in the evolution of the flow at that resolution.
Whether the decline at short wavelengths in the $1\ \mathrm{pc}$ run is physical or numerical cannot be decided from this run alone.
The local logarithmic slope $\mathrm{d}\ln E/\mathrm{d}\ln k$ in the window $[\lambda/1.6,\ 1.6\lambda]$ (Figure~\ref{fig:espec_4_2_1}(b)) does not show a flat inertial range with a single index.
It varies between about $-0.7$ and $-1.9$ around a mean of $-1.2$ at $\lambda \sim 200\text{--}1000\ \mathrm{pc}$ in all three runs, steepens toward shorter wavelengths, and depends more strongly on the resolution as the wavelength approaches the cell size.
When the spectrum is measured only in the single layer just above the midplane ($0 < z < \Delta x$), it extends toward short wavelengths in the same way as for the vertical mean in-plane velocity.
Possible origins of this scale dependence are the driving by self-gravity and shear at large scales, combined with the scattering around clumps at intermediate and small scales and with a kinetic energy flux from large to small scales.
We measure whether these are present, and in which direction the flux goes, in Sections~\ref{sec:sources}--\ref{sec:scales}.

Figure~\ref{fig:espec_4_2_1}(c) shows the spectra at 14 times in the main $4\ \mathrm{pc}$ run \texttt{R4}.
It traces how the broadband spectrum of the non-circular velocity forms as the disk becomes multiphase.
Just after the cooling, at $t = 10.3$ and $19.6\ \mathrm{Myr}$, $E(k)$ peaks at $\lambda \simeq 76\text{--}86\ \mathrm{pc}$, and the large scales have not yet grown.
In the development stage that follows, $t \simeq 28.7\text{--}53.3\ \mathrm{Myr}$, the filaments and clumps are stretched by the shear of the differential rotation and form spiral wakes.
The power at low wavenumbers, $\lambda \sim 100\text{--}1000\ \mathrm{pc}$, then increases by more than two orders of magnitude, and the broadband spectrum is maintained at $t = 63.5\text{--}82.0\ \mathrm{Myr}$.
The power at wavelengths of $500\text{--}1000\ \mathrm{pc}$ keeps increasing until about $64\ \mathrm{Myr}$, and the power at $100\text{--}500\ \mathrm{pc}$ is almost constant after about $54\ \mathrm{Myr}$.

We multiply the residual in-plane velocity $\boldsymbol{U}_{\mathrm{mass}}$ (the mass-weighted vertical mean in-plane velocity minus its annular means) by the radial window function $W(R)$ (a $\cos^2$ taper over $200\ \mathrm{pc}$ at each end of $300 \le R < 1800\ \mathrm{pc}$), both defined in Section~\ref{sec:methods_diagnostics}, to obtain the two-dimensional velocity field $\boldsymbol{w}(x, y) = W(R)\boldsymbol{U}_{\mathrm{mass}}$.
We decompose its Fourier transform $\widehat{\boldsymbol{w}}(\boldsymbol{k})$ orthogonally into the compressive component $\widehat{\boldsymbol{w}}_{\mathrm{comp}} = (\boldsymbol{k}\cdot\widehat{\boldsymbol{w}})\boldsymbol{k}/k^2$ and the solenoidal component $\widehat{\boldsymbol{w}}_{\mathrm{sol}} = \widehat{\boldsymbol{w}} - \widehat{\boldsymbol{w}}_{\mathrm{comp}}$.
The result for \texttt{R2} is shown in Figure~\ref{fig:espec_4_2_1}(d).
The solenoidal component exceeds the compressive component at intermediate wavelengths.
In the band $\lambda = 20\text{--}100\ \mathrm{pc}$, where the leakage between the components caused by the window function is below $1\%$, the solenoidal fraction $f_{\mathrm{sol}} \equiv E_{\mathrm{sol}}/(E_{\mathrm{sol}}+E_{\mathrm{comp}})$ of \texttt{R2} is $0.64\text{--}0.66$.
The mean over the 21 outputs of \texttt{R4} in the main analysis interval also gives $f_{\mathrm{sol}} = 0.58 \pm 0.02$ in the same band, so that the solenoidal component is the larger one.
In the time evolution, the compressive modes rise first: at the early times ($t = 10.3$ and $19.6\ \mathrm{Myr}$), the compressive fraction over all wavenumbers is $f_{\mathrm{comp}} \simeq 0.85\text{--}0.88$.
The solenoidal component then grows as the spiral wakes and the clumps develop, and at the late times ($t = 63.5\text{--}82.0\ \mathrm{Myr}$) the fraction integrated over all wavenumbers reaches $f_{\mathrm{sol}} = 0.51\text{--}0.58$.
As we show in Section~\ref{sec:sources_gravity}, almost all of the positive work done on the flow by the large-scale non-axisymmetric self-gravity is work on the compressive component, whereas more than half of the developed velocity field is solenoidal.
This is consistent with a transfer of part of the energy that enters as compressive motion to in-plane solenoidal motion, although we have not measured the transfer between the two components and cannot exclude that the solenoidal component is excited separately.

A larger solenoidal than compressive component has also been found in two-dimensional simulations.
\citet{WadaMeurerNorman2002} found, in two-dimensional global disk models, that the solenoidal spectrum has more power than the compressible one, especially at wavelengths above about $200\ \mathrm{pc}$.
\citet{KimOstriker2007} found, in two-dimensional isothermal local simulations, that the total power of the shearing component of the velocity perturbations is about $1.5$ times that of the compressive component.
Our result agrees with these in that the solenoidal component is the larger one, although the definitions and the scales differ: we decompose the vertically averaged in-plane velocity. For the volume-averaged in-plane velocity that excludes the halo gas ($T_g \ge 2\times 10^4\ \mathrm{K}$), the solenoidal fraction in the band $\lambda = 20\text{--}100\ \mathrm{pc}$ is $f_{\mathrm{sol}} \simeq 0.47$.

The mass-weighted one-dimensional velocity dispersions of all the gas, measured in each annulus over the main analysis interval, have a mean of $\sigma_R \simeq 21.0\ \mathrm{km\ s^{-1}}$ for the radial component and $\sigma_z \simeq 9.9\ \mathrm{km\ s^{-1}}$ for the vertical component.
The ratio of these means over the annuli, $\sigma_z/\sigma_R \simeq 0.47$, shows that the in-plane motions dominate.
The values in individual annuli are in the ranges $\sigma_R = 14.3\text{--}26.8\ \mathrm{km\ s^{-1}}$ and $\sigma_z = 6.7\text{--}15.6\ \mathrm{km\ s^{-1}}$.
In the next section, we examine the physical processes that do positive work on these motions by measuring separately the extraction by shear from the differential rotation and the direct work by the non-axisymmetric self-gravity.

\section{Two Parallel Energy Sources: Rotational Stress and Non-Axisymmetric Self-Gravity}\label{sec:sources}

To identify the energy sources that maintain the turbulent velocity field shown in the previous section, we measure two quantities in this section.
The rate of extraction from the shear (Sections~\ref{sec:sources_stress} and \ref{sec:sources_production}) is measured for the whole three-dimensional non-circular motion.
The work done by the non-axisymmetric self-gravity (Section~\ref{sec:sources_gravity}) is measured for the mass-weighted vertical mean in-plane velocity smoothed over a width of $200\ \mathrm{pc}$.
The two quantities belong to different budgets, so we do not add them to obtain a total supply rate to the turbulence.
We compare them within the same coarse-grained equations in Section~\ref{sec:scales_bidirectional}.

\subsection{Extraction from the Shear by the Reynolds and Gravitational Stresses}\label{sec:sources_stress}

\begin{figure*}[htbp]
\centering
\includegraphics[width=0.98\textwidth]{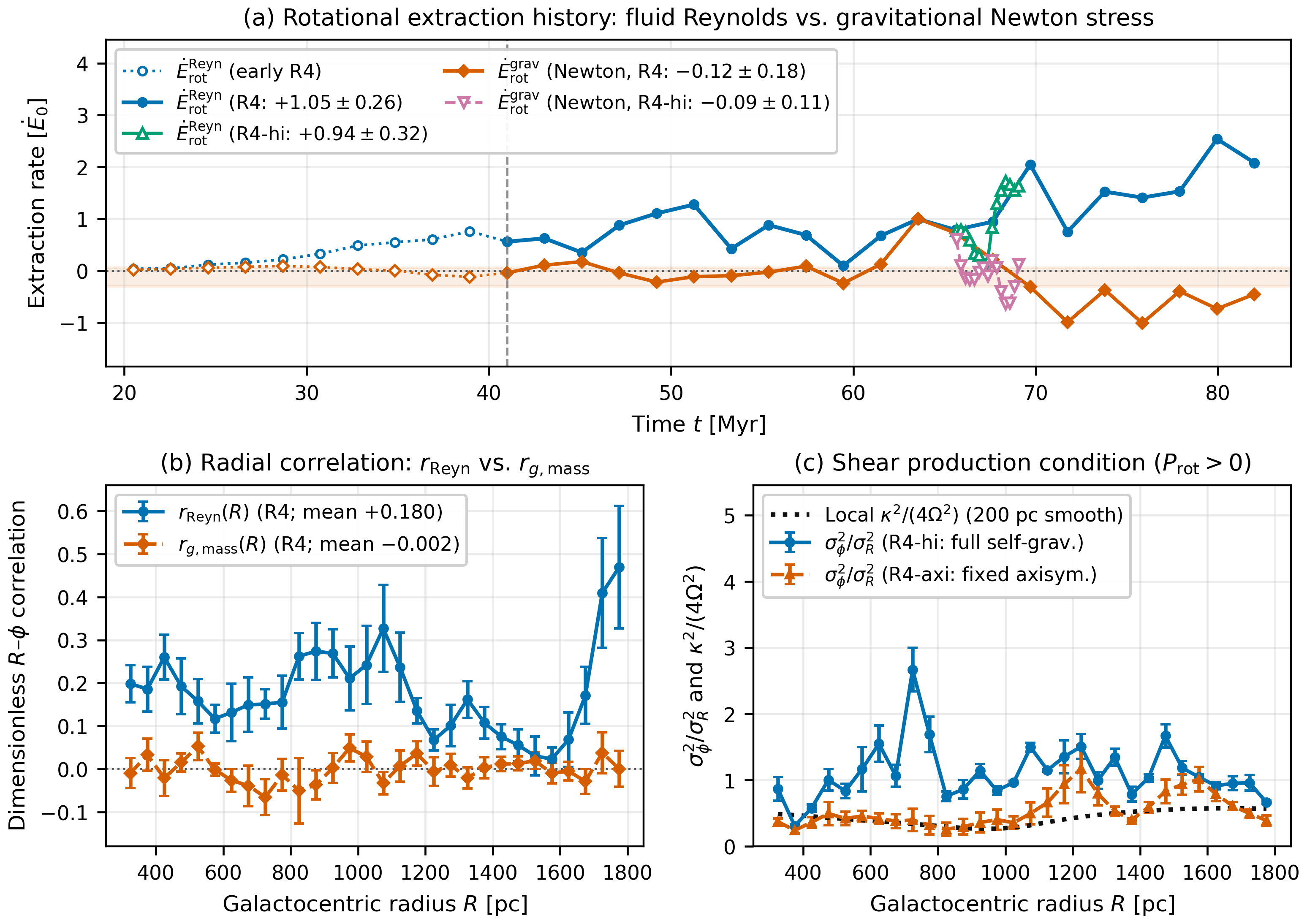}
\caption{Stresses that extract energy from the differential rotation, and the condition for the production of a positive Reynolds stress ($300 \le R < 1800\ \mathrm{pc}$, $|z| < 256\ \mathrm{pc}$). The horizontal axis is the time $t$ in panel (a) and the galactocentric radius $R$ in panels (b) and (c). (a) Evolution of the volume-integrated extraction rates by the Reynolds stress, $\dot{E}_{\mathrm{rot}}^{\mathrm{Reyn}}$, and by the gravitational stress, $\dot{E}_{\mathrm{rot}}^{\mathrm{grav}}$, in units of $\dot{E}_0 = 6.44\times 10^{39}\ \mathrm{erg\ s^{-1}}$. The dotted lines show the formation and transition stage, $t = 20.5\text{--}41.0\ \mathrm{Myr}$. The filled symbols after the vertical dashed line at $t = 41.0\ \mathrm{Myr}$ show \texttt{R4} in the main analysis interval. The open triangles and inverted triangles at $t = 65.6\text{--}69.1\ \mathrm{Myr}$ show the high-cadence run \texttt{R4-hi}. The light orange band shows the mean $\pm 1\,\mathrm{SE}$ of the gravitational term of \texttt{R4}. (b) Radial profiles of the dimensionless correlation coefficient of the velocity, $r_{\mathrm{Reyn}}(R)$, and of the mass-weighted correlation coefficient of the gravitational field, $r_{g,\mathrm{mass}}(R)$ (time average of \texttt{R4} $\pm 1\,\mathrm{SE}$). (c) Velocity dispersion ratio $\sigma_\phi^2/\sigma_R^2$ as a function of $R$ (blue solid line: \texttt{R4-hi}; orange dashed line: \texttt{R4-axi}; both averaged over $t = 65.6\text{--}69.1\ \mathrm{Myr}$, with error bars of $\pm 1\,\mathrm{SE}$), compared with the local epicyclic threshold $\kappa^2/(4\Omega^2)$ (black dotted line; smoothed over $200\ \mathrm{pc}$).\label{fig:stress_separation}\label{fig:reynolds_shear_condition}\label{fig:stress_and_shear}}
\end{figure*}

The rate at which energy is extracted from the differential rotation, $\mathrm{d}\Omega/\mathrm{d}\ln R < 0$, into non-circular motions, $\dot{E}_{\mathrm{rot}}$, is given by the sum of the fluid Reynolds stress $T_{R\phi}^{\mathrm{Reyn}}$ and the gravitational (Newtonian) stress $T_{R\phi}^{\mathrm{grav}}$ \citep[see also \citealt{LyndenBellKalnajs1972} for the gravitational stress]{SellwoodBalbus1999, Gammie2001}:
\begin{equation}
\dot{E}_{\mathrm{rot}} = -\int \left(T_{R\phi}^{\mathrm{Reyn}} + T_{R\phi}^{\mathrm{grav}}\right) \frac{\mathrm{d}\Omega}{\mathrm{d}\ln R}\,\mathrm{d}V, \qquad
T_{R\phi}^{\mathrm{Reyn}} \equiv \rho\,\delta v_R\,\delta v_\phi, \qquad
T_{R\phi}^{\mathrm{grav}} \equiv \frac{g_R g_\phi}{4\pi G}.
\label{eq:rot_extraction_stress}
\end{equation}
Here $\delta v_R$ and $\delta v_\phi$ are the radial and azimuthal components of the non-circular velocity $\delta\boldsymbol{v} \equiv \boldsymbol{v} - V_{\mathrm{rot}}(R)\,\boldsymbol{e}_\phi$ (Section~\ref{sec:methods_diagnostics}), that is, $\delta v_R = v_R$ and $\delta v_\phi = v_\phi - V_{\mathrm{rot}}(R)$.
The quantities $g_R$ and $g_\phi$ are the radial and azimuthal components of the gravitational acceleration due to the self-gravity of the gas, $\bm{g}_{\mathrm{sg}} = -\nabla\Phi_{\mathrm{sg}}$; the external potential is not included.
The angular velocity is $\Omega(R) = V_{\mathrm{rot}}(R)/R$ (Figure~\ref{fig:methods_rotation_profile}), and the integral is taken over the main analysis region, $300 \le R < 1800\ \mathrm{pc}$ and $|z| < 256\ \mathrm{pc}$.
We write $\dot{E}_{\mathrm{rot}}^{\mathrm{Reyn}}$ and $\dot{E}_{\mathrm{rot}}^{\mathrm{grav}}$ for the contributions of the two stresses to $\dot{E}_{\mathrm{rot}}$.
Criticism (i) of MK04 was that a positive correlation of the gravitational stress $T_{R\phi}^{\mathrm{grav}}$ had not been demonstrated.
We therefore measure the two terms of Equation~(\ref{eq:rot_extraction_stress}) separately in the three-dimensional multiphase disk (Figure~\ref{fig:stress_and_shear}).

The extraction rate by the Reynolds stress, $\dot{E}_{\mathrm{rot}}^{\mathrm{Reyn}}$, is $+1.05 \pm 0.26\,\dot{E}_0$ when averaged over the main analysis interval (Figure~\ref{fig:stress_and_shear}(a); $\dot{E}_0$ is defined in Section~\ref{sec:methods_eq}).
The extraction rate by the gravitational stress, $\dot{E}_{\mathrm{rot}}^{\mathrm{grav}}$, averaged over the same interval, is $-0.12 \pm 0.18\,\dot{E}_0$ and cannot be distinguished from zero.
After about $70\ \mathrm{Myr}$ it is negative, $-0.61 \pm 0.11\,\dot{E}_0$: the gravitational stress then carries angular momentum inward and removes energy from the non-circular motions.
Its magnitude is about one third of the extraction by the Reynolds stress in the same period, $+1.70 \pm 0.23\,\dot{E}_0$.
When the main analysis interval is divided at $64\ \mathrm{Myr}$, after which the spectrum is quasi-steady (Section~\ref{sec:velocity}), the extraction by the Reynolds stress is $+0.71 \pm 0.10\,\dot{E}_0$ in the first part (12 outputs, $t = 41.0\text{--}63.5\ \mathrm{Myr}$) and $+1.51 \pm 0.25\,\dot{E}_0$ in the second part (9 outputs, $t = 65.6\text{--}82.0\ \mathrm{Myr}$), and it is positive in all 21 outputs.
The extraction by the gravitational stress is $+0.06 \pm 0.10\,\dot{E}_0$ and $-0.37 \pm 0.25\,\dot{E}_0$ in the two parts, and it is positive in 7 of the 21 outputs; it reaches $+1.0\,\dot{E}_0$ at $t = 63.5\ \mathrm{Myr}$ before it turns negative.
The gravitational stress thus has no persistent sign, and its fluctuations are as large as the extraction by the Reynolds stress.
These statements concern the time average and the sign in a single disk; whether the cancellation also holds in disks with other parameters is not tested by our runs.
In the high-cadence run \texttt{R4-hi} ($65.7\text{--}69.1\ \mathrm{Myr}$), the extraction rate is $+0.94 \pm 0.32\,\dot{E}_0$ for the Reynolds stress and $-0.09 \pm 0.11\,\dot{E}_0$ for the gravitational stress.
The former corresponds to about $7\%$ of the rotational kinetic energy per orbital period, $T_{\mathrm{orb}} \simeq 48.7\ \mathrm{Myr}$ (defined in Section~\ref{sec:scales_bidirectional}).

The difference between the two stresses in the mean is also seen in the radial profiles of the dimensionless correlation coefficients (Figure~\ref{fig:stress_and_shear}(b)).
The correlation of the velocity, $r_{\mathrm{Reyn}}(R) \equiv \langle\rho\,\delta v_R\,\delta v_\phi\rangle/\sqrt{\langle\rho\,\delta v_R^2\rangle\langle\rho\,\delta v_\phi^2\rangle}$, is positive in all 30 radial bins, with a disk average of $+0.180$.
In contrast, the correlation of the components of the gravitational field, $r_{g,\mathrm{mass}}(R) \equiv \langle\rho g_R g_\phi\rangle/\sqrt{\langle\rho g_R^2\rangle\langle\rho g_\phi^2\rangle}$, fluctuates around zero with a small amplitude (disk average $-0.002$).
This coefficient is weighted by mass, and it therefore describes the correlation of the gravitational field felt by the dense gas.
The gravitational stress in Equation~(\ref{eq:rot_extraction_stress}) has no density weight.
The direct evidence that the gravitational stress cancels is therefore Figure~\ref{fig:stress_and_shear}(a) and the maps of the extraction rate, which we describe next.

\begin{figure*}[htbp]
\centering
\includegraphics[width=0.98\textwidth]{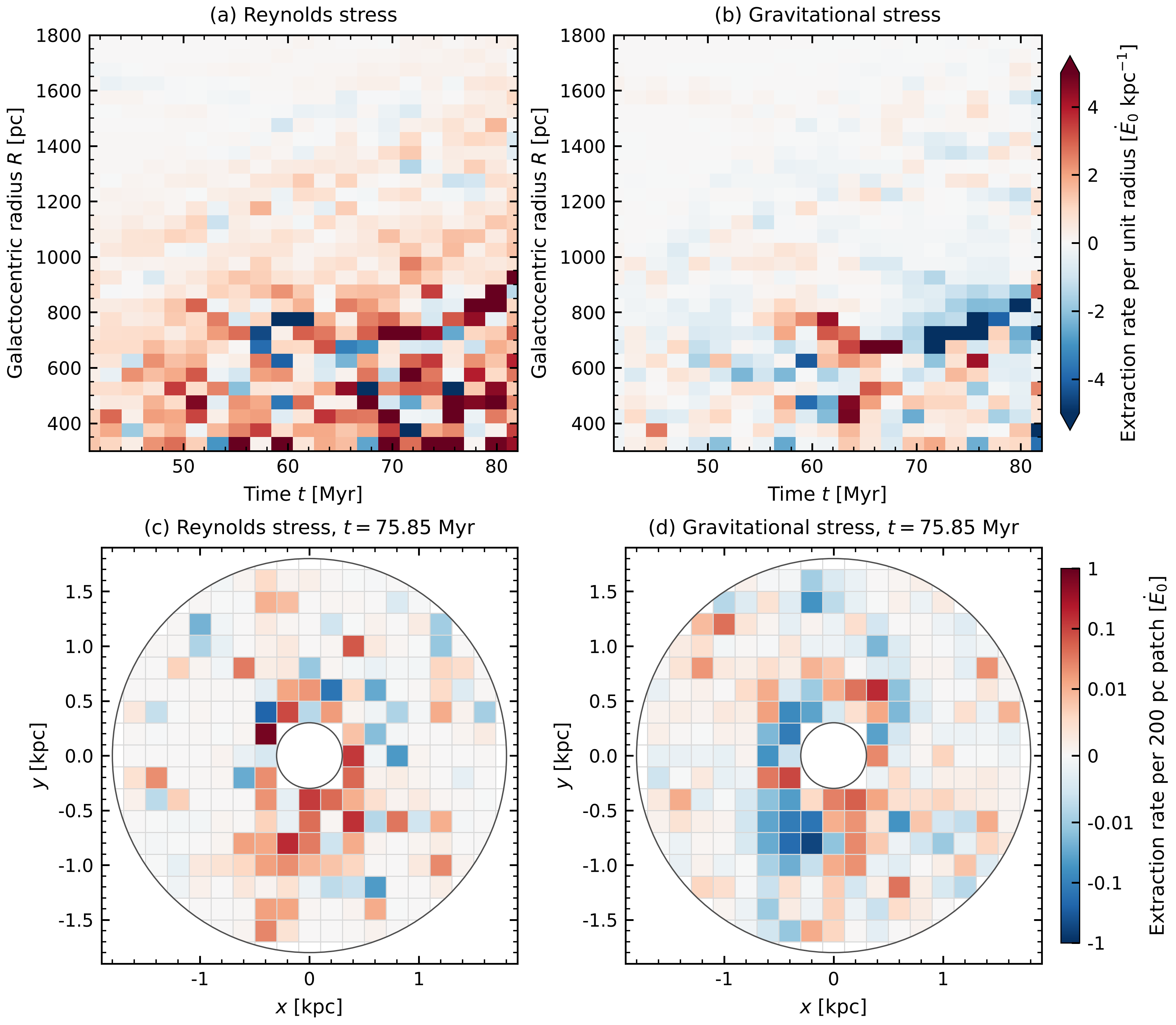}
\caption{Distribution of the rate of extraction from the shear by the Reynolds stress and by the gravitational stress (\texttt{R4}, $|z| < 256\ \mathrm{pc}$). (a) Extraction rate by the Reynolds stress as a function of radius and time. The rate in each annulus of width $50\ \mathrm{pc}$ is divided by the width. (b) Same as panel (a) for the gravitational stress. (c) Extraction rate by the Reynolds stress at $t = 75.85\ \mathrm{Myr}$, integrated over each patch of side $200\ \mathrm{pc}$. (d) Same as panel (c) for the gravitational stress. Red shows extraction (positive), and blue shows the opposite direction (negative). The color scale of panels (a) and (b) is linear, and values beyond $\pm 5\,\dot{E}_0\ \mathrm{kpc^{-1}}$ are shown in the darkest colors. The color scale of panels (c) and (d) is linear within $\pm 0.01\,\dot{E}_0$ and logarithmic outside this range. The circles in panels (c) and (d) mark the edges of the analysis region, $R = 300$ and $1800\ \mathrm{pc}$. Note that the upper and lower rows show different quantities, the rate per unit radius ($\dot{E}_0\ \mathrm{kpc^{-1}}$) and the rate per patch ($\dot{E}_0$), so that their colors cannot be compared directly.\label{fig:stress_map}}
\end{figure*}

Figure~\ref{fig:stress_map} shows the extraction rates by the two stresses as functions of radius and time (panels (a) and (b)) and in the plane of the disk at $75.9\ \mathrm{Myr}$ (panels (c) and (d)).
The extraction by the Reynolds stress is positive at almost all radii and times, and it is also positive in most places in the plane of the disk.
The extraction by the gravitational stress is locally as large as that by the Reynolds stress, but positive and negative places are mixed non-axisymmetrically and cancel when summed over the whole disk (Figure~\ref{fig:stress_and_shear}(a)).
When the disk is divided into patches of side $200\ \mathrm{pc}$, the fraction of the patches with positive extraction is about $70\%$ for the Reynolds stress and about one half for the gravitational stress.
The gravitational stress extracts no net energy from the shear not because the stress is small, but because its sign differs from place to place.

In terms of radius, about $75\%$ of the extraction by the Reynolds stress occurs at $R < 900\ \mathrm{pc}$ ($+0.51 \pm 0.07$ at $300\text{--}600\ \mathrm{pc}$, $+0.28 \pm 0.10$ at $600\text{--}900\ \mathrm{pc}$, and $+0.19 \pm 0.05\,\dot{E}_0$ at $900\text{--}1200\ \mathrm{pc}$).
The extraction by the gravitational stress, averaged over the main analysis interval, cannot be distinguished from zero at any radius.
Almost all of its negative value after about $70\ \mathrm{Myr}$ comes from $R = 600\text{--}900\ \mathrm{pc}$ ($-0.55 \pm 0.13\,\dot{E}_0$), where it is carried by a small number of places around a structure with a mass of about $6 \times 10^7\ M_\odot$.
When these places are excluded, the extraction by the gravitational stress is positive.
The negative value in this period is therefore not a property of the whole disk; it is a fluctuation caused by a small number of large structures.
This is plausible, because the spiral arms, clumps, and filaments that have grown nonlinearly are not distributed uniformly in the disk (Figure~\ref{fig:evol4pc_T}(d)).

These results differ greatly from those for the non-fragmenting disks with slow single-phase cooling, $\beta \gtrsim 3$, in earlier studies \citep{Gammie2001, BethuneLatterKley2021}.
In that case, $g_R g_\phi > 0$ holds in the space and time average over trailing spiral waves.
In a multiphase disk like ours, in which the cooling is fast for most of the mass ($t_{\mathrm{cool}}\Omega \ll 1$; Section~\ref{sec:disc_models}), the gas fragments into compact dense clumps, and the sign of $g_R g_\phi$ of the local attraction toward each clump cancels among the regions around the clump.

\subsection{Production of the Positive Reynolds Stress by Rotation and Shear}\label{sec:sources_production}

In a non-magnetized, differentially rotating flow without self-gravity that has epicyclic motion ($\kappa^2 > 0$), a positive Reynolds stress is not maintained and decays \citep{BalbusHawleyStone1996, HawleyBalbusWinters1999}.
Why, then, does it continue to be produced in a multiphase self-gravitating disk?
In cylindrical coordinates, the production term due to rotation and shear in the evolution equation of the Reynolds stress, $P_{\mathrm{rot}}$, can be written with $\kappa^2 = 2\Omega(\Omega + \partial_R V_{\mathrm{rot}})$ as
\begin{equation}
P_{\mathrm{rot}} \equiv \left.\frac{\partial \langle \rho\,\delta v_R\,\delta v_\phi \rangle}{\partial t}\right|_{\mathrm{rot}}
= 2\Omega\rho\sigma_R^2 \left(\frac{\sigma_\phi^2}{\sigma_R^2} - \frac{\kappa^2}{4\Omega^2}\right).
\label{eq:reynolds_production}
\end{equation}
As stated in Section~\ref{sec:methods_eq}, we give the volume integral of $P_{\mathrm{rot}}$ also in units of $\dot{E}_0$.
In a rotating shear flow without self-gravity, the epicyclic motion brings $\sigma_\phi^2/\sigma_R^2$ toward $\kappa^2/(4\Omega^2)$, so that $P_{\mathrm{rot}} \to 0$.
In the reference run with full self-gravity, \texttt{R4-hi} (Figure~\ref{fig:stress_and_shear}(c)), in contrast, non-circular motions continue to be excited; we attribute this to the gravitational scattering by the non-axisymmetric arms and clumps.
The time-averaged ratio exceeds the local threshold in 29 of the 30 radial bins; the exception is the second bin, centered at $R = 375\ \mathrm{pc}$:
\begin{equation}
\frac{\sigma_\phi^2}{\sigma_R^2}(R) \simeq 0.58\text{--}2.67 > \frac{\kappa^2}{4\Omega^2}(R) \simeq 0.27\text{--}0.58 \quad (\text{29 of 30 radial bins}).
\label{eq:dispersion_ratio_ineq}
\end{equation}
The inequality in Equation~(\ref{eq:dispersion_ratio_ineq}) means that the production term of Equation~(\ref{eq:reynolds_production}) is positive, $P_{\mathrm{rot}} > 0$.
Indeed, the volume integral of $P_{\mathrm{rot}}$ measured in \texttt{R4-hi} is $+11.1 \pm 0.9\,\dot{E}_0$ for the sum over all cells, and it is also positive, $+1.3 \pm 0.1\,\dot{E}_0$, for the large-scale component alone, coarse-grained with a filter width $\ell = 200\ \mathrm{pc}$.
However, $P_{\mathrm{rot}}$ is only one term of the evolution equation of the Reynolds stress.
The sign of the stress itself is determined by the balance with the other terms, which include the pressure gradient, the non-axisymmetric self-gravity, and the transport between scales (Section~\ref{sec:scales_bidirectional}).
\citet{BalbusHawley1997} noted that the pressure term can be the dominant source of the velocity fluctuations in turbulence generated by self-gravity in disks.
That the stress is positive, $T_{R\phi}^{\mathrm{Reyn}} > 0$, and that the rate of extraction from the shear is positive, $\dot{E}_{\mathrm{rot}}^{\mathrm{Reyn}} > 0$, are shown independently by the measurements in Figure~\ref{fig:stress_and_shear}(a) and Figure~\ref{fig:stress_and_shear}(b).
In the control run \texttt{R4-axi}, in which the self-gravity is replaced by its fixed axisymmetric component, the dispersion ratio in the inner and intermediate disk, averaged over the 15 saved outputs ($t = 65.65\text{--}69.07\ \mathrm{Myr}$, a span of $3.42\ \mathrm{Myr}$), falls to near or below the threshold.
In the extended interval $t = 69.6\text{--}73.0\ \mathrm{Myr}$, the disk-integrated $P_{\mathrm{rot}}$ becomes negative, $-1.6 \pm 0.2\,\dot{E}_0$, and the coarse-grained Reynolds stress decays.
These measurements establish two facts.
With the full self-gravity, the production of the Reynolds stress by rotation and shear is positive.
When the self-gravity is replaced by its fixed axisymmetric component, the production turns negative and the Reynolds stress decays.
We interpret them as follows: gravitational scattering by the clumps and arms keeps the dispersion ratio above the threshold, so that the shear keeps producing positive Reynolds stress.
The limits of this interpretation are discussed in Section~\ref{sec:disc_models}.

\subsection{Direct Work by the Non-Axisymmetric Self-Gravity}\label{sec:sources_gravity}\label{sec:sources_gravity_eulerian}

\begin{figure*}[htbp]
\centering
\includegraphics[width=0.98\textwidth]{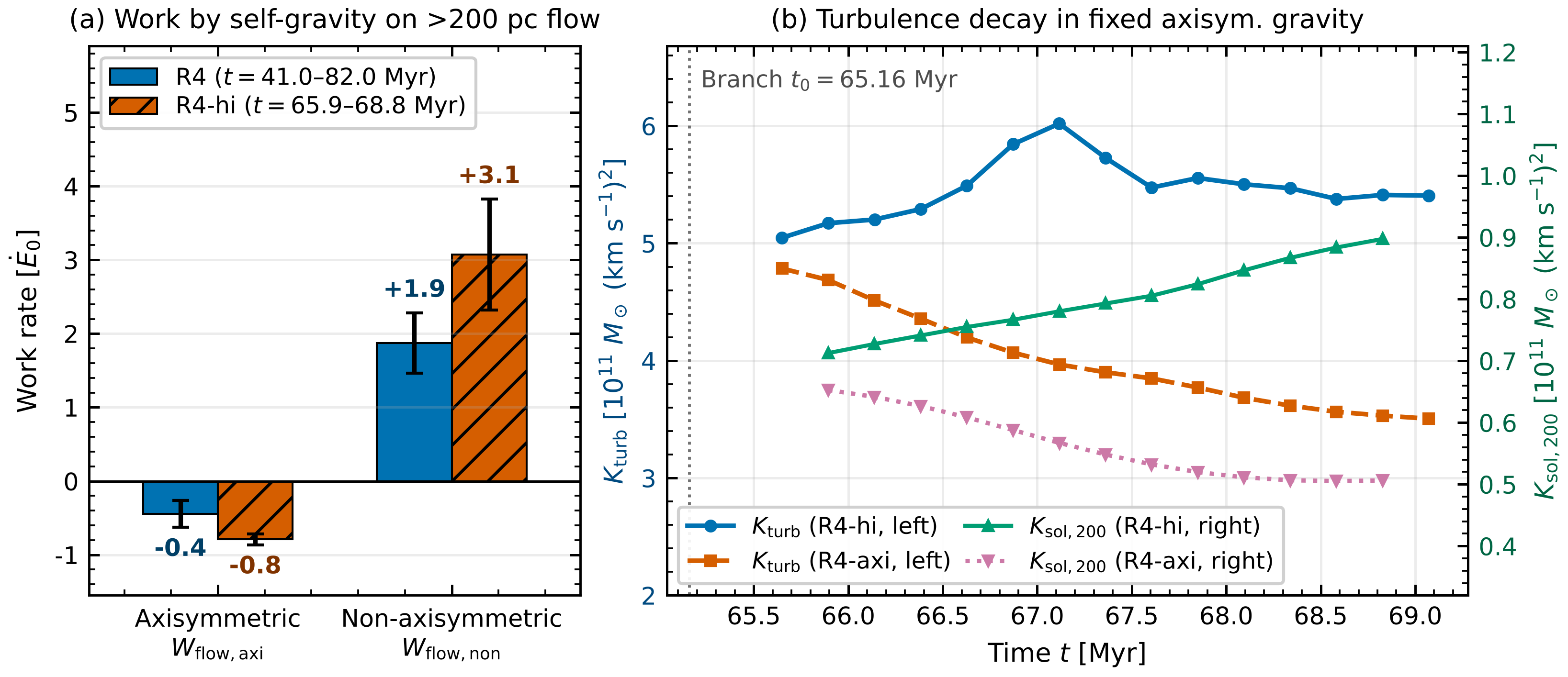}
\caption{Direct work by the non-axisymmetric self-gravity and a test with the control run. (a) Rates of work done by the axisymmetric and non-axisymmetric components of the self-gravity, $W_{\mathrm{flow,axi}}$ and $W_{\mathrm{flow,non}}$, on the large-scale non-circular flow coarse-grained with a filter width $\ell = 200\ \mathrm{pc}$ ($300 \le R < 1800\ \mathrm{pc}$, $|z| < 256\ \mathrm{pc}$; in units of $\dot{E}_0$; the error bars show $\pm 1\,\mathrm{SE}$). The blue bars show \texttt{R4} (main analysis interval, $t = 41.0\text{--}82.0\ \mathrm{Myr}$), and the hatched orange bars show \texttt{R4-hi} ($t = 65.9\text{--}68.8\ \mathrm{Myr}$). (b) Evolution of two energies in \texttt{R4-hi} and in the control run \texttt{R4-axi}, which branch at $t_0 = 65.16\ \mathrm{Myr}$ (vertical dotted line): the three-dimensional turbulent kinetic energy of the residual from the annular mean, $K_{\mathrm{turb}}$ (left axis; $300 \le R < 1500\ \mathrm{pc}$, $|z| < 512\ \mathrm{pc}$), and the kinetic energy of the solenoidal component coarse-grained at $\ell = 200\ \mathrm{pc}$, $K_{\mathrm{sol},200}$ (right axis; $300 \le R < 1800\ \mathrm{pc}$, $|z| < 256\ \mathrm{pc}$). The panel covers $t = 65.16\text{--}69.1\ \mathrm{Myr}$; the value at the end of the extended run, $t = 73.0\ \mathrm{Myr}$, quoted in the text lies outside the panel. The decay time of about $11\ \mathrm{Myr}$ is obtained from a regression over the first 15 outputs after the branch ($t = 65.65\text{--}69.07\ \mathrm{Myr}$).\label{fig:s1_vs_s3a_gravity}}
\end{figure*}

The second source is the work done by the self-gravity (Figure~\ref{fig:s1_vs_s3a_gravity}).
We divide the acceleration due to the self-gravity into its axisymmetric and non-axisymmetric components.
For each component, we compute the rate of work done on the non-circular velocity coarse-grained with a filter width $\ell = 200\ \mathrm{pc}$ ($\tilde{\bm{U}}_\ell$ of Appendix~\ref{app:filtering_favre}), integrated vertically over $|z| < 256\ \mathrm{pc}$; we denote the two rates by $W_{\mathrm{flow,axi}}$ and $W_{\mathrm{flow,non}}$ (Figure~\ref{fig:s1_vs_s3a_gravity}(a)).

The work done by the non-axisymmetric component is positive: $+3.1 \pm 0.8\,\dot{E}_0$ in \texttt{R4-hi} (about $23\%$ of the rotational kinetic energy per orbital period) and $+1.9 \pm 0.4\,\dot{E}_0$ in the average over the main analysis interval of \texttt{R4}.
Almost all of it ($+3.0\,\dot{E}_0$ in \texttt{R4-hi}) is work on the compressive component of the two-dimensional Helmholtz decomposition of the velocity field.
The work done by the axisymmetric component, in contrast, is negative ($-0.8 \pm 0.1\,\dot{E}_0$ in \texttt{R4-hi} and $-0.4 \pm 0.2\,\dot{E}_0$ in \texttt{R4}).

The net work is a residual of positive and negative contributions from different places in the disk (all values below are for $\ell = 200\ \mathrm{pc}$).
In \texttt{R4}, the sum over the places where the work is positive grows from $+1.1$ to $+7.5\,\dot{E}_0$ during the main analysis interval, and the sum over the places where it is negative from $-0.2$ to $-7.0\,\dot{E}_0$; the net rises to $+4.3\,\dot{E}_0$ at $t = 65.6\ \mathrm{Myr}$ and is close to zero at the last output ($82.0\ \mathrm{Myr}$).
The cancellation thus becomes stronger with time.
In the short refined runs the cancellation is of the same kind: the positive sum is similar at the three cell sizes, the negative sum is larger at smaller cell size, and the net changes from positive at $4\ \mathrm{pc}$ to negative at $1\ \mathrm{pc}$ (Table~\ref{tab:app_jeans_stress}; the outputs of \texttt{R1} are $0.6\text{--}1.2\ \mathrm{Myr}$ later than those of the other two runs).
A wider filter, $\ell = 800\ \mathrm{pc}$, does not settle the sign.
In these runs the net is only $5\text{--}15\%$ of the sum of the absolute values of the two contributions, so its sign is sensitive to the region, the time interval, and the filter width over which the average is taken.
The extraction by the gravitational stress shows the same cancellation between places of opposite sign (Section~\ref{sec:sources_stress}; Figure~\ref{fig:stress_map}): both quantities are set by the non-axisymmetric gravitational field of the clumps, whose sign differs from clump to clump.
That the non-axisymmetric self-gravity does positive work on the flow above $200\ \mathrm{pc}$ in parts of the disk is therefore common to the three cell sizes, but the sign of the net, averaged over the disk and in time, is not established by the present runs.
The positive averages given above hold at $4\ \mathrm{pc}$, for the interval in which the gas keeps condensing.

The net mass flux across the outer edge, $R = 1800\ \mathrm{pc}$, is outward in the time average (about $2.3\ M_\odot\ \mathrm{yr^{-1}}$ in \texttt{R4} and about $2.9\ M_\odot\ \mathrm{yr^{-1}}$ in \texttt{R4-hi}).
The large-scale non-circular motions are therefore not supported by a net inflow from larger radii.
This measurement alone does not constrain the radial flows inside the analysis region; the binding energy of the axisymmetric component, however, changes little (see below), which argues against a contraction of the disk as a whole.

The positive work at $4\ \mathrm{pc}$ is measured while the gas keeps condensing into clumps and filaments.
Whether this source persists in a steady state, in which the dense gas would have to be dispersed or consumed, cannot be answered by a model without star formation.
Throughout the main analysis interval, the self-gravitational binding energy of the non-axisymmetric density, $E_{\mathrm{non}}$, keeps becoming more negative (the binding strengthens), with $\mathrm{d}E_{\mathrm{non}}/\mathrm{d}t = -3.3 \pm 0.3\,\dot{E}_0$ (the smoothed $E_{\mathrm{non},\ell}$ is shown in Figure~\ref{fig:q4pc_summary}(c)), whereas the binding energy of the axisymmetric component changes little ($+0.5 \pm 0.1\,\dot{E}_0$).
We do not equate the rate of decrease of $E_{\mathrm{non}}$ with $W_{\mathrm{flow,non}}$: the two are measured over different regions and with different smoothing (the square $|x|, |y| < 1800\ \mathrm{pc}$ without smoothing, Section~\ref{sec:evol_q}, and the annulus $300 \le R < 1800\ \mathrm{pc}$ smoothed over $200\ \mathrm{pc}$), and we have not measured the transport of gravitational energy across the boundaries of these regions.

When the self-gravity is replaced by its fixed axisymmetric component, the non-circular motions decay (Figure~\ref{fig:s1_vs_s3a_gravity}(b)).
In \texttt{R4-axi}, in which the replacement is made at $t_0 = 65.16\ \mathrm{Myr}$, the three-dimensional turbulent kinetic energy $K_{\mathrm{turb}}$ decreases monotonically from $4.8 \times 10^{11}$ to $3.5 \times 10^{11}\ M_\odot\ (\mathrm{km\ s^{-1}})^2$ over the first 15 outputs ($t = 65.65\text{--}69.07\ \mathrm{Myr}$), with a decay time of about $11\ \mathrm{Myr}$ from a regression over these outputs, and to $2.5 \times 10^{11}\ M_\odot\ (\mathrm{km\ s^{-1}})^2$ at the end of the extended run ($t = 73.0\ \mathrm{Myr}$).
The kinetic energy of the solenoidal component of the velocity coarse-grained at $\ell = 200\ \mathrm{pc}$, $K_{\mathrm{sol},200}$, decreases in the same way.
This control run does not isolate the work by the non-axisymmetric self-gravity.
The replacement also switches off the time response of the $m = 0$ component and the confinement of the clumps by their own self-gravity: the clumps expand under the thermal pressure and the floor pressure, and the mass-weighted vertical thickness of the disk increases from $10\text{--}15\ \mathrm{pc}$ to $20\text{--}34\ \mathrm{pc}$.
The control run therefore shows that the non-circular motions and the production of the stress need the full, time-dependent self-gravity.
The positive work by the non-axisymmetric self-gravity is shown separately, by the direct measurement in the runs with full self-gravity (Figure~\ref{fig:s1_vs_s3a_gravity}(a)).

\subsection{Test with Lagrangian Tracer Particles}\label{sec:sources_gravity_tracers}\label{sec:sources_gravity_exchange}

\begin{figure*}[htbp]
\centering
\includegraphics[width=0.98\textwidth]{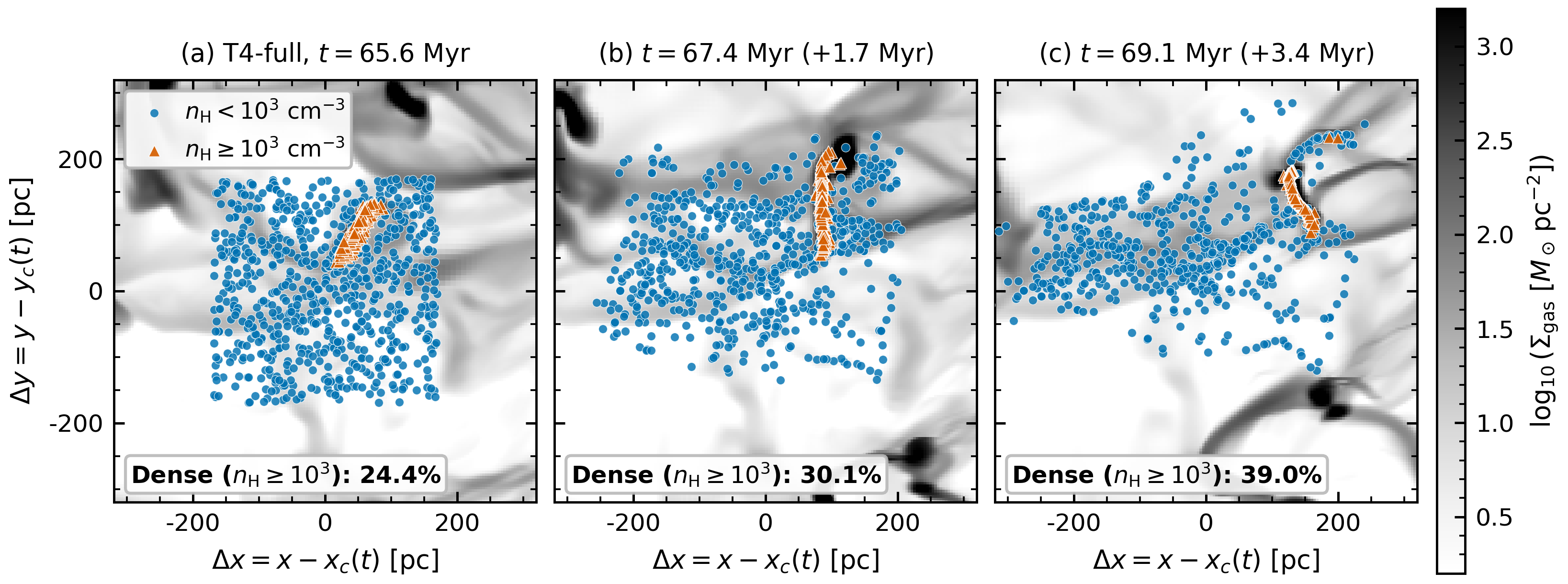}
\caption{Distribution of $1000$ tracer particles in the reference run \texttt{T4-full}, overlaid on the gas surface density $\log_{10}\Sigma_{\mathrm{gas}}$ (gray scale). A square patch of side $640\ \mathrm{pc}$ is shown in coordinates that move with the circular orbit at a radius of $950\ \mathrm{pc}$. (a) First time shown, $t = 65.6\ \mathrm{Myr}$ (the particles are followed from the branch time $t_0 = 65.16\ \mathrm{Myr}$). (b) $1.7\ \mathrm{Myr}$ later ($t = 67.4\ \mathrm{Myr}$). (c) $3.4\ \mathrm{Myr}$ later ($t = 69.1\ \mathrm{Myr}$; the saved particle tracks cover $65.16\text{--}69.05\ \mathrm{Myr}$). The blue circles are particles in gas with $n_{\mathrm{H}} < 10^3\ \mathrm{cm^{-3}}$, and the orange triangles are particles in dense gas with $n_{\mathrm{H}} \ge 10^3\ \mathrm{cm^{-3}}$. Among these $1000$ particles, which are a subset selected for display, the fraction in dense gas increases from $24.4\%$ to $39.0\%$.\label{fig:tracers3d_patch_snapshots}}
\end{figure*}

\begin{figure*}[htbp]
\centering
\includegraphics[width=0.98\textwidth]{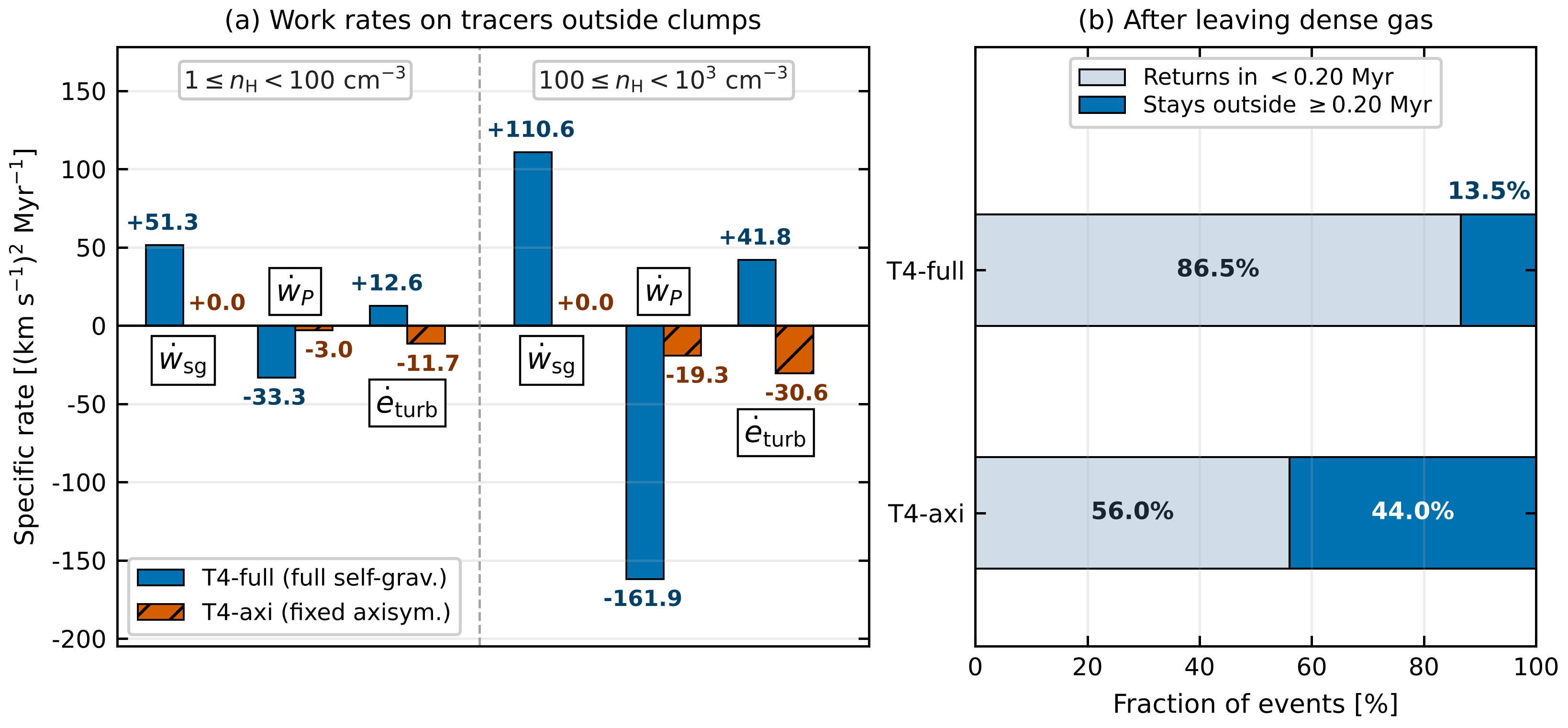}
\caption{Rates of work on the gas outside clumps and the fate of particles that leave the dense gas, from the three-dimensional tracer particles placed initially in proportion to the gas mass. (a) Rates per unit mass for the particles in the low-density band ($1 \le n_{\mathrm{H}} < 100\ \mathrm{cm^{-3}}$, left) and in the intermediate-density band ($100 \le n_{\mathrm{H}} < 10^3\ \mathrm{cm^{-3}}$, right). In each band, the three pairs of bars show, from left to right, the rate of work done by the self-gravity, $\dot{w}_{\mathrm{sg}}$, the rate of work done by the pressure, $\dot{w}_P$, and the rate of change of the non-circular kinetic energy along the trajectory, $\dot{e}_{\mathrm{turb}}$ (blue: \texttt{T4-full}; hatched orange: \texttt{T4-axi}). The work $\dot{w}_{\mathrm{sg}}$ is that of the whole self-gravity of the gas; it is zero by definition in \texttt{T4-axi}, where the fixed axisymmetric field is counted as an external force. (b) Of the events in which the density of a particle falls below $n_{\mathrm{H}} = 10^3\ \mathrm{cm^{-3}}$, the fraction that return to the dense gas in less than $0.20\ \mathrm{Myr}$ and the fraction that stay outside for $0.20\ \mathrm{Myr}$ or longer. We count the events that leave at least $0.49\ \mathrm{Myr}$ before the end of the tracking; when the same particle falls below the threshold more than once, each event is counted.\label{fig:tracers3d_expb}\label{fig:tracers3d_post_exit}}
\end{figure*}

To find where fluid elements receive work, we follow passive tracer particles (Section~\ref{sec:methods_diagnostics}).
The reference run \texttt{T4-full} contains $532{,}049$ particles in three sets with different initial placements; unless stated otherwise, we use the set placed in proportion to the gas mass.
Figure~\ref{fig:tracers3d_patch_snapshots} is an illustration: it shows $1000$ of these particles around a few clumps and filaments in a patch of side $640\ \mathrm{pc}$.
During the $3.4\ \mathrm{Myr}$ covered by the figure, this group of particles is stretched by the shear, and the fraction of them in dense gas ($n_{\mathrm{H}} \ge 10^3\ \mathrm{cm^{-3}}$) increases from $24\%$ to $39\%$.
The statistics in Figure~\ref{fig:tracers3d_expb}, in contrast, use all the particles of the set over the whole analysis region.

Figure~\ref{fig:tracers3d_expb} shows two results.
First, outside the clumps the self-gravity does positive work on the particles, and their non-circular kinetic energy increases with the full self-gravity but decreases in the control run (panel (a)).
Second, most of the gas that leaves the dense gas returns to it quickly: $86.5\%$ of the events in which a particle leaves end within $0.20\ \mathrm{Myr}$, against $56\%$ in the control run (panel (b)).
The gas that leaves the clumps is thus pulled back by the self-gravity, and the view that outflow from the clumps supports the motions of the diffuse phase is not supported.

Tracer particles advected with the fluid velocity concentrate where the gas is compressed \citep{Genel2013}, and in the low-density gas with $n_{\mathrm{H}} < 100\ \mathrm{cm^{-3}}$ they represent only about $11\%$ of the mass.
We therefore measure the budgets of mass and energy on the Eulerian grid, and we use the particles only for two purposes: the comparison between \texttt{T4-full} and \texttt{T4-axi}, which start from the same particle positions, and the tracking of the particles that leave the dense gas.
For the same reason, the net rate at which the clumps supply gas to the diffuse phase cannot be determined from the particle tracking alone.

For each particle, we define the rate of work done by the self-gravity per unit mass as $\dot{w}_{\mathrm{sg}} \equiv \delta\bm{v}\cdot\bm{g}_{\mathrm{sg}}$, where $\delta\bm{v} = \bm{v} - V_{\mathrm{rot}}(R)\bm{e}_\phi$ is the non-circular velocity of the particle and $\bm{g}_{\mathrm{sg}}$ is the acceleration due to the self-gravity of the gas at the position of the particle.
In \texttt{T4-axi}, the self-gravity is a fixed axisymmetric field, which we count as part of the static external potential; hence $\bm{g}_{\mathrm{sg}} = \bm{0}$ and $\dot{w}_{\mathrm{sg}} = 0$ by definition.
In the same way, $\dot{w}_P$ is the rate of work done by the pressure gradient force, and $\dot{e}_{\mathrm{turb}}$ is the rate of change, along the trajectory, of the non-circular kinetic energy per unit mass, $e_{\mathrm{turb}} \equiv \frac{1}{2}|\delta\bm{v}|^2$.
For the particles outside clumps in \texttt{T4-full}, $\dot{w}_{\mathrm{sg}}$ is positive: $+51.3$ in the low-density band and $+110.6\ (\mathrm{km\ s^{-1}})^2\ \mathrm{Myr}^{-1}$ in the intermediate-density band (Figure~\ref{fig:tracers3d_expb}(a)).
The rate $\dot{e}_{\mathrm{turb}}$ is also positive in \texttt{T4-full} ($+12.6$ and $+41.8$) and negative in \texttt{T4-axi} ($-11.7$ and $-30.6$). The sum of the rates of work measured at the particle positions does not agree with $\dot{e}_{\mathrm{turb}}$ (the pressure work is negative, and the extraction by shear and the interpolation errors at compression fronts also enter); this measurement shows the difference between the two runs and is not an energy budget.

For the second result, \texttt{T4-full} has $157{,}108$ events in which the density of a particle falls below $n_{\mathrm{H}} = 10^3\ \mathrm{cm^{-3}}$; they involve $38{,}202$ distinct particles, about $4$ events per particle.
Of these, $86.5\%$ return to the dense gas in less than $0.20\ \mathrm{Myr}$, and only $0.65\%$ reach $n_{\mathrm{H}} < 100\ \mathrm{cm^{-3}}$ before returning (Figure~\ref{fig:tracers3d_expb}(b)).
These are fractions of events, and a particle that crosses the threshold repeatedly is counted each time; the median time spent outside is one output interval of the particles, $0.02\ \mathrm{Myr}$.
Brief crossings are numerous: $70\%$ of the events end within $0.04\ \mathrm{Myr}$ (two output intervals).
Of the events that last longer than $0.04\ \mathrm{Myr}$, about $55\%$ return within $0.20\ \mathrm{Myr}$.
The fraction that stay outside for $0.20\ \mathrm{Myr}$ or longer remains $11\text{--}14\%$ when the particles are placed uniformly in volume and in the late run \texttt{T4-late}.
In \texttt{T4-axi}, in contrast, $44.0\%$ stay outside.

\subsection{Thermodynamic Role of Photoelectric and Cosmic-Ray Heating}\label{sec:sources_heating}

The FUV photoelectric heating, with a uniform incident field attenuated by the column density of the local cell, and the cosmic-ray heating are given by Equation~(\ref{eq:heating}).
In the region of the energy budget ($300 \le R < 1800\ \mathrm{pc}$, $|z| < 256\ \mathrm{pc}$), the photoelectric heating supplies about $+0.5\,\dot{E}_0$ and the cosmic-ray heating about $+0.2\,\dot{E}_0$.
They balance the radiative cooling, support the thermal pressure of the warm phase at $T_g \sim 5\times 10^3\text{--}10^4\ \mathrm{K}$, and thereby maintain the separation into two thermal phases, the warm phase and the cold dense phase.
This heating is scalar: it adds no direct source of momentum and can drive motions only through pressure gradients.
The heating adopted here does not prevent the decay of the turbulence in the control run \texttt{R4-axi}, which has the same heating and cooling as the reference run.
In that run, the turbulent kinetic energy decreases monotonically (Figure~\ref{fig:s1_vs_s3a_gravity}(b)), the velocity dispersion ratio in the inner and intermediate disk falls to near or below the threshold (Figure~\ref{fig:stress_and_shear}(c)), and the production of the stress becomes negative.
The photoelectric and cosmic-ray heating thus set the thermal structure of the multiphase gas, although we have not run models with different heating conditions.
The dynamical energy sources of the non-circular motions are the two described above: the extraction from the shear by the Reynolds stress and the direct work by the non-axisymmetric self-gravity, whose net is positive at $4\ \mathrm{pc}$ in the interval analyzed (Section~\ref{sec:sources_gravity}).

\section{Cross-Scale Transport of Energy and Stress}\label{sec:scales}

In the previous section, we measured the energy sources of the turbulence.
In this section, we examine quantitatively how the magnitude and the direction of the energy cascade, a general property of turbulence, are realized in our disk.
We also discuss the constraints set by the spatial resolution, in connection with criticism (iii) of MK04.

\subsection{Kinetic Energy Flux and Reynolds Stress Supply at the Filter Width $\ell = 200\ \mathrm{pc}$}\label{sec:scales_bidirectional}

\begin{figure*}[htbp]
\centering
\includegraphics[width=0.98\textwidth]{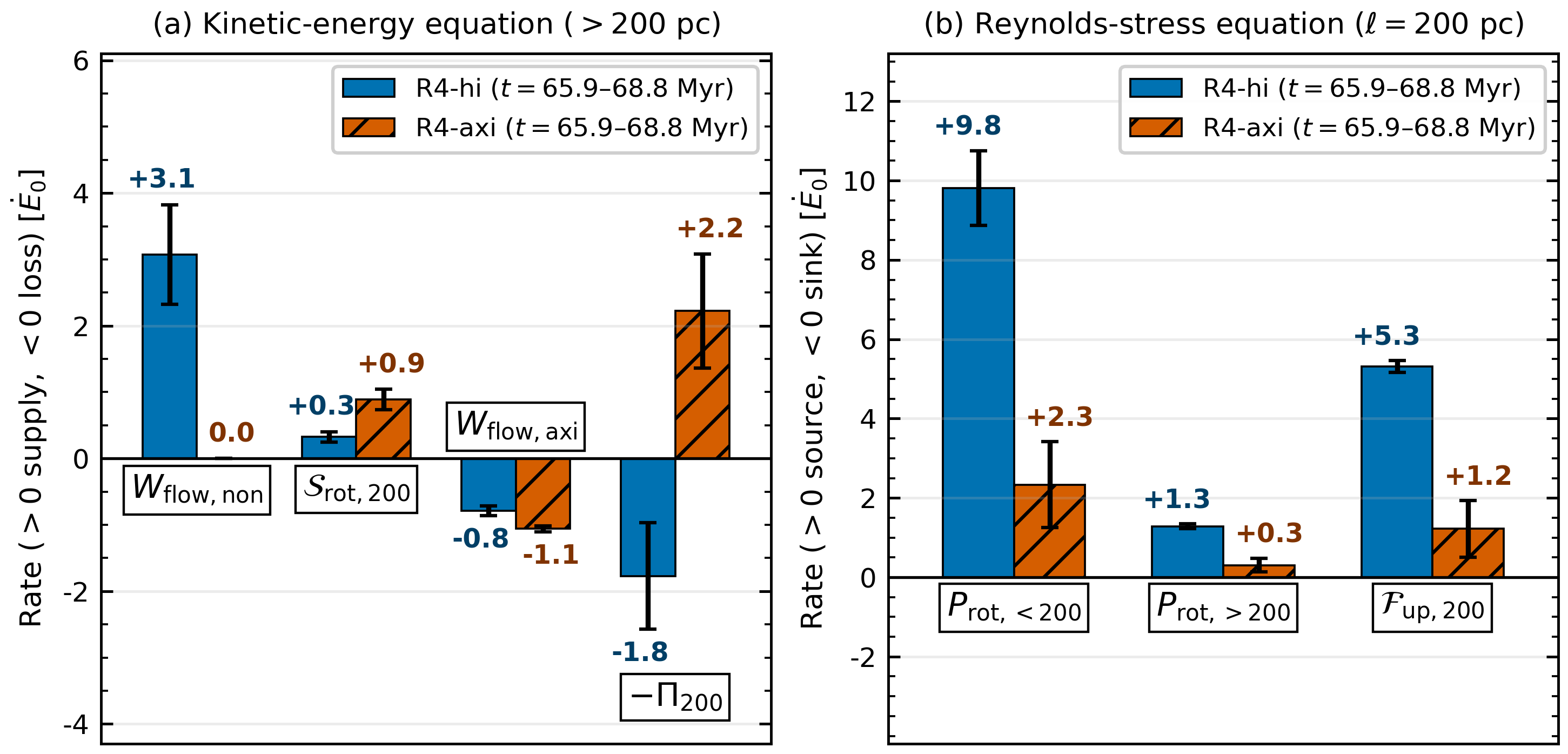}
\caption{Main terms of the coarse-grained kinetic energy equation and of the coarse-grained Reynolds stress equation at the filter width $\ell = 200\ \mathrm{pc}$ ($300 \le R < 1800\ \mathrm{pc}$, $|z| < 256\ \mathrm{pc}$). The blue bars show \texttt{R4-hi} ($t = 65.9\text{--}68.8\ \mathrm{Myr}$), and the hatched orange bars show \texttt{R4-axi}. The rates are in units of $\dot{E}_0 = 6.44\times 10^{39}\ \mathrm{erg\ s^{-1}}$, and the error bars show $\pm 1\,\mathrm{SE}$ corrected for autocorrelation. (a) Kinetic energy equation of the large-scale ($> 200\ \mathrm{pc}$) flow (Equation~(\ref{eq:app_coarse_ke})); both runs are averaged over $t = 65.9\text{--}68.8\ \mathrm{Myr}$. From left to right, the pairs of bars show the work done by the non-axisymmetric self-gravity, $W_{\mathrm{flow,non}}$; the direct extraction from the shear at large scales, $\mathcal{S}_{\mathrm{rot},200}$; the work done by the axisymmetric self-gravity, $W_{\mathrm{flow,axi}}$; and the scale-exchange term, $-\Pi_{200}$. Positive values are gains of the large-scale flow, and negative values are losses. The value $-\Pi_{200} = -1.77 \pm 0.81$ of \texttt{R4-hi} (integral over annuli) means a downward flux of kinetic energy, from scales above $200\ \mathrm{pc}$ to scales below it. (b) Reynolds stress equation. From left to right, the pairs of bars show the production by rotation and shear at scales below $200\ \mathrm{pc}$, $P_{\mathrm{rot},<200}$, and above $200\ \mathrm{pc}$, $P_{\mathrm{rot},>200}$, and the upward stress supply from scales below $200\ \mathrm{pc}$ to scales above $200\ \mathrm{pc}$, $\mathcal{F}_{\mathrm{up},200}$ (Equation~(\ref{eq:upward_stress_supply})). Both runs are averaged over $t = 65.9\text{--}68.8\ \mathrm{Myr}$, as in panel (a); in the extended interval of \texttt{R4-axi}, $t = 69.6\text{--}73.0\ \mathrm{Myr}$, all three terms are negative (see the text). All values are at a cell size of $4\ \mathrm{pc}$; $W_{\mathrm{flow,non}}$ and $\Pi_{200}$ change sign shortly after the refinement to $1\ \mathrm{pc}$ (Table~\ref{tab:app_jeans_stress}).\label{fig:scale_work_stress}}
\end{figure*}

At a filter width $\ell = 200\ \mathrm{pc}$ in the $4\ \mathrm{pc}$ run \texttt{R4-hi}, two transfers operate at the same time (Figure~\ref{fig:scale_work_stress}).
Kinetic energy passes from the motions above $200\ \mathrm{pc}$ to those below, at $\Pi_{200} = +1.77 \pm 0.81\,\dot{E}_0$ (about $13\%$ of $E_{\mathrm{rot}}/T_{\mathrm{orb}}$), mostly through the compression of the large-scale flow.
In the opposite direction, the motions below $200\ \mathrm{pc}$, where $88\%$ of the Reynolds stress is produced by rotation and shear, add positive Reynolds stress to the larger scales at $+5.3\,\dot{E}_0$.
The kinetic energy and the Reynolds stress are different quantities that obey separate equations, so the upward supply of stress is not an inverse cascade of energy.
Both transfers weaken or reverse in the control run \texttt{R4-axi}, and the same pattern holds for filter widths down to $50\ \mathrm{pc}$ (Figure~\ref{fig:spectrum_bidirectional_flow}).
We first define the two quantities (Section~\ref{sec:scales_defs}), then give the budgets of the kinetic energy and of the Reynolds stress (Sections~\ref{sec:scales_ke} and \ref{sec:scales_stress}) and their dependence on the filter width (Section~\ref{sec:scales_width}).

\subsubsection{Definitions}\label{sec:scales_defs}

We apply the Gaussian Favre filtering with a filter width $\ell = 200\ \mathrm{pc}$ (Appendix~\ref{app:filtering_favre}) to the reference run \texttt{R4-hi} and to the control run \texttt{R4-axi}.
This coarse-graining with density-weighted (Favre) filtering is a standard tool for analyzing the transfer of energy across scales in compressible turbulence \citep{Favre1969, Germano1992, Aluie2011, Aluie2012}; it gives the budget of the motions at scales larger than $\ell$ at each position, without assuming that the flow is homogeneous or isotropic.
For \texttt{R4-hi} we use the inner 13 outputs, $t = 65.9\text{--}68.8\ \mathrm{Myr}$, for which the central difference in time is defined.
We call the direction from large to small scales ``downward'' and the direction from small to large scales ``upward.''

The motions below the filter width carry momentum.
This momentum flux is the subfilter stress, $\tilde{\tau}_{\ell,ij} \equiv \widetilde{(u_i u_j)}_\ell - \tilde{U}_{\ell,i}\tilde{U}_{\ell,j}$, where $\bm{u}$ is the non-circular velocity, $\tilde{\bm{U}}_\ell$ is its coarse-grained value, and the tilde denotes the Favre filter (Equation~(\ref{eq:app_pi_ell})).
Its divergence is a force that the small-scale motions exert on the large-scale flow.
This force enters two equations of the large-scale flow, and we measure one term in each.

The first is the kinetic energy equation (Equation~(\ref{eq:app_coarse_ke})).
The work done by the force consists of a spatial transport, which has the form of a divergence, and of an exchange between scales, $-\Pi_\ell$, with $\Pi_\ell \equiv -\bar{\Sigma}_\ell\tilde{\tau}_{\ell,ij}\,\partial\tilde{U}_{\ell,i}/\partial x_j$, where $\bar{\Sigma}_\ell$ is the smoothed surface density.
A positive $\Pi_\ell$ is a downward flux of kinetic energy.
The flux can be divided into two parts according to how the large-scale flow deforms:
\begin{equation}
\Pi_\ell = \Pi_\ell^{\mathrm{comp}} + \Pi_\ell^{\mathrm{shear}}, \qquad
\Pi_\ell^{\mathrm{comp}} \equiv -\tfrac{1}{2}\,\bar{\Sigma}_\ell\,\mathrm{tr}(\tilde{\bm{\tau}}_\ell)\,\nabla_{\mathrm{h}}\cdot\tilde{\bm{U}}_\ell .
\label{eq:pi_comp_shear}
\end{equation}
The compression part $\Pi_\ell^{\mathrm{comp}}$ is the product of the kinetic energy of the motions below $\ell$ per unit area, $\tfrac{1}{2}\bar{\Sigma}_\ell\,\mathrm{tr}(\tilde{\bm{\tau}}_\ell)$, and the rate of convergence of the large-scale flow; it is positive where the large-scale flow converges and negative where it diverges.
The shear part $\Pi_\ell^{\mathrm{shear}}$ is the remainder, in which the anisotropic part of the subfilter stress acts on the shearing deformation of the large-scale flow.
The two parts answer different questions.
The shear part measures the transfer by the straining of small-scale motions, as in a turbulent cascade, whereas the compression part follows the contraction and expansion of the structures that carry the small-scale motions.

The second is the equation of the large-scale Reynolds stress, $\bar{\Sigma}_\ell \tilde{U}_{\ell,R}\tilde{U}_{\ell,\phi}$ (Equation~(\ref{eq:app_reynolds_budget})).
Here the same kind of force changes the correlation between the radial and azimuthal velocities of the large-scale flow.
We call the rate of this change, integrated over the analysis region, the ``upward stress supply from small scales''; it is positive when the motions below $\ell$ add positive Reynolds stress to the larger scales.
It is the azimuthal component of the force multiplied by the large-scale radial velocity, plus the radial component multiplied by the large-scale azimuthal velocity:
\begin{equation}
\mathcal{F}_{\mathrm{up},\ell} \equiv
- \tilde{U}_{\ell,R}\left[\nabla_{\mathrm{h}}\cdot\left(\bar{\Sigma}_\ell\tilde{\bm{\mathcal{T}}}_\ell\right)\right]_\phi
- \tilde{U}_{\ell,\phi}\left[\nabla_{\mathrm{h}}\cdot\left(\bar{\Sigma}_\ell\tilde{\bm{\mathcal{T}}}_\ell\right)\right]_R
\label{eq:upward_stress_supply}
\end{equation}
(the two terms in the second line of the right-hand side of Equation~(\ref{eq:app_reynolds_budget})), where $\nabla_{\mathrm{h}}\cdot$ is the divergence in the plane of the disk and $[\ ]_R$ and $[\ ]_\phi$ denote the radial and azimuthal components.
The stress in this equation, $\tilde{\bm{\mathcal{T}}}_\ell$ (Equation~(\ref{eq:app_stress_full})), is computed from the vertically integrated momentum flux; in addition to $\tilde{\bm{\tau}}_\ell$, it includes the variation of the velocity with height at the same position and a part that arises from smoothing the mean rotation.
Unlike the kinetic energy, the Reynolds stress is not conserved in the exchange between scales, and we have not measured the budget of the stress carried by the motions below $\ell$.
The name therefore means only that the force arising from the velocity correlations at scales below $\ell$ contributes positively to the Reynolds stress of the large-scale flow; it does not mean that stress removed from the small scales is carried to the large scales.

The flux $\Pi_\ell$ and the supply $\mathcal{F}_{\mathrm{up},\ell}$ are thus different terms in two separate equations, and their signs are not tied to each other.
The kinetic energy is the sum of the squares of the velocity components, whereas the Reynolds stress $\rho\,\delta v_R\,\delta v_\phi$ is a correlation that can be positive or negative.
A positive upward stress supply therefore does not mean that kinetic energy flows from small to large scales.

\subsubsection{Kinetic Energy Budget}\label{sec:scales_ke}

Figure~\ref{fig:scale_work_stress}(a) shows four terms of the kinetic energy equation of the large-scale ($> 200\ \mathrm{pc}$) non-circular flow; positive values are gains of this flow.
In \texttt{R4-hi}, the flow gains energy from the work done by the non-axisymmetric self-gravity, $W_{\mathrm{flow,non}} = +3.1 \pm 0.8\,\dot{E}_0$, and from the direct extraction from the shear at large scales, $\mathcal{S}_{\mathrm{rot},200} = +0.3 \pm 0.1\,\dot{E}_0$.
It loses energy through the work done by the axisymmetric self-gravity, $W_{\mathrm{flow,axi}} = -0.8 \pm 0.1\,\dot{E}_0$ (Section~\ref{sec:sources_gravity}), and through the exchange with the scales below $200\ \mathrm{pc}$, $-\Pi_{200} = -1.77 \pm 0.81\,\dot{E}_0$: the flux of kinetic energy is downward.
In the control run \texttt{R4-axi} over the same interval, the work done by the non-axisymmetric self-gravity vanishes and the exchange term reverses to $+2.2 \pm 0.9\,\dot{E}_0$.
The remaining terms of the budget and its residual are listed in Table~\ref{tab:app_multiscale_budget}.

The division of the flux into its compression and shear parts (Equation~(\ref{eq:pi_comp_shear})) is not shown in the figure; the values are given in Table~\ref{tab:app_jeans_stress}.
In \texttt{R4-hi} the compression part is $+1.45 \pm 0.56\,\dot{E}_0$ and the shear part is $+0.32 \pm 0.25\,\dot{E}_0$, so about $80\%$ of the downward flux at $4\ \mathrm{pc}$ is the compression part.
The shear part is positive in all 21 outputs of the long run \texttt{R4}, although it fluctuates in the shorter interval of \texttt{R4-hi} (positive in 9 of the 13 outputs); it keeps its sign when the grid is refined, whereas the compression part does not (Section~\ref{sec:scales_convergence_summary}).
In \texttt{R4-axi}, the reversal is in the compression part ($-2.80 \pm 0.77\,\dot{E}_0$), which follows the expansion of the clumps, and the shear part remains positive ($+0.48 \pm 0.08\,\dot{E}_0$).\footnote{The sum of the two parts in \texttt{R4-axi}, $\Pi_{200} = -2.32 \pm 0.81\,\dot{E}_0$, is integrated over the annuli without the Helmholtz decomposition used for Figure~\ref{fig:scale_work_stress}(a); it agrees with the value of the figure, $-\Pi_{200} = +2.2 \pm 0.9\,\dot{E}_0$, within the errors.}

To compare the rates with the rotation, we use the rotational kinetic energy of the gas in the analysis region, $E_{\mathrm{rot}} \equiv \sum \tfrac{1}{2} M V_{\mathrm{rot}}^2 = 6.8 \times 10^{12}\ M_\odot\,(\mathrm{km\ s^{-1}})^2$, and the mass-weighted mean orbital period, $T_{\mathrm{orb}} \equiv 2\pi/\langle\Omega\rangle_M \simeq 48.7\ \mathrm{Myr}$ (both from the 15 outputs of \texttt{R4-hi} in $300 \le R < 1800\ \mathrm{pc}$ and $|z| < 256\ \mathrm{pc}$), so that $E_{\mathrm{rot}}/T_{\mathrm{orb}} = 13.7\,\dot{E}_0$.
The downward flux $\Pi_{200}$ of \texttt{R4-hi} is about $13\%$ of this rate.
The same flux measured with the sum over patches of side $200\ \mathrm{pc}$, $\Pi_{200}^{\mathrm{patch}} = +1.7 \pm 0.8\,\dot{E}_0$, agrees with it within the errors (Table~\ref{tab:mk04_comparison}).

\subsubsection{Reynolds Stress Budget}\label{sec:scales_stress}

Figure~\ref{fig:scale_work_stress}(b) shows three terms of the Reynolds stress equation: the production by rotation and shear at scales below $200\ \mathrm{pc}$, $P_{\mathrm{rot},<200}$, and above $200\ \mathrm{pc}$, $P_{\mathrm{rot},>200}$, and the upward stress supply across $200\ \mathrm{pc}$, $\mathcal{F}_{\mathrm{up},200}$.
In \texttt{R4-hi}, $P_{\mathrm{rot},<200} = +9.8 \pm 0.9\,\dot{E}_0$ and $P_{\mathrm{rot},>200} = +1.3 \pm 0.1\,\dot{E}_0$.
Their sum, $+11.1 \pm 0.9\,\dot{E}_0$, is the production summed over all cells (Section~\ref{sec:sources_production}); the flow smoothed over $200\ \mathrm{pc}$ thus carries $12\%$ of it, and the remaining $88\%$ is due to motions on scales below $200\ \mathrm{pc}$ and to the variation of the velocity with height at the same position.
The upward stress supply is $\mathcal{F}_{\mathrm{up},200} = +5.31 \pm 0.15\,\dot{E}_0$.
In the control run \texttt{R4-axi}, the three terms fall, in the same interval, to $P_{\mathrm{rot},<200} = +2.3 \pm 1.1$, $P_{\mathrm{rot},>200} = +0.3 \pm 0.2$, and $\mathcal{F}_{\mathrm{up},200} = +1.2 \pm 0.7\,\dot{E}_0$.
In its extended interval, $t = 69.6\text{--}73.0\ \mathrm{Myr}$ (not shown in the figure), all three are negative: $-0.6 \pm 0.1$, $-1.0 \pm 0.1$, and $-1.2 \pm 0.1\,\dot{E}_0$.

The other terms of the budget of the large-scale Reynolds stress are not shown in the figure; they are listed in Table~\ref{tab:app_multiscale_budget}.
In this budget, $\mathcal{F}_{\mathrm{up},200}$ is the largest positive term.
Together with the in-plane pressure-gradient term, $+2.1\,\dot{E}_0$, and $P_{\mathrm{rot},>200}$, it balances the negative contribution of the non-axisymmetric self-gravity, $-7.3\,\dot{E}_0$.
Integration by parts divides $\mathcal{F}_{\mathrm{up},200}$ into a transport across the inner and outer edges of the annulus, $+0.06 \pm 0.03\,\dot{E}_0$, and a part inside the annulus, in which the subfilter stress multiplies the gradients of the large-scale velocity, $+5.26 \pm 0.14\,\dot{E}_0$; the supply is thus not a boundary effect.
Its further divisions, by the variation of the velocity with height and by the smoothing of the mean rotation, are given in Appendix~\ref{app:filtering_favre}.
When the cells of dense clumps with $n_{\mathrm{H}} \ge 10^4\ \mathrm{cm^{-3}}$ are excluded, $\mathcal{F}_{\mathrm{up},200}$ decreases to $+1.92\,\dot{E}_0$ but remains positive in the mean of \texttt{R4-hi} (Appendix~\ref{app:jeans_cancellation}).

The residual of this budget, $-0.22 \pm 0.02\,\dot{E}_0$, is $1.3\%$ of the sum of the absolute values of the terms, but about one third of the net rate of change of the large-scale stress, $+0.60 \pm 0.20\,\dot{E}_0$ (Table~\ref{tab:app_multiscale_budget}); we therefore draw no conclusion from the net rate of change.
The residual has the same sign in all 13 outputs, is about ten times smaller in \texttt{R4-axi} at the same output interval, and does not become smaller when the cells with $n_{\mathrm{H}} \ge 10^4\ \mathrm{cm^{-3}}$ are excluded ($+0.41 \pm 0.11\,\dot{E}_0$); we have not identified its origin.

\begin{figure*}[htbp]
\centering
\includegraphics[width=0.96\textwidth]{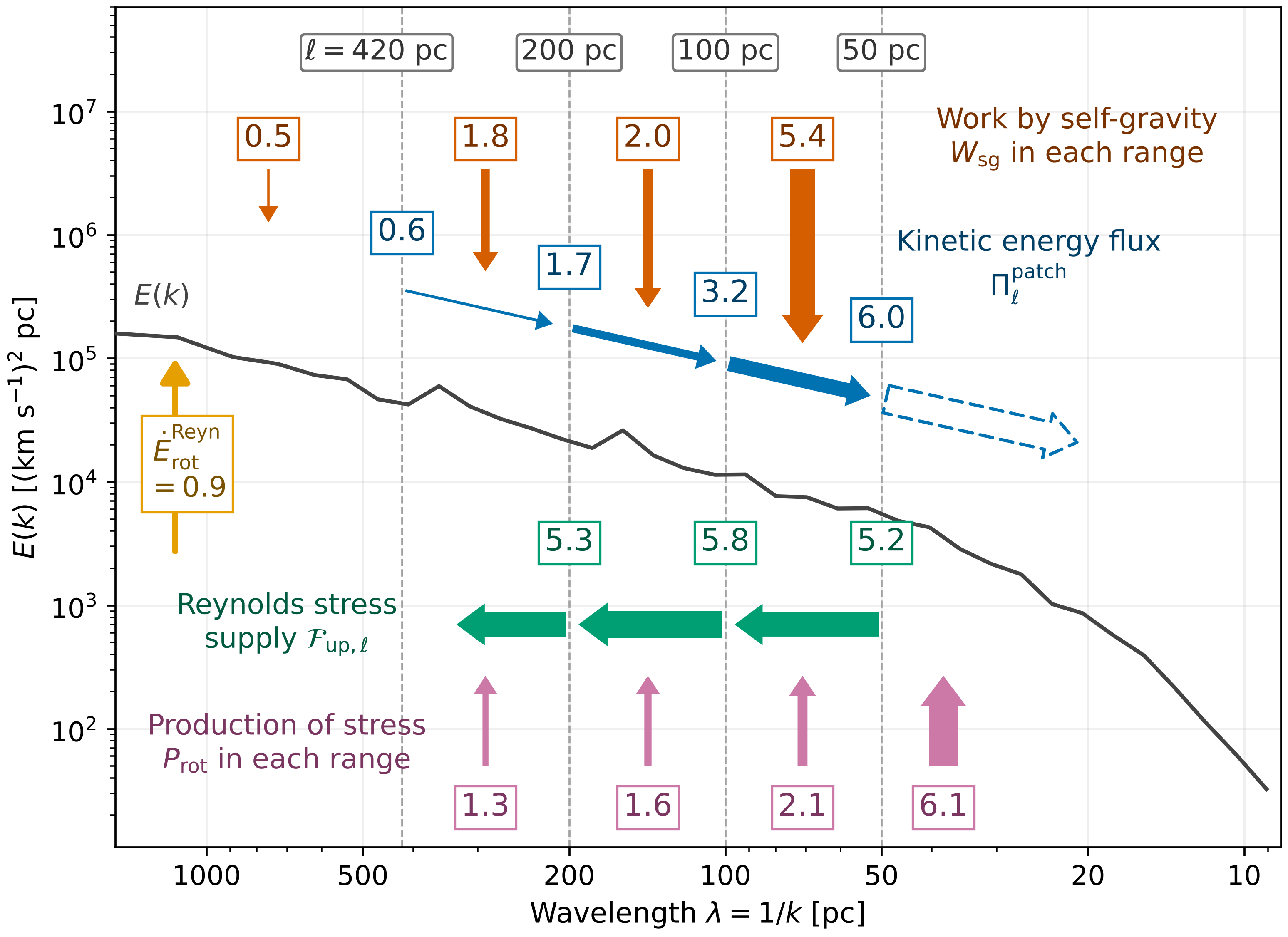}
\caption{Schematic diagram of the transfers across scales, drawn on a spectrum $E(k)$ of \texttt{R2} ($\lambda = 1/k$). The spectrum is from an earlier output than that of Figure~\ref{fig:espec_4_2_1} and serves only as a backdrop. The numbers are rates measured in \texttt{R4-hi} in units of $\dot{E}_0$ (central values; for the errors, see Table~\ref{tab:mk04_comparison} and the text), and the widths of the arrows are proportional to the rates. The vertical dashed lines mark the filter widths $\ell = 420$, $200$, $100$, and $50\ \mathrm{pc}$; the correspondence between $\ell$ and $\lambda$ is schematic. Blue: downward flux of kinetic energy across each $\ell$, measured with the sum over patches, $\Pi_\ell^{\mathrm{patch}}$ (compare $\Pi_{200} = 1.77$ from the integral over annuli in Figure~\ref{fig:scale_work_stress}(a)); the dashed open arrow below $50\ \mathrm{pc}$ is not measured. Orange: work done on the flow by the whole self-gravity (axisymmetric and non-axisymmetric parts), $W_{\mathrm{sg}}$, in each range of scales, measured with the sum over patches; it is not the work by the non-axisymmetric self-gravity on the flow above $200\ \mathrm{pc}$, $W_{\mathrm{flow,non}}$, of Table~\ref{tab:app_jeans_stress}. Green: upward stress supply $\mathcal{F}_{\mathrm{up},\ell}$ (Equation~(\ref{eq:upward_stress_supply})). Purple: production of the Reynolds stress by rotation and shear, $P_{\mathrm{rot}}$, in each range of scales. Yellow: extraction from the rotation by the shear, $\dot{E}_{\mathrm{rot}}^{\mathrm{Reyn}}$. Terms of the two budgets that are not shown account for the differences between successive arrows (Section~\ref{sec:scales_bidirectional}). The blue and orange arrows show values at a cell size of $4\ \mathrm{pc}$; about $80\%$ of the flux is its compression part, which, like the work by the self-gravity, changes sign shortly after the refinement to $1\ \mathrm{pc}$ (Section~\ref{sec:scales_convergence_summary}).\label{fig:spectrum_bidirectional_flow}}
\end{figure*}

\subsubsection{Transfer of Energy and Stress across Scales}\label{sec:scales_width}

Figure~\ref{fig:spectrum_bidirectional_flow} collects the rates measured in \texttt{R4-hi} at filter widths from $420$ to $50\ \mathrm{pc}$ and shows how the downward flux of kinetic energy and the upward supply of the Reynolds stress are linked through the shear of the differential rotation.
The diagram is schematic in two respects.
The correspondence between the Fourier wavelength $\lambda$ and the filter width $\ell$ is approximate, and the spectrum and the rates use different velocity fields: for the spectrum, the annular means of both the radial and the azimuthal velocity are subtracted and no surface-density weight is applied (Section~\ref{sec:velocity}), whereas the rates are measured for the Favre-filtered velocity from which only the mean rotation is subtracted (Appendix~\ref{app:filtering_favre}).
All values at $\ell = 50\ \mathrm{pc}$ are for a width of about 12 cells, where the numerical dissipation begins to matter.

The blue arrows show the downward flux of kinetic energy measured with the sum over patches, $\Pi_\ell^{\mathrm{patch}}$.
It increases toward small scales: $+0.6 \pm 0.3$, $+1.7 \pm 0.8$, $+3.2 \pm 1.2$, and $+6.0 \pm 1.5\,\dot{E}_0$ at $\ell = 420$, $200$, $100$, and $50\ \mathrm{pc}$ (Table~\ref{tab:mk04_comparison}).
The orange arrows show the work done on the flow by the self-gravity in each range of scales, $W_{\mathrm{sg}}$: $0.5\,\dot{E}_0$ above $420\ \mathrm{pc}$, and $1.8$, $2.0$, and $5.4\,\dot{E}_0$ at $200\text{--}420$, $100\text{--}200$, and $50\text{--}100\ \mathrm{pc}$ (central values; the errors are given in Table~\ref{tab:mk04_comparison}).
In the $4\ \mathrm{pc}$ run the self-gravity thus does positive work on the flow in every range of scales, and in each range this work exceeds the increase of the flux across the range ($1.1$, $1.5$, and $2.8\,\dot{E}_0$): energy is added to the flow at the intermediate scales as well as at the largest ones.
The difference is removed by the other terms of the kinetic energy budget, which are not shown in the figure.

The purple arrows show the production of the Reynolds stress by rotation and shear in each range of scales, $P_{\mathrm{rot}}$.
It is larger at smaller scales: $+1.3 \pm 0.1\,\dot{E}_0$ above $200\ \mathrm{pc}$, $+1.6 \pm 0.3\,\dot{E}_0$ at $100\text{--}200\ \mathrm{pc}$, $+2.1 \pm 0.3\,\dot{E}_0$ at $50\text{--}100\ \mathrm{pc}$, and $+6.1 \pm 0.5\,\dot{E}_0$ ($55\%$ of the total) below $50\ \mathrm{pc}$.
The value below $50\ \mathrm{pc}$ is the production summed over all three-dimensional cells minus the cumulative value for the vertically integrated field smoothed over $50\ \mathrm{pc}$; it therefore includes the part due to the variation of the velocity with height at the same position (about $1.8\,\dot{E}_0$).
The green arrows show the upward stress supply, $\mathcal{F}_{\mathrm{up},\ell}$: $+5.31 \pm 0.15$, $+5.84 \pm 0.48$, and $+5.2 \pm 1.0\,\dot{E}_0$ across $\ell = 200$, $100$, and $50\ \mathrm{pc}$.
It is thus nearly constant over $50\text{--}200\ \mathrm{pc}$ within the errors.
Because stress is produced in every range of scales, the nearly constant supply means that the other terms of the stress budget, which are not shown in the figure, remove part of it.

The yellow arrow closes the loop.
The shear of the differential rotation acts on the positive stress maintained in this way and extracts $\dot{E}_{\mathrm{rot}}^{\mathrm{Reyn}} = +0.94 \pm 0.32\,\dot{E}_0$ from the rotational energy (volume integral in \texttt{R4-hi}; Section~\ref{sec:sources_stress}), of which $+0.3\,\dot{E}_0$ is the direct extraction at scales above $200\ \mathrm{pc}$, $\mathcal{S}_{\mathrm{rot},200}$ of Figure~\ref{fig:scale_work_stress}(a).

\subsection{Constraints from the Jeans Floor and the Spatial Resolution}\label{sec:scales_convergence_summary}

One part of criticism (iii) of MK04 (Section~\ref{sec:intro_mk04}) is that the results may be distorted by the artificial support of dense structures that cannot collapse below the grid scale; the other part, the omission of the stellar component, is discussed in Section~\ref{sec:disc_models}.
In our model, this support is the Jeans floor of Equation~(\ref{eq:jeans_floor}).
Our answer has two parts.
The criticism applies to the magnitudes: the terms of the Reynolds stress budget are dominated by the dense clumps supported by the floor, and their values change with the cell size.
It does not apply to the signs of the terms of the stress budget, of the extraction from the shear, or of the shear part of the kinetic energy flux, which are the same at $4$, $2$, and $1\ \mathrm{pc}$.
The compression part of the flux and the net work done by the non-axisymmetric self-gravity are the exception: their signs are not settled.
The six points below summarize the evidence; the details are given in Appendix~\ref{app:jeans_cancellation} and Table~\ref{tab:app_jeans_stress}.

(1) The interiors of the dense clumps are not a net source of energy.
The sum of $\rho\,\bm{v}\cdot\bm{g}_{\mathrm{sg}}$ over all cells in the analysis region ($+75\,\dot{E}_0$ in \texttt{R4}) is far larger than the rate of decrease of the self-gravitational binding energy ($+2.8\,\dot{E}_0$), but most of the excess arises inside the clumps, where the negative work done by the pressure gradient cancels it.

(2) At $4\ \mathrm{pc}$, the upward stress supply remains positive without the dense gas; at $1\ \mathrm{pc}$ it does not.
When the cells with $n_{\mathrm{H}} \ge 10^4\ \mathrm{cm^{-3}}$ are excluded, the supply at $\ell = 200\ \mathrm{pc}$ decreases from $+5.3$ to $+1.9\,\dot{E}_0$ (by about $64\%$) and the pressure-gradient term from $+2.1$ to $+0.1\,\dot{E}_0$.
The dense clumps thus carry most of these two terms, but not all of the upward supply.
In the short refined runs, the supply without the dense cells is $+0.47 \pm 0.14$, $+0.31 \pm 0.16$, and $-0.20 \pm 0.04\,\dot{E}_0$ in \texttt{R4-sync}, \texttt{R2}, and \texttt{R1}, while the excluded mass fraction rises from $41\%$ to $59\%$: at $1\ \mathrm{pc}$ the supply comes entirely from the dense gas.

(3) The signs of the terms of the stress budget and the form of their balance are the same at $4$, $2$, and $1\ \mathrm{pc}$.
The magnitudes grow by factors of $1.3\text{--}1.8$ from $4$ to $2\ \mathrm{pc}$ (\texttt{R4-sync} and \texttt{R2} at the same times) and do not grow further from $2$ to $1\ \mathrm{pc}$ ($0.87\text{--}0.98$ times the values in \texttt{R2}; Table~\ref{tab:app_jeans_stress}).
The values of the stress budget given in this paper are those at $4\ \mathrm{pc}$.
Because the refined runs take over the flow of \texttt{R4} and advance it by only $1\text{--}2\ \mathrm{Myr}$, they test the response to a change in the internal structure of the clumps; they do not show that the large-scale flow is independent of the cell size.

(4) The extraction from the shear is carried by the Reynolds stress at all three cell sizes, and the extraction by the gravitational stress is consistent with zero.
The extraction by the Reynolds stress is $\dot{E}_{\mathrm{rot}}^{\mathrm{Reyn}} = +1.38 \pm 0.09$, $+1.57 \pm 0.27$, and $+2.00 \pm 0.08\,\dot{E}_0$ in \texttt{R4-sync}, \texttt{R2}, and \texttt{R1}.
The increase along this sequence reflects the growth of the rate with time rather than the cell size: the outputs of \texttt{R1} are later than those of the other two runs, and at the same time ($t = 79.48\ \mathrm{Myr}$) the rate is $+1.87\,\dot{E}_0$ at both $2$ and $1\ \mathrm{pc}$.
In units of $E_{\mathrm{rot}}/T_{\mathrm{orb}} = 13.7\,\dot{E}_0$ (the value of \texttt{R4-hi}), the extraction is about $8\%$ in the main analysis interval of \texttt{R4} ($+1.05\,\dot{E}_0$) and about $15\%$ in the three outputs of \texttt{R1}.

(5) Because the model does not include star formation, about $60\%$ of the gas mass is in dense gas supported by the Jeans floor ($62\%$ of the mass in $0.5\%$ of the volume in \texttt{R4}).
At a smaller cell size the floor-supported gas holds nearly the same mass in a smaller volume: $52\%$, $49\%$, and $48\%$ of the mass in $0.45\%$, $0.19\%$, and $0.11\%$ of the volume in \texttt{R4-sync}, \texttt{R2}, and \texttt{R1}.
The weight of the floor-supported gas in the budgets is therefore larger than it would be in a disk in which star formation consumes the dense gas.

(6) The shear part of the kinetic energy flux keeps its sign when the grid is refined; the compression part and the net work done by the non-axisymmetric self-gravity do not (all at $\ell = 200\ \mathrm{pc}$; Table~\ref{tab:app_jeans_stress}).
The shear part is $+0.39 \pm 0.06$, $+0.44 \pm 0.05$, and $+0.67 \pm 0.09\,\dot{E}_0$ in \texttt{R4-sync}, \texttt{R2}, and \texttt{R1}, and it remains positive when the surroundings of the six most massive complexes are excluded.
The compression part is $+0.95 \pm 0.17$, $+0.49 \pm 0.60$, and $-1.63 \pm 0.05\,\dot{E}_0$ in the same three runs, and the net work is $+1.79 \pm 0.27$, $+0.84 \pm 1.00$, and $-2.35 \pm 0.45\,\dot{E}_0$: both are positive at $4\ \mathrm{pc}$, uncertain at $2\ \mathrm{pc}$, and negative at $1\ \mathrm{pc}$.
Like the extraction by the gravitational stress (Section~\ref{sec:sources_stress}; Figure~\ref{fig:stress_map}), the net work is a small residual of contributions of opposite sign from different places in the disk (Section~\ref{sec:sources_gravity}), so its sign can change without a change in the local behavior.
The change of sign is not specific to $1\ \mathrm{pc}$: in the two later outputs of \texttt{R2} ($t = 79.48$ and $79.96\ \mathrm{Myr}$, $2.6$ and $3.0\ \mathrm{Myr}$ after its refinement), the compression part is also negative ($-0.37 \pm 0.08\,\dot{E}_0$) while the shear part stays positive ($+0.55\,\dot{E}_0$).
Nor is it established as a steady property: most of the negative values at $1\ \mathrm{pc}$ come from the two most massive complexes, which are supported by the Jeans floor and expand after the refinement, and the outputs of \texttt{R1} cover only $0.6\text{--}1.2\ \mathrm{Myr}$ after the refinement, shorter than the dynamical time of these complexes (about $4\ \mathrm{Myr}$).
We therefore cannot decide from the present runs whether the positive values measured at $4\ \mathrm{pc}$ hold at higher resolution (Section~\ref{sec:sources_gravity}).

\section{Discussion}\label{sec:discussion}

\subsection{The MK04 Dissipation-Rate Expression and the Kinetic Energy Flux Across Scales}\label{sec:scales_mk04_failure}

Criticism (ii) of MK04 rests on Equation~(\ref{eq:mk04_diss}), which estimates the rate of energy supply needed to maintain the turbulence.
Used in the usual way, with a single driving scale $L_d = 100\ \mathrm{pc}$ and the full velocity dispersion, it gives a rate about ten times the kinetic energy flux measured in our disk.
The reason is not the form of the expression, a kinetic energy divided by a crossing time, but its inputs.
The disk has no single driving scale, and the full velocity dispersion ($37\ \mathrm{km\ s^{-1}}$) is paired with a length of $100\ \mathrm{pc}$, although the motions below $100\ \mathrm{pc}$ have a smaller velocity ($u_\ell \simeq 26\ \mathrm{km\ s^{-1}}$; Table~\ref{tab:mk04_comparison}) and the rate scales as the cube of the velocity.
When the expression is applied scale by scale, with the velocity of the motions below each scale, it agrees with the measured flux within a factor of $2\text{--}3$ at $100\ \mathrm{pc}$ and below.
The expression is therefore a reasonable estimate of the flux across a given scale; what fails is its use with a single $L_d$ and the full velocity dispersion to obtain the supply rate required by the whole disk.
The details follow.

Equation~(\ref{eq:mk04_diss}), which follows Equations~(42) and (43) of MK04, makes two assumptions.
One is that the turbulence is driven at a single driving scale $L_d$, and the other is that its kinetic energy is lost in a crossing time $\tau_d = L_d/\sigma$.
Substituting $L_d = 100\ \mathrm{pc}$, which MK04 used as an example, and the full non-circular motion of \texttt{R4-hi} (the three-dimensional rms velocity $\sigma = 37\ \mathrm{km\ s^{-1}}$ after subtraction of the annular-mean rotation) into the expression gives a required energy supply rate of $26.5 \pm 0.7\,\dot{E}_0$.
This is about $8$ times the measured kinetic energy flux across the filter width $\ell = 100\ \mathrm{pc}$ and about $15$ times the flux across $\ell = 200\ \mathrm{pc}$.

The first reason for this difference is that the disk has no single driving scale (Figure~\ref{fig:spectrum_bidirectional_flow}).
As shown in Table~\ref{tab:mk04_comparison}, the flux $\Pi_\ell^{\mathrm{patch}}$ increases nearly in inverse proportion to $\ell$, from $0.6\,\dot{E}_0$ at $\ell = 420\ \mathrm{pc}$ to $6.0\,\dot{E}_0$ at $50\ \mathrm{pc}$.
The self-gravity does positive work on the flow in every range of scales, $200\text{--}420$, $100\text{--}200$, and $50\text{--}100\ \mathrm{pc}$ ($1.8$, $2.0$, and $5.4\,\dot{E}_0$, respectively).
Both parts of the flux increase toward small scales: in \texttt{R4}, the compression part is $0.24$, $0.96$, $2.05$, and $4.23\,\dot{E}_0$ and the shear part is $0.05$, $0.18$, $0.21$, and $0.67\,\dot{E}_0$ at $\ell = 420$, $200$, $100$, and $50\ \mathrm{pc}$ (sums over patches).
The values of $\Pi_\ell^{\mathrm{patch}}$ and of the work by the self-gravity in Table~\ref{tab:mk04_comparison} are for a cell size of $4\ \mathrm{pc}$; the compression part, which makes up about $80\%$ of the flux, and the work change sign in the first $1.2\ \mathrm{Myr}$ after the refinement to $1\ \mathrm{pc}$ (Section~\ref{sec:scales_convergence_summary}).
If the turbulence were driven at a single scale and carried to smaller scales with a constant flux, $\Pi_\ell^{\mathrm{patch}}$ would be independent of $\ell$, which is not the case.
If we solve for the $L_d$ at which the expression equals the measured flux, we obtain about $8\text{--}10$ times $\ell$ at every $\ell$, rather than a single value.

\begin{deluxetable*}{ccccccccc}[htbp]
\tabletypesize{\scriptsize}
\setlength{\tabcolsep}{3.4pt}
\tablecaption{Kinetic Energy Flux at Each Filter Width $\ell$ and Values of Equation~(\ref{eq:mk04_diss}) (after MK04) Applied to That Width\label{tab:mk04_comparison}}
\tablewidth{\textwidth}
\tablehead{
  \colhead{Run} &
  \colhead{$\ell$ ($\mathrm{pc}$)} &
  \colhead{Work by self-gravity $W_{\mathrm{sg}}$} &
  \colhead{$\Pi_\ell^{\mathrm{patch}}$} &
  \colhead{$u_\ell$ ($\mathrm{km\ s^{-1}}$)} &
  \colhead{$\ell/u_\ell$ ($\mathrm{Myr}$)} &
  \colhead{$E_{<\ell}/I_\ell$ ($\mathrm{Myr}$)} &
  \colhead{$\dot{E}_{\mathrm{MK}}(\ell)$} &
  \colhead{$\dot{E}_{\mathrm{MK}}/\Pi_\ell^{\mathrm{patch}}$}
}
\startdata
\texttt{R4-hi} & $50$ & $5.4 \pm 1.4$ & $6.0 \pm 1.5$ & $21.2 \pm 0.4$ & $2.3$ & $3.8 \pm 0.9$ & $10.0 \pm 0.5$ & $1.7$ \\
\texttt{R4-hi} & $100$ & $2.0 \pm 0.8$ & $3.2 \pm 1.2$ & $25.7 \pm 0.4$ & $3.8$ & $9.5 \pm 3.1$ & $8.8 \pm 0.4$ & $2.7$ \\
\texttt{R4-hi} & $200$ & $1.8 \pm 0.5$ & $1.7 \pm 0.8$ & $28.9 \pm 0.4$ & $6.8$ & $17.5 \pm 4.9$ & $6.2 \pm 0.2$ & $3.6$ \\
\texttt{R4-hi} & $420$ & $0.5 \pm 0.3$ & $0.6 \pm 0.3$ & $31.5 \pm 0.4$ & $13.0$ & $36.2 \pm 3.5$ & $3.3 \pm 0.1$ & $5.5$ \\
\hline
\texttt{R4} & $50$ & $4.9 \pm 0.7$ & $4.9 \pm 0.6$ & $18.6 \pm 2.0$ & $2.7$ & $3.5 \pm 0.3$ & $7.3 \pm 1.9$ & $1.5$ \\
\texttt{R4} & $100$ & $1.8 \pm 0.2$ & $2.3 \pm 0.3$ & $22.4 \pm 2.5$ & $4.5$ & $9.9 \pm 1.5$ & $6.3 \pm 1.8$ & $2.8$ \\
\texttt{R4} & $200$ & $1.2 \pm 0.3$ & $1.1 \pm 0.2$ & $25.2 \pm 3.0$ & $8.1$ & $19.4 \pm 2.0$ & $4.4 \pm 1.3$ & $3.9$ \\
\texttt{R4} & $420$ & $0.2 \pm 0.2$ & $0.3 \pm 0.1$ & $27.4 \pm 3.5$ & $15.8$ & $36.0 \pm 4.1$ & $2.4 \pm 0.7$ & $8.2$ \\
\enddata
\tablecomments{The rates of work and the kinetic energy flux ($\Pi_\ell^{\mathrm{patch}} > 0$ denotes a downward flux from large to small scales) are in units of $\dot{E}_0 \equiv 6.44\times 10^{39}\ \mathrm{erg\ s^{-1}}$. The errors are standard errors corrected for autocorrelation; the values are averages over 15 outputs for \texttt{R4-hi} and 21 outputs for \texttt{R4}. The values are sums over the patches whose centers lie in $R = 300\text{--}1800\ \mathrm{pc}$ (height $|z| < 256\ \mathrm{pc}$), and differ in the region of integration and in the number of outputs from $\Pi_{200}$ in Section~\ref{sec:scales_bidirectional}.
The column ``Work by self-gravity $W_{\mathrm{sg}}$'' gives the work done by the full self-gravity, including its axisymmetric component, on the flow at scales between $\ell$ of that row and the next larger filter width (the row for $\ell = 50\ \mathrm{pc}$ is for $50\text{--}100\ \mathrm{pc}$, and that for $420\ \mathrm{pc}$ is for scales above $420\ \mathrm{pc}$). In $u_\ell \equiv (2E_{<\ell}/M_\ell)^{1/2}$, $E_{<\ell}$ and $M_\ell$ are the kinetic energy of the residual mass-weighted vertical mean in-plane velocity below the Gaussian filter width $\ell$ and the smoothed gas mass, summed over the valid $200\ \mathrm{pc}$ patches (excluding vertical motions and variations of the velocity with height at the same position).
The quantity $I_\ell$ is the input rate to motions at scales below $\ell$, defined as the sum of the transfer from the larger-scale flow, $\Pi_{\mathrm{flow}}$, the transfer from the rotation, $\Pi_{\mathrm{rot}}$, and the work done by the external gravity, $W_{\mathrm{ext,sub}}$; it does not include the work done directly on the small-scale motions by the self-gravity.
Here $\dot{E}_{\mathrm{MK}}(\ell) \equiv \frac{1}{2}M_\ell u_\ell^3/\ell$, and the last column is the ratio of the time averages.}
\end{deluxetable*}

The second reason is the velocity used in the expression; to show this, we apply the expression scale by scale.
From the kinetic energy at scales below the filter width $\ell$, $E_{<\ell}$, and the corresponding mass $M_\ell$, we define the velocity $u_\ell \equiv (2E_{<\ell}/M_\ell)^{1/2}$ and substitute $L_d = \ell$ and $\sigma = u_\ell$ into the expression.
This estimate is $1.7$, $2.7$, $3.6$, and $5.5$ times the measured $\Pi_\ell^{\mathrm{patch}}$ at $\ell = 50$, $100$, $200$, and $420\ \mathrm{pc}$, respectively.
A comparison in terms of timescales gives the same result.
The time obtained by dividing $E_{<\ell}$ by the input rate to that scale is $1.6\text{--}2.8$ times the crossing time $\ell/u_\ell$.
The input rate used here does not include the work done directly on these motions by the self-gravity (Table~\ref{tab:mk04_comparison}), so this time is not the time in which the kinetic energy is converted into heat.
In \texttt{R4-axi}, in which the self-gravity is replaced by its fixed axisymmetric component, the decay time of the turbulent kinetic energy (about $11\ \mathrm{Myr}$ from a regression over the first 15 outputs; Figure~\ref{fig:s1_vs_s3a_gravity}(b)) is also about $1.6$ times the crossing time at $\ell = 200\ \mathrm{pc}$, within the same range.
This decay time, however, is fitted to the three-dimensional turbulent kinetic energy in a different region ($300 \le R < 1500\ \mathrm{pc}$, $|z| < 512\ \mathrm{pc}$) over only $3.42\ \mathrm{Myr}$ starting at $t = 65.65\ \mathrm{Myr}$, so the agreement is only indicative.

Thus, when $u_\ell$ is used, the MK04 estimate agrees with the measured flux within a factor of $2\text{--}3$ at $100\ \mathrm{pc}$ and below.

Three points limit the precision of these ratios; they do not change the two results above.
First, the values in the table are sums over the patches in $R = 300\text{--}1800\ \mathrm{pc}$, and a small number of patches carry most of the sum.
Patches with a positive flux make up $50\text{--}60\%$ of the total, and the top $10\%$ of the patches in magnitude account for $60\text{--}90\%$ of the sum of the absolute values.
Second, $\ell = 50\ \mathrm{pc}$ is about 12 times the cell size of $4\ \mathrm{pc}$, a width at which numerical dissipation begins to matter.
Third, what our runs measure is the flux of kinetic energy transferred across scales, not the dissipation rate at which kinetic energy turns into heat over the whole disk.
The ratios given above are therefore comparisons of the expression with the flux across particular filter widths; they do not test the total dissipation rate or the time in which the kinetic energy is thermalized.
The long run \texttt{R4} shows the same trends (Table~\ref{tab:mk04_comparison}).
In short, the estimate with a single driving scale exceeds the measured flux by an order of magnitude, and the estimate made scale by scale agrees with it within a factor of a few.

\subsection{Comparison with Earlier Theoretical Models}\label{sec:disc_models}

Our measurements clarify the predictions and ranges of applicability of three earlier models of gravity-driven turbulence, and their relation to models with a live stellar disk, as follows.
\begin{enumerate}
\item \textbf{Gravitational scattering models of discrete molecular clouds} \citep{JogOstriker1988, GammieOstrikerJog1991}: As in these models, gravitational scattering plausibly transfers energy from differential rotation into epicyclic motions in our disk (Section~\ref{sec:sources_production}), although this is an interpretation: we have not measured the contributions of the gravitational and pressure forces to the radial and azimuthal velocity dispersions separately, and the control run does not separate scattering from the loss of the self-gravitational confinement of the clumps (Section~\ref{sec:sources_gravity}). However, our runs also show processes that cannot be represented by rigid-particle approximations or by a picture in which most of the energy of the random motions is dissipated in inelastic encounters between clumps, without a cascade through scales \citep{SanchezSalcedo2001}. In our continuous multiphase fluid, the velocity dispersion ratio stays above the epicyclic value, $\sigma_\phi^2/\sigma_R^2 > \kappa^2/(4\Omega^2)$, and kinetic energy is transferred from large to small scales. The shear part of the flux across $\ell = 200\ \mathrm{pc}$ is downward at all three resolutions, at a few percent of $E_{\mathrm{rot}}/T_{\mathrm{orb}}$; at $4\ \mathrm{pc}$ the total flux is about $13\%$ of $E_{\mathrm{rot}}/T_{\mathrm{orb}}$ across $\ell = 200\ \mathrm{pc}$ and larger across smaller $\ell$, although most of it is associated with the compression of the large-scale flow (Sections~\ref{sec:scales_bidirectional}, \ref{sec:scales_convergence_summary}, and \ref{sec:scales_mk04_failure}). These fluxes quantify the transfer of energy through the resolved scales that \citet{SanchezSalcedo2001} noted had not been quantified. The energy of the random motions is therefore not removed only in encounters between clumps; part of it is transferred from larger to smaller scales. Furthermore, the self-gravity does positive work on the tracer particles in the low- and intermediate-density gas outside the clumps (Figure~\ref{fig:tracers3d_expb}(a)), and a positive fluid Reynolds stress is maintained in the continuous medium.

\item \textbf{Single-phase $\beta$-cooling disk models} \citep{Gammie2001, ShiChiang2014, Riols2017, BethuneLatterKley2021, ZierSpringel2023}: These models set the cooling time proportional to the orbital time ($\beta \equiv t_{\mathrm{cool}}\Omega$). When cooling is slow ($\beta \gtrsim 3$), the disk does not fragment, and shock heating balances cooling in a state with trailing spiral waves \citep{Gammie2001}. In three-dimensional simulations with $\beta \approx 10\text{--}100$, angular momentum transport in this state is dominated by the gravitational stress $T_{R\phi}^{\mathrm{grav}}$ of the spiral waves, which exceeds the fluid stress \citep{ShiChiang2014, Riols2017, BethuneLatterKley2021, ZierSpringel2023}. In our runs, $t_{\mathrm{cool}}\Omega$ does not take a single value. We define $t_{\mathrm{cool}}$ in each cell as the thermal energy density divided by the radiative cooling rate, $e_{\mathrm{th}}/[n_{\mathrm{H}}^2\Lambda(T_g)]$, and include the cells on the Jeans floor. Its volume-weighted median in the main analysis interval of \texttt{R4} ($300 \le R < 1800\ \mathrm{pc}$, $|z| < 256\ \mathrm{pc}$) is about $2 \times 10^{-3}$ in the cold phase ($T_g < 100\ \mathrm{K}$), about $0.2$ in the warm phase ($T_g \approx 10^4\ \mathrm{K}$), and about $3$ in the hot phase ($T_g \ge 10^5\ \mathrm{K}$). Because more than $99\%$ of the gas mass has $t_{\mathrm{cool}}\Omega < 0.1$, our model lies in the fast-cooling regime ($\beta \ll 1$).
The gas fragments into compact dense clumps accompanied by thermal instability, and the product $g_R g_\phi$ of the gravitational field around the clumps nearly cancels in the azimuthal average (Section~\ref{sec:sources_stress}). As a result, the gravitational stress extracts no net energy from the shear in the time average, and the extraction of energy from the shear is carried instead by the Reynolds stress $T_{R\phi}^{\mathrm{Reyn}}$.

\item \textbf{One-dimensional axisymmetric viscous-inflow models} \citep{KrumholzBurkert2010, Forbes2014, Krumholz2018}: These models treat the disk as a one-dimensional system averaged in azimuth. Turbulent energy is supplied by the work of the stress on the differential rotation, written in terms of a steady mass inflow rate $\dot{M}$. The extraction from the shear in our runs has the same origin. Two differences remain. First, because the models assume azimuthal averaging and a steady gravitational potential, the direct work done on the flow by the non-axisymmetric gravitational potential, $-\rho\boldsymbol{v}\cdot\nabla\Phi_{\mathrm{non}}$, does not appear in their equations. In our runs this term is large at all three cell sizes: the contributions from the places where the work is positive and from those where it is negative are each several times the extraction from the shear (Table~\ref{tab:app_jeans_stress}). Its net over the disk is positive at $4\ \mathrm{pc}$, where it is one of the two energy sources (Section~\ref{sec:sources_gravity}), but the net is a small residual of the two contributions and its sign is not established at higher resolution (Section~\ref{sec:scales_convergence_summary}). Second, in a disk of finite radius the mass flux is not a single steady inflow. The net mass flux across the outer edge of the analysis region ($R = 1800\ \mathrm{pc}$) is outward, as expected when a positive stress carries angular momentum outward and the outer disk spreads; this measurement does not constrain the radial flows inside the region (Section~\ref{sec:sources_gravity}), and the self-gravitational binding of the axisymmetric component does not keep strengthening. The turbulence is maintained throughout the main analysis interval of about $41\ \mathrm{Myr}$ under these conditions, which a single $\dot{M}(R)$ cannot describe.

It has also been pointed out that transport-driven models overpredict the velocity dispersion of cold gas in observations \citep{Rizzo2024} and the disk-averaged inflow velocity in cosmological simulations \citep{DuttaChowdhury2025}. Whereas \citet{Rizzo2024} attribute the driving to stellar feedback, our runs show that driving by self-gravity and shear, with no net inflow across the outer edge of the analysis region and no stellar feedback, maintains velocity dispersions of comparable magnitude.

\item \textbf{Models with a live stellar disk} \citep{WadaBabaSaitoh2011, BabaSaitohWada2013}: One part of criticism (iii) of MK04 is that the earlier models of gravity-driven turbulence omitted the stellar component. Our runs do not answer this part directly: they treat the stars as a fixed axisymmetric external field, so the non-axisymmetric gravitational field arises solely from the self-gravity of the gas. What they show is that the Reynolds stress stays positive and the turbulence is maintained even without stellar spiral arms; we attribute this to gravitational scattering by the gas clumps and arms (Section~\ref{sec:sources_production}). In simulations of multiphase gas disks in which the stellar disk is solved with an $N$-body method, nonlinear epicyclic motions of the stars form non-steady stellar spiral arms, and the gas responds to their gravitational field. A live stellar disk would thus add a time-dependent, non-axisymmetric force on the gas; how it changes the stresses and the transfers measured here is left for future work (Section~\ref{sec:disc_limitations}).
\end{enumerate}

\subsection{Scaling to Outer Spiral Disks and Observational Tests}\label{sec:disc_mw_extrapolation}

Our runs model a gas-rich inner disk or dwarf spiral regime with $R < 1.8\ \mathrm{kpc}$ and $f_{\mathrm{gas}} \simeq 0.2\text{--}0.3$. Nevertheless, a simple scaling of the relation $Q_{\mathrm{eff}} = \kappa c_{\mathrm{eff}}/(\pi G\Sigma_{\mathrm{gas}})$ to the solar neighborhood or the outer disks of spiral galaxies (with $R \approx 8\text{--}10\ \mathrm{kpc}$, $\kappa \simeq 39\ \mathrm{km\ s^{-1}\ kpc^{-1}}$, and $\Sigma_{\mathrm{gas}} \approx 10\text{--}13\ M_\odot\ \mathrm{pc}^{-2}$) gives, for $Q_{\mathrm{eff}} = 1.5\text{--}3.0$,
\begin{equation}
  c_{\mathrm{eff}} \simeq \frac{\pi G \Sigma_{\mathrm{gas}} Q_{\mathrm{eff}}}{\kappa} \simeq 5.2\text{--}13.5\ \mathrm{km\ s^{-1}},
  \label{eq:sigma_mw_prediction}
\end{equation}
where $c_{\mathrm{eff}} \equiv \sqrt{c_s^2 + \sigma_R^2}$ is the effective in-plane velocity dispersion (Equation~(\ref{eq:q_eff})), $\Sigma_{\mathrm{gas}}$ is the gas surface density, $\kappa$ is the epicyclic frequency, and $G$ is the gravitational constant. This range overlaps with the \ion{H}{1} velocity dispersions observed by \citet{Tamburro2009}, from $10 \pm 2\ \mathrm{km\ s^{-1}}$ near the optical radius $r_{25}$ down to $5 \pm 2\ \mathrm{km\ s^{-1}}$ at the outermost radii, and with the range of \ion{H}{1} line widths measured in M33 by \citet{Koch2018}, which includes values of about $6\ \mathrm{km\ s^{-1}}$ in the outer disk at $R > 6\ \mathrm{kpc}$.

Agreement in the magnitude of the velocity dispersion alone, however, cannot distinguish the driving mechanism. Equation~(\ref{eq:sigma_mw_prediction}) assumes only that $Q_{\mathrm{eff}}$ is maintained in the range $1.5\text{--}3.0$, independent of what keeps $Q_{\mathrm{eff}}$ there. Both the orbital period and the gravitational contribution of the stellar disk differ between our modeled disk ($R < 1.8\ \mathrm{kpc}$) and the outer disks of spiral galaxies. Moreover, about $75\%$ of the extraction from the shear in our runs occurs at $R < 900\ \mathrm{pc}$ (Section~\ref{sec:sources_stress}), so our results are weighted toward the inner region where the shear is strong.

A quantity that can help to distinguish the driving mechanism is the anisotropy of the velocity dispersion. In our runs, the mass-weighted velocity dispersions are $\sigma_R \simeq 21.0\ \mathrm{km\ s^{-1}}$ and $\sigma_z \simeq 9.9\ \mathrm{km\ s^{-1}}$, giving $\sigma_z/\sigma_R \simeq 0.47$ (means over the annuli; Section~\ref{sec:velocity}). Because these values are mass-weighted over all the gas, they do not correspond directly to the emission-line widths of cold gas. A comparison with observations must account for the values in each thermal phase and for the difference between $\sigma_R$ and $\sigma_\phi$ projected along the line of sight. Self-gravity and shear excite in-plane motions, so the vertical velocity dispersion remains smaller than the in-plane dispersion. In contrast, stellar feedback and bending oscillations of the disk also excite vertical motions.

In observations, the components that enter the line-of-sight velocity dispersion depend on the galaxy inclination $i$. Nearly face-on galaxies ($i \lesssim 20^\circ$) probe mainly $\sigma_z$, whereas more inclined galaxies ($i \gtrsim 45^\circ$) also include $\sigma_R$ and $\sigma_\phi$. Comparing the emission-line widths of cold gas between these two inclination ranges in outer disks with low star formation rates allows $\sigma_z/\sigma_R$ to be estimated. In an inclined galaxy, the in-plane component along the line of sight is mainly $\sigma_\phi$ near the major axis and $\sigma_R$ near the minor axis. A ratio $\sigma_z/\sigma_R \lesssim 0.5$ is consistent with in-plane driving by self-gravity and shear, whereas $\sigma_z \approx \sigma_R$ requires another mechanism that excites vertical motions. The value $0.5$ is a guide taken from the mass-weighted dispersions of all the gas in the present model, not a threshold that identifies the driving mechanism uniquely. The ratio depends little on the phase. For the cold gas alone ($T_g < 100\ \mathrm{K}$), the mass-weighted dispersions in the main analysis interval of \texttt{R4} are $19.7$, $15.7$, and $9.7\ \mathrm{km\ s^{-1}}$ in the radial, azimuthal, and vertical directions, so that the ratio of the vertical to the radial dispersion is $0.49$; with the same mass weighting over the whole analysis region, it is $0.51$ for all the gas ($0.47$ above is the ratio of the means over the annuli). Such a comparison must remove from the line width both the thermal width and the broadening due to differences in rotation velocity within the telescope beam. The latter is larger in more inclined galaxies.

Cloud-scale CO surveys have so far targeted mostly low-inclination disks. At a resolution of $150\ \mathrm{pc}$, they give a median line width of about $5\ \mathrm{km\ s^{-1}}$ in disks and about $20\ \mathrm{km\ s^{-1}}$ in galaxy centers \citep{SchinnererLeroy2024}. These line-of-sight values mainly sample the vertical motions of the CO-emitting gas. They should therefore be compared with our $\sigma_z$, not with $\sigma_R$ or $u_\ell$ (Table~\ref{tab:mk04_comparison}), and they do not yet constrain $\sigma_z/\sigma_R$. Our model corresponds to a molecule-rich inner region: in the Milky Way, the molecular fraction is about $0.8\text{--}0.9$ at $R = 1\text{--}2\ \mathrm{kpc}$ and falls below $0.5$ beyond $R \approx 6\ \mathrm{kpc}$ \citep{Koda2016}. The outer disks considered above are in a different, atom-dominated regime.

\subsection{Scope and Limitations of the Present Model}\label{sec:disc_limitations}

Four limitations should be kept in mind when applying our conclusions to real galaxies.
\begin{enumerate}
\item \textbf{Integration time}: The main analysis interval (about $41\ \mathrm{Myr}$) corresponds to $3.1$ orbits at $R = 325\ \mathrm{pc}$ but to only $0.73$ orbits at $1.0\ \mathrm{kpc}$ and $0.47$ orbits at $1.5\ \mathrm{kpc}$. The turbulent structures, however, turn over much faster than the disk rotates: the crossing time is about $4\ \mathrm{Myr}$ at $\ell = 100\ \mathrm{pc}$ and about $7\ \mathrm{Myr}$ at $200\ \mathrm{pc}$ (Table~\ref{tab:mk04_comparison}), so the interval spans about $2$ to $10$ times the timescales of these motions. The energy spectrum is nearly constant after about $64\ \mathrm{Myr}$ over the whole range of wavelengths (Figure~\ref{fig:espec_timeseries}(c)), as are the velocity dispersions (Section~\ref{sec:velocity}) and the mass fractions in each temperature regime (Figure~\ref{fig:temp_fractions_4_2_1}(a)). What has not reached a steady state is the scale of the dense clumps, where mass keeps accumulating and the self-gravitational binding keeps strengthening (Figures~\ref{fig:q4pc_summary}(b) and \ref{fig:q4pc_summary}(c); next item). The refined runs are short: the $1\ \mathrm{pc}$ run covers only $1.2\ \mathrm{Myr}$ after the refinement, and in this interval the work by the non-axisymmetric self-gravity and the compression part of the kinetic energy flux differ in sign from those at $4\ \mathrm{pc}$; longer runs are needed to settle their signs. In addition, the attenuation of the photoelectric heating uses the column density of the local cell, $N_{\mathrm{H}} = n_{\mathrm{H}}\Delta x$, so the thermal balance depends on the cell size; this is part of the difference among the refined runs.
\item \textbf{No star formation or stellar feedback}: Because our model includes neither gas consumption nor clump destruction by star formation, about $60\%$ of the total gas mass accumulates in dense regions supported by the Jeans floor (Section~\ref{sec:scales_convergence_summary}). The dense gas is not free of destruction: gas is continuously removed from the outer parts of the clumps (Section~\ref{sec:sources_gravity_tracers}), and the mass fraction of the gas with $n_{\mathrm{H}} \ge 10^3\ \mathrm{cm^{-3}}$ is nearly constant after about $49\ \mathrm{Myr}$ (Section~\ref{sec:evol_q}); the mass that keeps increasing is that at $n_{\mathrm{H}} \ge 10^4\ \mathrm{cm^{-3}}$, in the tail of the density PDF, whose form depends on the resolution (Section~\ref{sec:evol_multiphase}). Without vertical heating by stellar feedback, the gas disk is thin (a mass-weighted thickness of $10\text{--}15\ \mathrm{pc}$ in \texttt{R4-hi}), as \citet{SanchezSalcedo2001} predicted for models without feedback and far below the \ion{H}{1} scale heights of $100\text{--}200\ \mathrm{pc}$ observed in spiral galaxies; we regard this as a consequence of the absence of feedback, not as a property of real disks. Vertical motions nevertheless arise ($\sigma_z \simeq 9.9\ \mathrm{km\ s^{-1}}$; Section~\ref{sec:velocity}), and we have not examined how they are excited. In real galaxies, massive clouds are always present but live for only about $5\text{--}30\ \mathrm{Myr}$ \citep{SchinnererLeroy2024}, and they are dispersed by the shear on leaving the spiral arms as well as by stellar feedback \citep{Koda2009, WadaKoda2004, Koda2016}; their formation and destruction are thus in balance. Whether the destruction of the densest gas changes the turbulent velocity field at scales above about $100\ \mathrm{pc}$, and the full answer to criticism (iii) of MK04 (the clump lifetimes, the mass fraction of dense gas, and the vertical thickness), require simulations that include star formation and stellar feedback at a resolution of $1\ \mathrm{pc}$ or finer.
\item \textbf{Fixed axisymmetric external potential, uniform incident radiation field, and unmagnetized approximation}: Our model does not include gravitational torque interactions with live stellar spiral arms \citep{WadaBabaSaitoh2011, BabaSaitohWada2013} or a stellar bar, non-uniform FUV radiative transfer and long-range shielding beyond the uniform incident field $G_0 = 1$ attenuated by the local cell column density, or magnetic-field effects including magnetic stresses and magnetic pressure support. Magnetized multiphase disks will be treated in a separate paper. Observations of M51 and M83 indicate that stellar spiral arms and a bar organize the assembly and the break-up of massive molecular structures \citep{Koda2009, Koda2025}.
\item \textbf{Small number of large structures in the analysis region}: The analysis region contains only a small number of large structures. The time variation of the extraction by the gravitational stress is governed by a single structure with a mass of about $6 \times 10^7\ M_\odot$ (Section~\ref{sec:sources_stress}), and the uncertainty in its time average is set by this small number. A larger disk would reduce this uncertainty. Because the stresses and the fluxes are measured in the gas between the clumps as well as in the clumps, the whole disk has to be covered at a uniform cell size, or with only a few levels of static refinement, rather than with a mesh refined on the dense gas. A disk of radius $10\ \mathrm{kpc}$ requires about $25$ times the cells of the present runs at the same cell size; because the orbital period at its outer edge is about five times longer, following it for the same number of orbits raises the total cost to more than $100$ times that of the present runs.
\end{enumerate}

\section{Conclusions}\label{sec:conclusions}

To clarify how galactic rotation and gas self-gravity contribute to the origin and maintenance of turbulent velocity fields in galactic gas disks, we simulated the evolution of a global, self-gravitating multiphase gas disk (outer radius $2\ \mathrm{kpc}$) without star formation or stellar feedback. Using the three-dimensional Cartesian finite-volume conservative hydrodynamics code \texttt{Athena++} at spatial resolutions of $4$, $2$, and $1\ \mathrm{pc}$, combined with spatial filtering and three-dimensional Lagrangian tracer particles (Section~\ref{sec:methods}; Table~\ref{tab:models}; Figure~\ref{fig:methods_rotation_profile}), we answered the seven questions posed in Section~\ref{sec:intro_approach} as follows. Below, rates of energy and stress transfer are expressed relative to the rotational kinetic energy of the gas in the analysis region per mass-weighted mean orbital period, $E_{\mathrm{rot}}/T_{\mathrm{orb}}$ (Section~\ref{sec:scales_bidirectional}); detailed values in physical units ($\dot{E}_0$) are given in each section. The signs follow one convention throughout. A positive extraction rate or a positive work means that energy is added to the non-circular motions. A positive (downward) flux of kinetic energy means a transfer from larger to smaller scales. A positive (upward) stress supply means that the motions below the filter width add positive Reynolds stress to the larger scales. Negative values mean the reverse.

\begin{enumerate}
\item \textbf{Maintenance of multiphase structure and non-circular motions}: Even without stellar feedback, thermal and gravitational instabilities spontaneously produce a three-dimensional multiphase disk in which supersonic, predominantly in-plane non-circular motions ($\sigma_R \simeq 21\ \mathrm{km\ s^{-1}}$, $\sigma_z \simeq 10\ \mathrm{km\ s^{-1}}$) persist for tens of Myr (Sections~\ref{sec:evolution} and \ref{sec:velocity}; Figures~\ref{fig:evol4pc_T}--\ref{fig:phase_diagram_3d_1pc}). Although the disk is globally stable in the annular average ($Q_{\mathrm{eff}} > 1$), roughly half or more of the gas mass resides in locally unstable $200\ \mathrm{pc}$ patches with $Q_p < 1$ (Figures~\ref{fig:q4pc_evolution} and \ref{fig:q4pc_summary}), confirming in three dimensions the coexistence of global quasi-steady stability and local instability found in earlier two-dimensional studies \citep{WadaNorman1999, WadaMeurerNorman2002}. The mass fractions across the thermal regimes and in dense gas ($n_{\mathrm{H}} \ge 10^3\ \mathrm{cm^{-3}}$) settle into a quasi-steady state (Figures~\ref{fig:q4pc_summary}(b) and \ref{fig:temp_fractions_4_2_1}), whereas mass continues to accumulate slowly in the densest clumps ($n_{\mathrm{H}} \ge 10^4\ \mathrm{cm^{-3}}$; Section~\ref{sec:disc_limitations}). Photoelectric and cosmic-ray heating maintain the two-phase thermal balance, but their combined rate is only about $5\%$ of $E_{\mathrm{rot}}/T_{\mathrm{orb}}$ and they do not prevent the decay of the turbulence in the control run (Section~\ref{sec:sources_heating}).
\item \textbf{Velocity spectrum}: At $1\ \mathrm{pc}$ resolution, the energy spectrum of the residual in-plane velocity follows an approximate power law from $\lambda \simeq 1000\ \mathrm{pc}$ down to $50\ \mathrm{pc}$ with a slope close to $-1.2$ (Section~\ref{sec:velocity}; Figure~\ref{fig:espec_4_2_1}). Refining the grid spacing from $4$ to $2$ and $1\ \mathrm{pc}$ gives spectra of similar shape at $100\text{--}1000\ \mathrm{pc}$ and extends the power law toward shorter wavelengths, showing that the steepening below $\sim 60\ \mathrm{pc}$ at $4\ \mathrm{pc}$ resolution is numerical (Figures~\ref{fig:espec_4_2_1}(a) and \ref{fig:espec_4_2_1}(b)). Although compressive modes grow first and receive nearly all of the direct large-scale gravitational work, solenoidal modes develop as spiral wakes and clumps form and account for about $60\%$ of the power of the mass-weighted vertical mean in-plane velocity at intermediate wavelengths ($\lambda = 20\text{--}100\ \mathrm{pc}$, in \texttt{R2}; Figure~\ref{fig:espec_4_2_1}(d)).
\item \textbf{The stress that extracts energy from shear}: Energy is extracted from galactic differential rotation by the fluid Reynolds stress rather than by the gravitational stress (Sections~\ref{sec:sources_stress} and \ref{sec:sources_production}; Figures~\ref{fig:stress_and_shear} and \ref{fig:stress_map}). The Reynolds stress extracts rotational energy at a rate of about $8\%$ of $E_{\mathrm{rot}}/T_{\mathrm{orb}}$ in the main analysis interval of the $4\ \mathrm{pc}$ run and about $15\%$ in the later outputs at $1\ \mathrm{pc}$; at the same time the rates at $2$ and $1\ \mathrm{pc}$ agree, so the difference reflects the growth of the rate with time rather than the cell size (Section~\ref{sec:scales_convergence_summary}), whereas the extraction by the gravitational stress changes sign with time and its time average is consistent with zero (Figure~\ref{fig:stress_and_shear}(a)). Locally, the gravitational stress is as large as the Reynolds stress; it extracts no net energy not because it is small but because, in a disk that fast cooling has fragmented into compact clumps, its sign differs from clump to clump, so that positive and negative regions cancel over the disk and in time (Figure~\ref{fig:stress_map}). This cancellation appears only when the whole disk, with its nonlinear clumpy structure, is followed: a local box that contains a few clumps, or a linear spiral wave, tends to give a stress of one sign. This differs from slowly cooling single-phase disks, in which the gravitational stress of spiral waves dominates (Section~\ref{sec:disc_models}), although we have not varied the cooling time to isolate its effect. In contrast, the Reynolds stress remains positive at almost all radii and times. The azimuthal-to-radial velocity dispersion ratio stays above the epicyclic threshold, $\sigma_\phi^2/\sigma_R^2 > \kappa^2/(4\Omega^2)$, across almost the entire disk, so that the rotational-shear production is positive, $P_{\mathrm{rot}} > 0$; we interpret this as the result of gravitational scattering by non-axisymmetric clumps and spiral arms, which is consistent with the decay in the control run (Section~\ref{sec:sources_production}; Figure~\ref{fig:stress_and_shear}(c)). Thus, although the net positive gravitational stress required by criticism (i) of MK04 does not emerge in a fragmented multiphase disk, the fluid Reynolds stress takes over that role.
\item \textbf{Direct work by non-axisymmetric self-gravity}: At $4\ \mathrm{pc}$ resolution, the non-axisymmetric self-gravity does positive net work on the large-scale ($> 200\ \mathrm{pc}$) non-circular flow, at about $20\%$ of $E_{\mathrm{rot}}/T_{\mathrm{orb}}$ ($23\%$ in the reference run and $14\%$ in the long run), while the gas keeps condensing into clumps and filaments (Section~\ref{sec:sources_gravity}; Figure~\ref{fig:s1_vs_s3a_gravity}(a)). Like the gravitational stress (item 3), however, this net work is a small residual of locally large contributions of both signs from different places in the disk: in the refined runs it is only $5\text{--}15\%$ of the sum of their absolute values. The net approaches zero at the end of the long run and is negative in the first $1.2\ \mathrm{Myr}$ after the refinement to $1\ \mathrm{pc}$; its sign depends on the region, the time interval, and the filter width over which it is averaged, and it is not established by the present runs (Sections~\ref{sec:sources_gravity} and \ref{sec:scales_convergence_summary}). This cancellation can be seen only in a global calculation that contains many clumps. Whether the positive work persists in a steady state is a question for models with star formation. When the self-gravity is replaced by its fixed axisymmetric component, the turbulent kinetic energy decays with a decay time of about $11\ \mathrm{Myr}$ and the production of Reynolds stress turns negative, although the self-gravitational confinement of the clumps is lost at the same time (Figure~\ref{fig:s1_vs_s3a_gravity}(b)). Tracer particles show that the self-gravity does positive work on the gas outside the clumps and that most of the gas that leaves the dense gas returns to it quickly (Section~\ref{sec:sources_gravity_tracers}; Figure~\ref{fig:tracers3d_expb}).
\item \textbf{Transport between scales}: Across the filter width $\ell = 200\ \mathrm{pc}$, kinetic energy and Reynolds stress are transferred in opposite directions (Section~\ref{sec:scales_bidirectional}; Figures~\ref{fig:scale_work_stress} and \ref{fig:spectrum_bidirectional_flow}). The shear part of the kinetic energy flux is downward at all three resolutions, at a few percent of $E_{\mathrm{rot}}/T_{\mathrm{orb}}$. At $4\ \mathrm{pc}$ the total flux is also downward, at $9\text{--}13\%$ of $E_{\mathrm{rot}}/T_{\mathrm{orb}}$ (\texttt{R4} and \texttt{R4-hi}), but about $80\%$ of it is the compression part, which, like the gravitational work (item 4), changes sign shortly after the refinement to $1\ \mathrm{pc}$: there the total flux is upward ($\Pi_{200} = -0.96 \pm 0.04\,\dot{E}_0$) while its shear part remains downward (Section~\ref{sec:scales_convergence_summary}). In the opposite direction, the motions below $200\ \mathrm{pc}$, where about $88\%$ of the Reynolds stress is produced by rotation and shear in \texttt{R4-hi}, add positive Reynolds stress to the larger scales ($\mathcal{F}_{\mathrm{up},200} > 0$) at about $40\%$ of $E_{\mathrm{rot}}/T_{\mathrm{orb}}$ (Figure~\ref{fig:scale_work_stress}(b)). The flux and the supply are different terms in separate evolution equations, so the upward supply of stress is not an inverse energy cascade. The Reynolds stress is not conserved across scales, and we have not measured the corresponding loss term at the small scales; how each transfer shapes the spectrum is not tested here.
\item \textbf{Numerical constraints}: Regarding criticism (iii) of MK04 on artificial grid-scale pressure support, the Jeans floor affects the magnitudes of the stress-budget terms but not their signs or qualitative balance (Section~\ref{sec:scales_convergence_summary}, Appendix~\ref{app:jeans}; Table~\ref{tab:app_jeans_stress}). Inside the dense clumps, apparent gravitational work cancels against the negative work of the pressure gradient, so clump interiors are not a net source of energy. Excluding the dense cells ($n_{\mathrm{H}} \ge 10^4\ \mathrm{cm^{-3}}$) reduces the upward stress supply by about two thirds (to about $14\%$ of $E_{\mathrm{rot}}/T_{\mathrm{orb}}$), indicating that dense clumps carry a large share of its amplitude; the remainder is positive at $4\ \mathrm{pc}$ but decreases with the cell size and is slightly negative at $1\ \mathrm{pc}$. The signs of the main terms of the Reynolds stress budget and the form of their balance are the same at $4$, $2$, and $1\ \mathrm{pc}$, and so are the extraction from the shear by the Reynolds stress and the shear part of the kinetic energy flux; the rates shown in Figures~\ref{fig:scale_work_stress} and \ref{fig:spectrum_bidirectional_flow} and in Table~\ref{tab:mk04_comparison} are values at $4\ \mathrm{pc}$ resolution. The compression part of the flux and the work by the non-axisymmetric self-gravity, in contrast, change sign in the first $1.2\ \mathrm{Myr}$ after the refinement to $1\ \mathrm{pc}$, when the floor-supported massive complexes expand. Because both are small residuals of contributions of opposite sign (item 4), this change does not by itself indicate a different local behavior; whether their signs at $4\ \mathrm{pc}$ hold at higher resolution requires longer runs at $1\ \mathrm{pc}$.
\item \textbf{The MK04 dissipation-rate expression}: At $4\ \mathrm{pc}$ resolution, the downward kinetic energy flux $\Pi_\ell^{\mathrm{patch}}$ increases roughly in inverse proportion to the filter width $\ell$, rising by an order of magnitude from about $4\%$ of $E_{\mathrm{rot}}/T_{\mathrm{orb}}$ at $\ell = 420\ \mathrm{pc}$ to about $44\%$ at $\ell = 50\ \mathrm{pc}$ (Section~\ref{sec:scales_mk04_failure}; Table~\ref{tab:mk04_comparison}). Because self-gravity does positive work on the flow in every scale range measured, the turbulence is driven across a broad hierarchy of scales and cannot be characterized by a single driving scale $L_d$. Conventional estimates based on Equation~(\ref{eq:mk04_diss}) exceed the measured flux by roughly an order of magnitude because they pair the total velocity dispersion across all scales with a single assumed length ($L_d = 100\ \mathrm{pc}$). When evaluated scale by scale using the velocity $u_\ell$ of motions below $\ell$, Equation~(\ref{eq:mk04_diss}) agrees with the measured cross-scale energy flux within a factor of $2\text{--}3$ at $\ell \le 100\ \mathrm{pc}$, and the energy turnover time is within a few local crossing times $\ell/u_\ell$ (note that our measurement quantifies cross-scale kinetic energy transfer rather than thermal dissipation itself).
\end{enumerate}

In addition to the answers above, two points bear on the use of these results.

\begin{itemize}
\item \textbf{Observational test}: Because self-gravity and shear drive motions mainly in the disk plane, the velocity dispersion is anisotropic ($\sigma_z/\sigma_R \simeq 0.5$ for all the gas), which can be tested by comparing cold-gas line widths between nearly face-on and inclined outer disks with low star formation rates (Section~\ref{sec:disc_mw_extrapolation}).
\item \textbf{Scope of the model}: The model omits star formation and stellar feedback, so the gas disk remains thin and dense gas keeps accumulating (items 1 and 6); it also uses a fixed axisymmetric external potential in place of a live stellar disk (the other part of criticism (iii) of MK04; Section~\ref{sec:disc_models}), a uniform radiation field, and no magnetic field (Section~\ref{sec:disc_limitations}).
\end{itemize}

The present work is the three-dimensional continuation of a series of two-dimensional studies \citep{WadaNorman1999, WadaSpaansKim2000, WadaMeurerNorman2002}, in which molecular clouds and low-density cavities are different phases of one continuous turbulent structure. It provides the physical basis of that picture, namely the energy sources and the transfers across scales that maintain the structure. This supports the view that galactic dynamics drives the evolution of molecular gas \citep{Koda2009, Koda2016, Koda2023, Koda2025}; its role relative to stellar feedback \citep[e.g.,][]{SchinnererLeroy2024} can now be examined with models that include feedback, magnetic fields, and a live stellar disk.

\begin{acknowledgments}
We thank Jin Koda for helpful comments from an observational perspective. We are grateful to the \texttt{Athena++} development team, and in particular to Shinsuke Takasao and Kengo Tomida, for developing the code on which this work is based and for their support. This work was supported by JSPS KAKENHI Grant Number JP25H00671. Numerical computations were carried out on the Cray \texttt{XD2000} at the Center for Computational Astrophysics, National Astronomical Observatory of Japan, and on the supercomputer system \texttt{Genkai} at the Research Institute for Information Technology, Kyushu University.

\textit{AI disclosure statement.} Claude (Anthropic; Claude Fable 5.2 and Opus 5.5), Gemini (Google; Gemini 4 Argon and Carbon), and Codex (OpenAI; GPT6.2 Astra) were used to translate the author's original Japanese manuscript into English, to improve the language, to draft parts of the text, to prepare the configuration files of \texttt{Athena++}, to write the scripts for the analysis and the figures, and to check the cited references against the original papers. Responsibility for the final manuscript lies entirely with the author.
\end{acknowledgments}

\software{\texttt{Athena++} \citep[v24.0;][]{Stone2020, TomidaStone2023}}

\appendix
\restartappendixnumbering

\section{Grid-Scale Jeans-Floor Checks}\label{app:jeans}\label{app:jeans_cancellation}\label{app:jeans_convergence}

\textbf{Gravitational and pressure work inside the clumps.}
The sum of cell-centered $\rho\,\bm{v}\cdot\bm{g}_{\mathrm{sg}}$ does not agree with the gravitational work computed from the mass fluxes across the cell interfaces. The former is $+75\,\dot{E}_0$ in the time average of \texttt{R4} and $+89\,\dot{E}_0$ in that of \texttt{R4-hi}, whereas the rate of decrease of the self-gravitational binding energy, $-\mathrm{d}(E_{\mathrm{axi}}+E_{\mathrm{non}})/\mathrm{d}t$, is $+2.8\,\dot{E}_0$. Most of this difference arises in high-density regions, where it cancels against the negative work done by the pressure gradient at the same locations. In the internal diagnostic record of the solver as well, the work computed from the interface mass fluxes agrees with the change in binding energy to within $0.3\%$. In addition, in the box-integrated time-series record of \texttt{R4-hi}, heat injection by the Jeans floor and other floors is $+31\,\dot{E}_0$ and the net radiative energy change is $-35\,\dot{E}_0$, so the two nearly balance.

\textbf{Stress budget excluding dense cells.}
Setting the contribution of cells with $n_{\mathrm{H}} \ge 10^4\ \mathrm{cm^{-3}}$ to zero, we repeated the vertical integration and the spatial smoothing (Table~\ref{tab:app_jeans_stress}). This is a post-processing diagnostic rather than a simulation run without the floor. The dense cells are removed before the filtering, and the filtered products are not additive; the difference between the values with and without the dense cells is therefore not exactly the contribution of the clumps.

\textbf{Comparison across resolutions.}
Table~\ref{tab:app_jeans_stress} lists the averages over the four synchronized output pairs of \texttt{R2} and \texttt{R4-sync} ($t = 77.51\text{--}78.89\ \mathrm{Myr}$; the final pair at $78.89\ \mathrm{Myr}$ is a synchronized output matched to the time at which \texttt{R1} was refined from \texttt{R2}).
In the three outputs of \texttt{R1}, the upward stress supply, the pressure-gradient term, and the term of the non-axisymmetric self-gravity are $+4.2 \pm 0.2$, $+1.7 \pm 0.1$, and $-5.4 \pm 0.9\,\dot{E}_0$, that is, $0.96$, $0.98$, and $0.87$ times the values in \texttt{R2}. When we average the $1\ \mathrm{pc}$ data onto $4\ \mathrm{pc}$ cells before the measurement, the upward stress supply decreases to $0.81$ times its value, but it remains above that of the $4\ \mathrm{pc}$ run; both the resolution of the measurement and the difference in the flow contribute. The likely reason for the growth from $4$ to $2\ \mathrm{pc}$ is that these terms are dominated by the dense clumps, whose internal structure is set by the length of the Jeans floor, which is proportional to the cell size. The outputs of \texttt{R1} are later than those of \texttt{R2} by $0.6\text{--}1.2\ \mathrm{Myr}$, and the upward stress supply in \texttt{R1} is still decreasing over the three outputs ($4.6$, $4.1$, and $3.9\,\dot{E}_0$).

\textbf{Kinetic energy flux and gravitational work across resolutions.}
The surroundings of the six most massive complexes are the regions within $240\ \mathrm{pc}$ of the six highest maxima of the surface density smoothed over $200\ \mathrm{pc}$. The compression part of the flux and the work done by the non-axisymmetric self-gravity are both dominated by the compressive motions: at every cell size, almost all of the work is done on the compressive component of the velocity field. The two most massive complexes have masses of $4$ and $6\times 10^7\ M_\odot$ within $150\ \mathrm{pc}$; their positions and masses are the same at the three cell sizes, and their dynamical time, $(r^3/GM)^{1/2}$, is about $4\ \mathrm{Myr}$. Without them the flux is positive in all three outputs of \texttt{R1} ($+0.30 \pm 0.04\,\dot{E}_0$), but the compression part and the work are consistent with zero ($-0.24 \pm 0.10$ and $-0.05 \pm 0.52\,\dot{E}_0$) and are still decreasing over the three outputs. The control run supports the same reading of the compression part: when the confinement of the clumps is removed in \texttt{R4-axi}, the compression part becomes negative while the shear part stays positive (Section~\ref{sec:scales_bidirectional}).

\begin{deluxetable*}{>{\raggedright\arraybackslash}p{0.20\textwidth}cccccccc}[htbp]
\tabletypesize{\scriptsize}
\setlength{\tabcolsep}{3.4pt}
\tablecaption{Main Terms of the Reynolds Stress Budget at $\ell = 200\ \mathrm{pc}$ (Upward Denotes Supply from Small to Large Scales; Equation~(\ref{eq:upward_stress_supply})), the Extraction from the Shear by the Two Stresses, and the Downward Kinetic Energy Flux, Its Compression and Shear Parts, and the Work Done by the Non-Axisymmetric Self-Gravity: Dependence on Dense-Cell Masking and Spatial Resolution (in Units of $\dot{E}_0$)\label{tab:app_jeans_stress}}
\tablewidth{\textwidth}
\tablehead{
  \colhead{Term} &
  \colhead{\texttt{R4-hi} all cells} &
  \colhead{\texttt{R4-hi} excl.\ dense} &
  \colhead{\texttt{R4} main interval} &
  \colhead{\texttt{R4-sync}} &
  \colhead{\texttt{R2}} &
  \colhead{\texttt{R2} / \texttt{R4-sync}} &
  \colhead{\texttt{R1}} &
  \colhead{\texttt{R1} / \texttt{R2}}
}
\startdata
Upward stress supply $\mathcal{F}_{\mathrm{up},200}$ & $+5.31 \pm 0.15$ & $+1.92 \pm 0.10$ & $+3.4 \pm 0.9$ & $+2.49$ & $+4.38$ & $1.76$ & $+4.19 \pm 0.19$ & $0.96$ \\
Pressure-gradient term & $+2.07 \pm 0.11$ & $+0.14 \pm 0.01$ & $+1.6 \pm 0.4$ & $+1.33$ & $+1.78$ & $1.34$ & $+1.74 \pm 0.09$ & $0.98$ \\
Non-axisymmetric self-gravity term & $-7.30 \pm 0.16$ & $-3.03 \pm 0.22$ & $-5.4 \pm 1.4$ & $-3.64$ & $-6.17$ & $1.70$ & $-5.40 \pm 0.95$ & $0.87$ \\
Extraction from the shear by the Reynolds stress $\dot{E}_{\mathrm{rot}}^{\mathrm{Reyn}}$ & $+0.94 \pm 0.32$ & \nodata & $+1.05 \pm 0.26$ & $+1.38 \pm 0.09$ & $+1.57 \pm 0.27$ & $1.14$ & $+2.00 \pm 0.08$ & $1.27$ \\
Extraction by the gravitational stress $\dot{E}_{\mathrm{rot}}^{\mathrm{grav}}$ & $-0.09 \pm 0.11$ & \nodata & $-0.12 \pm 0.18$ & $-0.22 \pm 0.12$ & $-0.20 \pm 0.22$ & \nodata & $-0.03 \pm 0.24$ & \nodata \\
Downward kinetic energy flux $\Pi_{200}$ & $+1.77 \pm 0.81$ & $+0.85 \pm 0.37$ & $+1.19 \pm 0.21$ & $+1.34 \pm 0.20$ & $+0.93 \pm 0.62$ & \nodata & $-0.96 \pm 0.04$ & \nodata \\
Compression part $\Pi^{\mathrm{comp}}_{200}$ & $+1.45 \pm 0.56$ & \nodata & $+1.00 \pm 0.19$ & $+0.95 \pm 0.17$ & $+0.49 \pm 0.60$ & \nodata & $-1.63 \pm 0.05$ & \nodata \\
Shear part $\Pi^{\mathrm{shear}}_{200}$ & $+0.32 \pm 0.25$ & \nodata & $+0.19 \pm 0.04$ & $+0.39 \pm 0.06$ & $+0.44 \pm 0.05$ & \nodata & $+0.67 \pm 0.09$ & \nodata \\
Work by non-axisymmetric self-gravity $W_{\mathrm{flow,non}}$ & $+3.07 \pm 0.75$ & $+1.28 \pm 0.14$ & $+1.87 \pm 0.41$ & $+1.79 \pm 0.27$ & $+0.84 \pm 1.00$ & \nodata & $-2.35 \pm 0.45$ & \nodata \\
\hangindent=1em\quad Sum over places with positive work & $+6.15 \pm 0.43$ & \nodata & $+4.4 \pm 1.2$ & $+6.92 \pm 0.29$ & $+8.73 \pm 0.67$ & \nodata & $+8.50 \pm 0.62$ & \nodata \\
\hangindent=1em\quad Sum over places with negative work & $-3.08 \pm 0.32$ & \nodata & $-2.6 \pm 1.2$ & $-5.14 \pm 0.07$ & $-7.89 \pm 0.34$ & \nodata & $-10.86 \pm 0.16$ & \nodata \\
\enddata
\tablecomments{The analysis region is $300 \le R < 1800\ \mathrm{pc}$ and $|z| < 256\ \mathrm{pc}$ (rotation-curve smoothing width $100\ \mathrm{pc}$). Values for \texttt{R4-hi} are averages over the inner 13 outputs ($t = 65.9\text{--}68.8\ \mathrm{Myr}$; errors are autocorrelation-corrected SE; ``excl.\ dense'' recomputes the integrals after setting cells with $n_{\mathrm{H}} \ge 10^4\ \mathrm{cm^{-3}}$ to zero), those for \texttt{R4} are averages over the main analysis interval ($t = 41.0\text{--}82.0\ \mathrm{Myr}$, 21 outputs), and those for \texttt{R4-sync} and \texttt{R2} are all-cell averages over the four synchronized pairs ($t = 77.51\text{--}78.89\ \mathrm{Myr}$). Values for \texttt{R1} are averages over three outputs ($t = 79.48$, $79.87$, and $80.13\ \mathrm{Myr}$; $0.59\text{--}1.24\ \mathrm{Myr}$ after the refinement to $1\ \mathrm{pc}$), which are later than the synchronized pairs; the ratio \texttt{R1} / \texttt{R2} therefore compares different times. The compression and shear parts of the flux, $\Pi^{\mathrm{comp}}_{200}$ and $\Pi^{\mathrm{shear}}_{200}$, are defined in Equation~(\ref{eq:pi_comp_shear}), and $W_{\mathrm{flow,non}}$ is the work done by the non-axisymmetric self-gravity on the flow smoothed over $200\ \mathrm{pc}$ (Section~\ref{sec:sources_gravity}). In the last four rows, the values for \texttt{R4-sync} and \texttt{R2} are averages over the four synchronized pairs and those for \texttt{R1} are averages over the three outputs; the ratios are not given, because these quantities change sign, and the two parts of the flux were not measured with the dense cells excluded. The two extraction rates are the volume integrals of Equation~(\ref{eq:rot_extraction_stress}) (Section~\ref{sec:sources_stress}); for \texttt{R4-hi} they are averages over $t = 65.7\text{--}69.1\ \mathrm{Myr}$. Differences between \texttt{R4-hi} and \texttt{R4-sync}, both at $4\ \mathrm{pc}$ resolution, reflect the different time windows and numbers of outputs (the output-to-output standard deviation of the upward stress supply across the 21 outputs of \texttt{R4} in the main analysis interval is $1.8\,\dot{E}_0$). Here $\Pi_{200}$ is measured with the integral over annuli; the corresponding values measured with the sum over patches, $\Pi_{200}^{\mathrm{patch}}$, are $1.7 \pm 0.8$ for \texttt{R4-hi} and $1.1 \pm 0.2$ for \texttt{R4} (Table~\ref{tab:mk04_comparison}). The two sums of $W_{\mathrm{flow,non}}$ are taken over the $4\ \mathrm{pc}$ pixels of the smoothed field in which the work is positive and negative, respectively; in \texttt{R4} both sums grow during the main analysis interval (Section~\ref{sec:sources_gravity}), which is why their errors are large. With a filter width $\ell = 800\ \mathrm{pc}$, $W_{\mathrm{flow,non}}$ is $+0.21 \pm 0.02$, $+0.17 \pm 0.07$, and $-0.06 \pm 0.05$ in \texttt{R4-sync}, \texttt{R2}, and \texttt{R1}.}
\end{deluxetable*}

\section{Formulation of Spatial Filtering and Local Affine Velocity Subtraction}\label{app:filtering}
\setcounter{table}{0}

\subsection{Gaussian Favre Spatial Filtering and Multiscale Budget Table}\label{app:filtering_favre}

We use the coarse-graining approach with density-weighted (Favre) filtering that is standard in the analysis of compressible turbulence \citep{Favre1969, Germano1992, Aluie2011, Aluie2012}, and apply it to the vertically integrated fields. Projecting the slab $|z| < 256\ \mathrm{pc}$ onto a horizontal grid of spacing $4\ \mathrm{pc}$ gives the gas surface density $\Sigma(\bm{x}_{\mathrm{h}}, t)$ (the same quantity as $\Sigma_{\mathrm{gas}}$ in the main text; the subscript is omitted in the filtered quantities), the mass-weighted vertical mean in-plane velocity $\bm{v}_{\mathrm{col}}(\bm{x}_{\mathrm{h}}, t)$, and the vertically integrated in-plane pressure $P_{\mathrm{2D}}(\bm{x}_{\mathrm{h}}, t)$. Subtracting only the $100\ \mathrm{pc}$-smoothed annular-mean rotation velocity $\bm{r}(R, t) \equiv V_{\mathrm{rot}}(R, t)\bm{e}_\phi$ defines the non-circular velocity $\bm{u} \equiv \bm{v}_{\mathrm{col}} - \bm{r}$. Here $\bm{x}_{\mathrm{h}} \equiv (x, y)$ is the in-plane position and $\nabla_{\mathrm{h}} \equiv (\partial_x, \partial_y)$ is the in-plane differential operator. Using a two-dimensional Gaussian kernel $G_\ell$ with standard deviation $\sigma_G = \ell/\sqrt{12}$ truncated at radius $4\sigma_G$, we define the convolution $\overline{f}_\ell = G_\ell * f$, the Favre-filtered field $\tilde{f}_\ell \equiv \overline{\Sigma f}_\ell/\bar{\Sigma}_\ell$, and $\tilde{\bm{U}}_\ell \equiv \tilde{\bm{u}}_\ell$, $\tilde{\bm{V}}_\ell \equiv \tilde{\bm{v}}_{\mathrm{col},\ell}$, and $\tilde{\bm{r}}_\ell$ (in component notation we write $v_j \equiv v_{\mathrm{col},j}$, $r_i$, and $\tilde{r}_{\ell,i}$, with summation over repeated in-plane indices $i, j \in \{x, y\}$). The conservative evolution equation for the coarse-grained non-circular kinetic energy surface density $\widetilde{E}_\ell \equiv \frac{1}{2}\bar{\Sigma}_\ell|\tilde{\bm{U}}_\ell|^2$ at filter width $\ell$ and the downward kinetic energy flux $\Pi_\ell$ ($\Pi_\ell > 0$ denotes transport from large to small scales) are then given by
\begin{align}
\frac{\partial \widetilde{E}_\ell}{\partial t}
&= -\nabla_{\mathrm{h}}\cdot\left(\widetilde{E}_\ell \tilde{\bm{V}}_\ell + \bar{\Sigma}_\ell \tilde{\bm{\tau}}_\ell \cdot \tilde{\bm{U}}_\ell + \bm{\chi}_\ell \cdot \tilde{\bm{U}}_\ell + \bar{P}_{\mathrm{2D},\ell} \tilde{\bm{U}}_\ell\right) \nonumber\\
&\quad -\Pi_\ell + \bar{P}_{\mathrm{2D},\ell} \nabla_{\mathrm{h}}\cdot\tilde{\bm{U}}_\ell + \bar{\Sigma}_\ell \tilde{\bm{U}}_\ell \cdot \tilde{\bm{g}}_{\mathrm{non},\ell} + \mathcal{S}_{\mathrm{rot},\ell} + \mathcal{S}_{\mathrm{axi},\ell} + \mathcal{C}_{\mathrm{rot},\ell},
\label{eq:app_coarse_ke}
\end{align}
\begin{equation}
\tilde{\tau}_{\ell,ij} \equiv \widetilde{(u_i u_j)}_\ell - \tilde{U}_{\ell,i}\tilde{U}_{\ell,j}, \qquad
\Pi_\ell(\bm{x}_{\mathrm{h}}, t) \equiv -\bar{\Sigma}_\ell \tilde{\tau}_{\ell,ij} \frac{\partial \tilde{U}_{\ell,i}}{\partial x_j}.
\label{eq:app_pi_ell}
\end{equation}
Because the vertically integrated field is not a closed two-dimensional fluid, momentum fluxes due to variations of the velocity with height at the same horizontal position (in-plane stresses from vertical variations of the velocity), as well as fluxes of mass, momentum, and energy across the upper and lower boundaries $|z| = 256\ \mathrm{pc}$ and vertical pressure dilatation, are not separated explicitly in this projected two-dimensional budget equation and are included in the residual of Table~\ref{tab:app_multiscale_budget}(A). Here $\Pi_\ell$ is the flux among non-circular motions evaluated from the non-circular velocity covariance $\tilde{\tau}_{\ell,ij}$ and the coarse-grained non-circular velocity gradient $\partial_j \tilde{U}_{\ell,i}$; because it is separated from the product with the rotation-velocity gradient, $-\bar{\Sigma}_\ell\tilde{\tau}_{\ell,ij}\partial_j r_i$, it vanishes identically for pure circular rotation ($\bm{u} = \bm{0}$) and for uniform translation. In a compressible flow, kinetic energy is transferred across scales by two processes, the deformation work, which has the form of $\Pi_\ell$, and the baropycnal work, $\Lambda_\ell = \bar{\rho}_\ell^{-1}\nabla\bar{P}_\ell\cdot(\overline{\rho\bm{u}}_\ell - \bar{\rho}_\ell\bar{\bm{u}}_\ell)$, whereas the pressure dilatation $\bar{P}_\ell\nabla\cdot\bar{\bm{u}}_\ell$ converts large-scale kinetic energy into internal energy \citep[their Equations (6)--(8)]{Aluie2012}. In Equation~(\ref{eq:app_coarse_ke}), the pressure enters through $\bar{P}_{\mathrm{2D},\ell}\nabla_{\mathrm{h}}\cdot\tilde{\bm{U}}_\ell$ (the in-plane pressure work in Table~\ref{tab:app_multiscale_budget}(A), $-0.58 \pm 0.17\,\dot{E}_0$ at $\ell = 200\ \mathrm{pc}$). Because the dilatation is taken here with the Favre-filtered velocity, this term is the counterpart, in our vertically integrated budget, of the pressure dilatation minus the baropycnal work, apart from a spatial transport term; we do not separate the two. Throughout this paper, the downward flux of kinetic energy means the deformation work $\Pi_\ell$ on the non-circular motions alone. In addition, $\chi_{\ell,ij} \equiv \overline{\Sigma u_i r_j}_\ell - \bar{\Sigma}_\ell \tilde{U}_{\ell,i}\tilde{r}_{\ell,j}$ is the rotation--residual cross stress, and $\mathcal{S}_{\mathrm{rot},\ell} \equiv -\bar{\Sigma}_\ell \tilde{U}_{\ell,i}\tilde{U}_{\ell,j}\partial_j r_i$ is the direct extraction at large scales. Each smoothed gravitational acceleration component is defined by applying spatial smoothing to the vertically integrated force density $\bm{F}_a \equiv \int_{|z|<256\ \mathrm{pc}} \rho\bm{g}_a\,\mathrm{d}z$ ($a \in \{\mathrm{non},\,\mathrm{axi},\,\mathrm{ext},\,\mathrm{sg}\}$) as $\tilde{\bm{g}}_{a,\ell} \equiv \overline{\bm{F}_a}_\ell/\bar{\Sigma}_\ell$ (in the numerical budget evaluation, the non-axisymmetric and axisymmetric parts are summed together as the total self-gravitational work $\bar{\Sigma}_\ell\tilde{\bm{U}}_\ell\cdot\tilde{\bm{g}}_{\mathrm{sg},\ell}$). The remaining terms $\mathcal{S}_{\mathrm{axi},\ell}$ and $\mathcal{C}_{\mathrm{rot},\ell}$ are given by
\begin{align}
\mathcal{S}_{\mathrm{axi},\ell} &\equiv
\bar{\Sigma}_\ell \tilde{\bm{U}}_\ell \cdot \tilde{\bm{g}}_{\mathrm{ext},\ell}
+ \bar{\Sigma}_\ell \tilde{\bm{U}}_\ell \cdot \tilde{\bm{g}}_{\mathrm{axi},\ell}
- \bar{\Sigma}_\ell \tilde{U}_{\ell,i}\, r_j \partial_j r_i,
\label{eq:app_s_axi} \\
\mathcal{C}_{\mathrm{rot},\ell} &\equiv
\chi_{\ell,ij}\partial_j \tilde{U}_{\ell,i}
+ \left[-\tilde{U}_{\ell,i}\,\overline{(\Sigma v_j \partial_j r_i)}_\ell - \mathcal{S}_{\mathrm{rot},\ell} + \bar{\Sigma}_\ell \tilde{U}_{\ell,i}\, r_j \partial_j r_i\right]
- \tilde{U}_{\ell,i}\,\overline{(\Sigma\,\partial_t r_i)}_\ell.
\label{eq:app_c_rot}
\end{align}
The first and third terms of Equation~(\ref{eq:app_s_axi}) correspond to the work by external gravity and the centrifugal term in Table~\ref{tab:app_multiscale_budget}(A), while the terms of Equation~(\ref{eq:app_c_rot}) (cross-stress production, finite-width kernel commutator of the rotation gradient, and $\partial_t V_{\mathrm{rot}}$ correction) together with the boundary flux of Equation~(\ref{eq:app_coarse_ke}) correspond to the boundary fluxes and mixing corrections. Note that the second term of Equation~(\ref{eq:app_s_axi}) (the axisymmetric self-gravity part) is combined with the non-axisymmetric part under ``Work by self-gravity (total)'' in Table~\ref{tab:app_multiscale_budget}(A). Meanwhile, the evolution equation for the coarse-grained Reynolds stress carried by the same coarse-grained non-circular velocity $\tilde{\bm{U}}_\ell$ is
\begin{align}
\frac{\partial}{\partial t}\left(\bar{\Sigma}_\ell \tilde{U}_{\ell,R}\tilde{U}_{\ell,\phi}\right)
&= -\nabla_{\mathrm{h}}\cdot\left(\bar{\Sigma}_\ell \tilde{\bm{V}}_\ell \tilde{U}_{\ell,R}\tilde{U}_{\ell,\phi}\right) \nonumber\\
&\quad - \tilde{U}_{\ell,R}\left(\nabla_{\mathrm{h}}\cdot\left(\bar{\Sigma}_\ell\tilde{\bm{\mathcal{T}}}_\ell\right)\right)_\phi
- \tilde{U}_{\ell,\phi}\left(\nabla_{\mathrm{h}}\cdot\left(\bar{\Sigma}_\ell\tilde{\bm{\mathcal{T}}}_\ell\right)\right)_R \nonumber\\
&\quad + \bar{\Sigma}_\ell\left[2\Omega \tilde{U}_{\ell,\phi}^2 - \frac{\kappa^2}{2\Omega}\tilde{U}_{\ell,R}^2\right]
+ \bar{\Sigma}_\ell\left(\tilde{U}_{\ell,R}\tilde{g}_{\mathrm{non},\ell,\phi} + \tilde{U}_{\ell,\phi}\tilde{g}_{\mathrm{non},\ell,R}\right) \nonumber\\
&\quad - \left(\tilde{U}_{\ell,R}\nabla_\phi \bar{P}_{\mathrm{2D},\ell} + \tilde{U}_{\ell,\phi}\nabla_R \bar{P}_{\mathrm{2D},\ell}\right) + \mathcal{R}_{\mathrm{ext+axi},\ell},
\label{eq:app_reynolds_budget}
\end{align}
where the two terms in the second line of the right-hand side give the upward stress supply from small scales, $\mathcal{F}_{\mathrm{up},\ell}$ (Equation~(\ref{eq:upward_stress_supply})), and the first term in the third line is the rotational-shear production $P_{\mathrm{rot},\ell}$, which is positive when $\tilde{U}_{\ell,\phi}^2/\tilde{U}_{\ell,R}^2 > \kappa^2/(4\Omega^2)$. The subfilter stress in Equation~(\ref{eq:app_reynolds_budget}) is not $\tilde{\bm{\tau}}_\ell$ of Equation~(\ref{eq:app_pi_ell}). It is computed from the vertically integrated momentum flux of the full velocity $\bm{v}$, before the rotation is subtracted,
\begin{equation}
\bar{\Sigma}_\ell\tilde{\mathcal{T}}_{\ell,ij} \equiv \overline{\left(\int_{|z|<256\ \mathrm{pc}} \rho\,v_i v_j\,\mathrm{d}z\right)}_\ell - \bar{\Sigma}_\ell\tilde{V}_{\ell,i}\tilde{V}_{\ell,j},
\label{eq:app_stress_full}
\end{equation}
and therefore contains, in addition to the covariance of the vertically averaged velocity, the variation of the velocity with height at the same horizontal position and a part that arises from smoothing the mean rotation. In \texttt{R4-hi} at $\ell = 200\ \mathrm{pc}$, these two parts contribute $+0.65 \pm 0.06$ and $+0.32 \pm 0.03\,\dot{E}_0$ to $\mathcal{F}_{\mathrm{up},200} = +5.31 \pm 0.15\,\dot{E}_0$; they are included in that term and are not part of the residual of Table~\ref{tab:app_multiscale_budget}(B). The last term $\mathcal{R}_{\mathrm{ext+axi},\ell}$ collects external gravity, axisymmetric self-gravity and centrifugal force, time variation of the rotation curve, cylindrical-coordinate curvature, and vertical boundary fluxes (top-minus-bottom differences $J \equiv [\rho v_z]_{-z_0}^{+z_0}$ and $J_i \equiv [\rho v_i v_z]_{-z_0}^{+z_0}$ at $z_0 = 256\ \mathrm{pc}$):
\begin{align}
\mathcal{R}_{\mathrm{ext+axi},\ell} &\equiv
\bar{\Sigma}_\ell\left(\tilde{U}_{\ell,\phi}\tilde{g}_{\mathrm{ext},\ell,R} + \tilde{U}_{\ell,R}\tilde{g}_{\mathrm{ext},\ell,\phi}\right) \nonumber\\
&\quad + \left[\bar{\Sigma}_\ell\left(\tilde{U}_{\ell,\phi}\tilde{g}_{\mathrm{axi},\ell,R} + \tilde{U}_{\ell,R}\tilde{g}_{\mathrm{axi},\ell,\phi}\right) + \bar{\Sigma}_\ell\tilde{U}_{\ell,\phi}\frac{V_{\mathrm{rot}}^2}{R}\right] \nonumber\\
&\quad - \bar{\Sigma}_\ell\tilde{U}_{\ell,R}\partial_t V_{\mathrm{rot}}
+ \bar{\Sigma}_\ell\frac{\tilde{U}_{\ell,\phi}^3 - \tilde{U}_{\ell,R}^2\tilde{U}_{\ell,\phi}}{R}
+ \left(\tilde{U}_{\ell,R}\tilde{V}_{\ell,\phi}\bar{J}_\ell - \tilde{U}_{\ell,\phi}\bar{J}_{\ell,R} - \tilde{U}_{\ell,R}\bar{J}_{\ell,\phi}\right).
\label{eq:app_r_ext_axi}
\end{align}
Its first term corresponds to the external-gravity term in Table~\ref{tab:app_multiscale_budget}(B), and the sum of the remaining four terms corresponds to time variation of rotation, axisymmetric self-gravity, curvature, etc. Here the tensor divergence is evaluated in Cartesian coordinates as $\partial_j(\bar{\Sigma}_\ell\tilde{\mathcal{T}}_{\ell,ij})$ and then projected onto the radial and azimuthal unit vectors to obtain $(\ )_R$ and $(\ )_\phi$, and $\nabla_R$ and $\nabla_\phi$ denote the radial and azimuthal components of $\nabla_{\mathrm{h}}$. Statistics for the 15-output reference run \texttt{R4-hi} are evaluated uniformly over the inner 13 outputs, $t = 65.9\text{--}68.8\ \mathrm{Myr}$, where central-difference time derivatives are defined (the comparison with the MK04 estimate in Section~\ref{sec:scales_mk04_failure} uses the mean of all 15 outputs); standard errors are computed as $\mathrm{SE} = s/\sqrt{N_{\mathrm{eff}}}$ from the sample standard deviation $s$ and the effective sample size $N_{\mathrm{eff}} = \mathrm{clip}(N/[1 + 2\sum_{k=1}^{k_{\max}}\hat{\rho}(k)],\,1,\,N)$, summed up to the lag $k_{\max}$ immediately preceding the first non-positive sample autocorrelation $\hat{\rho}(k)$. Table~\ref{tab:app_multiscale_budget} presents all measured terms and the budget closure tests.

\begin{deluxetable*}{>{\raggedright\arraybackslash}p{0.62\textwidth}r}[htbp]
\tabletypesize{\scriptsize}
\setlength{\tabcolsep}{6pt}
\tablecaption{Closure Test of the Coarse-Grained Kinetic Energy Equation (Equation~(\ref{eq:app_coarse_ke})) and Coarse-Grained Reynolds Stress Equation (Equation~(\ref{eq:app_reynolds_budget})) at Filter Width $\ell = 200\ \mathrm{pc}$: All Right-Hand-Side Terms and Time Derivatives (Inner 13 Outputs of \texttt{R4-hi}, $300 \le R < 1800\ \mathrm{pc}$, $|z| < 256\ \mathrm{pc}$; in Units of $\dot{E}_0 = 6.44\times 10^{39}\ \mathrm{erg\ s^{-1}}$, Errors Are Autocorrelation-Corrected $\mathrm{SE}$)\label{tab:app_multiscale_budget}}
\tablewidth{\textwidth}
\tablehead{
  \colhead{Term} &
  \colhead{Value}
}
\startdata
\multicolumn{2}{>{\raggedright\arraybackslash}p{0.82\textwidth}}{\textbf{(A) Coarse-grained kinetic energy equation (Equation~(\ref{eq:app_coarse_ke}))}} \\
\hangindent=1em\quad Work by self-gravity (total, $\bar{\Sigma}_\ell\tilde{\bm{U}}_\ell\cdot\tilde{\bm{g}}_{\mathrm{sg},\ell}$) & $+2.28 \pm 0.83$ \\
\hangindent=1em\quad Centrifugal term (third term of Equation~(\ref{eq:app_s_axi})) & $+2.01 \pm 0.21$ \\
\hangindent=1em\quad Direct extraction at large scales, $\mathcal{S}_{\mathrm{rot},200}$ & $+0.33 \pm 0.08$ \\
\hangindent=1em\quad Cross-scale flux, $-\Pi_{200}$ & $-1.77 \pm 0.81$ \\
\hangindent=1em\quad Work by external gravity (first term of Equation~(\ref{eq:app_s_axi})) & $-1.48 \pm 0.17$ \\
\hangindent=1em\quad In-plane pressure work & $-0.58 \pm 0.17$ \\
\hangindent=1em\quad Boundary fluxes and mixing corrections (Equation~(\ref{eq:app_c_rot}) and boundary fluxes) & $-0.12$ \\
\hangindent=1em\quad Sum of right-hand side & $+0.67 \pm 0.23$ \\
\hangindent=1em\quad Time derivative & $+0.58 \pm 0.33$ \\
\hangindent=1em\quad Residual (time derivative $-$ sum of right-hand side) & $-0.09 \pm 0.13$ \\
\hangindent=1em\quad Sum of absolute values of right-hand side (residual ratio) & $8.8 \pm 2.0$ ($1.0\%$; $2.1\%$ per output) \\
\hline
\multicolumn{2}{>{\raggedright\arraybackslash}p{0.82\textwidth}}{\textbf{(B) Coarse-grained Reynolds stress equation (Equation~(\ref{eq:app_reynolds_budget}))}} \\
\hangindent=1em\quad Upward stress supply from small scales, $\mathcal{F}_{\mathrm{up},200}$ & $+5.31 \pm 0.15$ \\
\hangindent=1em\quad In-plane pressure-gradient term & $+2.07 \pm 0.11$ \\
\hangindent=1em\quad Large-scale rotational-shear production, $P_{\mathrm{rot},>200}$ & $+1.28 \pm 0.06$ \\
\hangindent=1em\quad Non-axisymmetric self-gravity term & $-7.30 \pm 0.16$ \\
\hangindent=1em\quad External-gravity term (first term of Equation~(\ref{eq:app_r_ext_axi})) & $-0.79 \pm 0.10$ \\
\hangindent=1em\quad Time variation of rotation, axisymmetric self-gravity, curvature, etc.\ (terms 2--5 of Equation~(\ref{eq:app_r_ext_axi})) & $+0.23$ \\
\hangindent=1em\quad Sum of right-hand side & $+0.80 \pm 0.21$ \\
\hangindent=1em\quad Boundary transport & $-0.02 \pm 0.01$ \\
\hangindent=1em\quad Time derivative & $+0.60 \pm 0.20$ \\
\hangindent=1em\quad Residual (time derivative $+$ boundary transport $-$ sum of right-hand side) & $-0.22 \pm 0.02$ \\
\hangindent=1em\quad Sum of absolute values of right-hand side (residual ratio) & $17.1$ ($1.3\%$) \\
\enddata
\tablecomments{The residual is evaluated as ``time derivative $-$ sum of right-hand side'' for the kinetic energy equation (A), and as ``time derivative $+$ boundary transport $-$ sum of right-hand side'' for the Reynolds stress equation (B), following the definition in the analysis code. The boundary transport in (B) is the advective transport of the large-scale stress across the inner and outer edges of the annulus (the first term on the right-hand side of Equation~(\ref{eq:app_reynolds_budget})). The part of $\mathcal{F}_{\mathrm{up},200}$ that is a transport across the same edges, $+0.06 \pm 0.03$, is included in the row of $\mathcal{F}_{\mathrm{up},200}$; the remaining part, inside the annulus, is $+5.26 \pm 0.14$. That row uses the stress of Equation~(\ref{eq:app_stress_full}) and includes $+0.65 \pm 0.06$ from the variation of the velocity with height at the same position and $+0.32 \pm 0.03$ from the smoothing of the mean rotation. Here $-\Pi_{200}$ is the value measured with the integral over annuli; the corresponding downward flux measured with the sum over patches is $\Pi_{200}^{\mathrm{patch}} = +1.7 \pm 0.8$ (Table~\ref{tab:mk04_comparison}). The sum of absolute values of the right-hand side is computed from the individual terms before grouping into the rows shown, and the residual ratio in parentheses is $|\text{mean residual}|/(\text{mean sum of absolute values})$ (for (A), $2.1\%$ per output is the time average of the per-output ratio $|\text{residual}|/\sum|\text{RHS}|$).}
\end{deluxetable*}

\subsection{Three-Dimensional Local Linear-Flow Subtraction in Patches and Residual Kinetic Energy}\label{app:filtering_patches}\label{sec:evol_3dvel}

To separate local residual motions from large-scale spiral-arm streaming and background linear shear, we partition the main analysis region (including half-side shifts) into cubic patches $\mathcal{P}$ of side $L = 200\ \mathrm{pc}$. Around the center of mass $\bm{x}_c$ and center-of-mass velocity $\bm{v}_0$ of each patch, we subtract a mass-weighted least-squares linear velocity field $\bm{v}_{\mathrm{lin}}(\bm{x}) = \bm{v}_0 + \bm{A}(\bm{x} - \bm{x}_c)$, where $\bm{A}$ is a $3\times 3$ velocity-gradient matrix, and sum the intra-patch residual kinetic energy from the cell residuals $\delta\bm{u}_k = \bm{v}_k - \bm{v}_{\mathrm{lin}}(\bm{x}_k)$ ($k$ indexes the cells in $\mathcal{P}$). This decomposition shows that, of the non-circular kinetic energy obtained after subtracting only the annular-mean rotation, $54.0\%$ belongs to translational and linear-shear flows on scales above $200\ \mathrm{pc}$ and the remaining $46.0\%$ belongs to local residual motions within the patches.

\bibliography{references}

\begin{thebibliography}{}
\expandafter\ifx\csname natexlab\endcsname\relax\def\natexlab#1{#1}\fi
\providecommand{\url}[1]{\href{#1}{#1}}
\providecommand{\dodoi}[1]{doi:~\href{http://doi.org/#1}{\nolinkurl{#1}}}
\providecommand{\doeprint}[1]{\href{http://ascl.net/#1}{\nolinkurl{http://ascl.net/#1}}}
\providecommand{\doarXiv}[1]{\href{https://arxiv.org/abs/#1}{\nolinkurl{https://arxiv.org/abs/#1}}}

\bibitem[{O. Agertz {et~al.}(2009)Agertz, Lake, Teyssier, Moore, Mayer, \&
  Romeo}]{Agertz2009}
Agertz, O., Lake, G., Teyssier, R., {et~al.} 2009, \bibinfo{title}{{Large-scale
  galactic turbulence: can self-gravity drive the observed H I velocity
  dispersions?},} \mnras, 392, 294

\bibitem[{H. Aluie(2011)Aluie}]{Aluie2011}
Aluie, H. 2011, \bibinfo{title}{{Compressible Turbulence: The Cascade and its
  Locality},} \prl, 106, 174502

\bibitem[{H. Aluie {et~al.}(2012)Aluie, Li, \& Li}]{Aluie2012}
Aluie, H., Li, S., \& Li, H. 2012, \bibinfo{title}{{Conservative Cascade of
  Kinetic Energy in Compressible Turbulence},} \apjl, 751, L29

\bibitem[{J. Baba {et~al.}(2013)Baba, Saitoh, \& Wada}]{BabaSaitohWada2013}
Baba, J., Saitoh, T.~R., \& Wada, K. 2013, \bibinfo{title}{{Dynamics of
  Non-steady Spiral Arms in Disk Galaxies},} \apj, 763, 46

\bibitem[{S.~A. Balbus \& J.~F. Hawley(1997)Balbus \&
  Hawley}]{BalbusHawley1997}
Balbus, S.~A., \& Hawley, J.~F. 1997, \bibinfo{title}{{Instability, Turbulence,
  and Enhanced Transport in Accretion Disks},} in ASP Conf. Ser., Vol. 121, IAU
  Colloq. 163, Accretion Phenomena and Related Outflows, ed. D.~T.
  Wickramasinghe, G.~V. Bicknell, \& L.~Ferrario (San Francisco, CA: ASP), 90

\bibitem[{S.~A. Balbus {et~al.}(1996)Balbus, Hawley, \&
  Stone}]{BalbusHawleyStone1996}
Balbus, S.~A., Hawley, J.~F., \& Stone, J.~M. 1996, \bibinfo{title}{{Nonlinear
  Stability, Hydrodynamical Turbulence, and Transport in Disks},} \apj, 467, 76

\bibitem[{J.~R. Beattie {et~al.}(2025)Beattie, Federrath, Klessen, Cielo, \&
  Bhattacharjee}]{Beattie2025}
Beattie, J.~R., Federrath, C., Klessen, R.~S., Cielo, S., \& Bhattacharjee, A.
  2025, \bibinfo{title}{{The spectrum of magnetized turbulence in the
  interstellar medium},} Nature Astronomy, 9, 1195

\bibitem[{W. B{\'e}thune {et~al.}(2021)B{\'e}thune, Latter, \&
  Kley}]{BethuneLatterKley2021}
B{\'e}thune, W., Latter, H., \& Kley, W. 2021, \bibinfo{title}{{Spiral
  structures in gravito-turbulent gaseous disks},} \aap, 650, A49

\bibitem[{F. Bournaud {et~al.}(2010)Bournaud, Elmegreen, Teyssier, Block, \&
  Puerari}]{Bournaud2010}
Bournaud, F., Elmegreen, B.~G., Teyssier, R., Block, D.~L., \& Puerari, I.
  2010, \bibinfo{title}{{ISM properties in hydrodynamic galaxy simulations:
  turbulence cascades, cloud formation, role of gravity and feedback},} \mnras,
  409, 1088

\bibitem[{N. Brucy {et~al.}(2020)Brucy, Hennebelle, Bournaud, \&
  Colling}]{Brucy2020}
Brucy, N., Hennebelle, P., Bournaud, F., \& Colling, C. 2020,
  \bibinfo{title}{{Large-scale turbulent driving regulates star formation in
  high-redshift gas-rich galaxies},} \apjl, 896, L34

\bibitem[{N. Brucy {et~al.}(2023)Brucy, Hennebelle, Colman, \&
  Iteanu}]{Brucy2023}
Brucy, N., Hennebelle, P., Colman, T., \& Iteanu, S. 2023,
  \bibinfo{title}{{Large-scale turbulent driving regulates star formation in
  high-redshift gas-rich galaxies -- II. Influence of the magnetic field and
  the turbulent compressive fraction},} \aap, 675, A144

\bibitem[{D. Dutta~Chowdhury {et~al.}(2025)Dutta~Chowdhury, Dekel, Mandelker,
  Ginzburg, \& Genzel}]{DuttaChowdhury2025}
Dutta~Chowdhury, D., Dekel, A., Mandelker, N., Ginzburg, O., \& Genzel, R.
  2025, \bibinfo{title}{{Radial transport in high-redshift disk galaxies
  dominated by inflowing streams},} \aap, 704, A1

\bibitem[{B.~G. Elmegreen \& J. Scalo(2004)Elmegreen \&
  Scalo}]{ElmegreenScalo2004}
Elmegreen, B.~G., \& Scalo, J. 2004, \bibinfo{title}{{Interstellar Turbulence
  I: Observations and Processes},} \araa, 42, 211

\bibitem[{A. Favre(1969)Favre}]{Favre1969}
Favre, A. 1969, \bibinfo{title}{{Statistical Equations of Turbulent Gases},} in
  Problems of Hydrodynamics and Continuum Mechanics, ed. M.~A. Lavrentev
  (Philadelphia, PA: SIAM), 231

\bibitem[{C. Federrath(2013)Federrath}]{Federrath2013}
Federrath, C. 2013, \bibinfo{title}{{On the universality of supersonic
  turbulence},} \mnras, 436, 1245

\bibitem[{J. Fensch {et~al.}(2023)Fensch, Bournaud, Brucy, Dubois, Hennebelle,
  \& Rosdahl}]{Fensch2023}
Fensch, J., Bournaud, F., Brucy, N., {et~al.} 2023, \bibinfo{title}{{Universal
  gravity-driven isothermal turbulence cascade in disk galaxies},} \aap, 672,
  A193

\bibitem[{G.~B. Field(1965)Field}]{Field1965}
Field, G.~B. 1965, \bibinfo{title}{{Thermal Instability},} \apj, 142, 531

\bibitem[{R.~C. Fleck(1981)Fleck}]{Fleck1981}
Fleck, R.~C. 1981, \bibinfo{title}{{On the generation and maintenance of
  turbulence in the interstellar medium},} \apjl, 246, L151

\bibitem[{J.~C. Forbes {et~al.}(2014)Forbes, Krumholz, Burkert, \&
  Dekel}]{Forbes2014}
Forbes, J.~C., Krumholz, M.~R., Burkert, A., \& Dekel, A. 2014,
  \bibinfo{title}{{Balance among gravitational instability, star formation and
  accretion determines the structure and evolution of disc galaxies},} \mnras,
  438, 1552

\bibitem[{C.~F. Gammie(2001)Gammie}]{Gammie2001}
Gammie, C.~F. 2001, \bibinfo{title}{{Nonlinear Outcome of Gravitational
  Instability in Cooling, Gaseous Disks},} \apj, 553, 174

\bibitem[{C.~F. Gammie {et~al.}(1991)Gammie, Ostriker, \&
  Jog}]{GammieOstrikerJog1991}
Gammie, C.~F., Ostriker, J.~P., \& Jog, C.~J. 1991, \bibinfo{title}{{The
  velocity dispersion of giant molecular clouds. II. Mathematical and numerical
  refinements},} \apj, 378, 565

\bibitem[{S. Genel {et~al.}(2013)Genel, Vogelsberger, Nelson, Sijacki,
  Springel, \& Hernquist}]{Genel2013}
Genel, S., Vogelsberger, M., Nelson, D., {et~al.} 2013,
  \bibinfo{title}{{Following the flow: tracer particles in astrophysical fluid
  simulations},} \mnras, 435, 1426, \dodoi{10.1093/mnras/stt1383}

\bibitem[{M. Germano(1992)Germano}]{Germano1992}
Germano, M. 1992, \bibinfo{title}{{Turbulence: the filtering approach},}
  Journal of Fluid Mechanics, 238, 325

\bibitem[{M. Girard {et~al.}(2021)Girard, Fisher, Bolatto, Abraham, Bassett,
  Glazebrook, Herrera-Camus, Jimenez-Andrade, Lenki{\'c}, \&
  Obreschkow}]{Girard2021}
Girard, M., Fisher, D.~B., Bolatto, A.~D., {et~al.} 2021,
  \bibinfo{title}{{Systematic Difference between Ionized and Molecular Gas
  Velocity Dispersions in $z \sim 1\text{--}2$ Disks and Local Analogs},} \apj,
  909, 12

\bibitem[{N.~J. Goldbaum {et~al.}(2015)Goldbaum, Krumholz, \&
  Forbes}]{Goldbaum2015}
Goldbaum, N.~J., Krumholz, M.~R., \& Forbes, J.~C. 2015, \bibinfo{title}{{Mass
  Transport and Turbulence in Gravitationally Unstable Disk Galaxies. I. The
  Case of Pure Self-Gravity},} \apj, 814, 131

\bibitem[{N.~J. Goldbaum {et~al.}(2016)Goldbaum, Krumholz, \&
  Forbes}]{Goldbaum2016}
Goldbaum, N.~J., Krumholz, M.~R., \& Forbes, J.~C. 2016, \bibinfo{title}{{Mass
  Transport and Turbulence in Gravitationally Unstable Disk Galaxies. II. The
  Effects of Star Formation Feedback},} \apj, 827, 28

\bibitem[{J.~F. Hawley {et~al.}(1999)Hawley, Balbus, \&
  Winters}]{HawleyBalbusWinters1999}
Hawley, J.~F., Balbus, S.~A., \& Winters, W.~F. 1999, \bibinfo{title}{{Local
  Hydrodynamic Stability of Accretion Disks},} \apj, 518, 394,
  \dodoi{10.1086/307282}

\bibitem[{C.~J. Jog \& J.~P. Ostriker(1988)Jog \& Ostriker}]{JogOstriker1988}
Jog, C.~J., \& Ostriker, J.~P. 1988, \bibinfo{title}{{The velocity dispersion
  of the giant molecular clouds: a viscous origin},} \apj, 328, 404

\bibitem[{M.~K.~R. Joung \& M.-M. Mac~Low(2006)Joung \&
  Mac~Low}]{JoungMacLow2006}
Joung, M. K.~R., \& Mac~Low, M.-M. 2006, \bibinfo{title}{{Turbulent Structure
  of a Stratified Supernova-Driven Interstellar Medium},} \apj, 653, 1266

\bibitem[{C.-G. Kim \& E.~C. Ostriker(2015)Kim \& Ostriker}]{KimOstriker2015}
Kim, C.-G., \& Ostriker, E.~C. 2015, \bibinfo{title}{{Vertical Equilibrium,
  Energetics, and Star Formation Rates in Magnetized Galactic Disks Regulated
  by Momentum Feedback from Supernovae},} \apj, 815, 67

\bibitem[{W.-T. Kim \& E.~C. Ostriker(2007)Kim \& Ostriker}]{KimOstriker2007}
Kim, W.-T., \& Ostriker, E.~C. 2007, \bibinfo{title}{{Gravitational Runaway and
  Turbulence Driving in Star-Gas Galactic Disks},} \apj, 660, 1232

\bibitem[{E.~W. Koch {et~al.}(2018)Koch, Rosolowsky, Lockman, Kepley, Leroy,
  Schruba, Braine, Dalcanton, Johnson, \& Stanimirovi{\'c}}]{Koch2018}
Koch, E.~W., Rosolowsky, E.~W., Lockman, F.~J., {et~al.} 2018,
  \bibinfo{title}{{Kinematics of the Atomic ISM in M33 on 80 pc Scales},}
  \mnras, 479, 2505

\bibitem[{J. Koda {et~al.}(2025)Koda, Egusa, Hirota, Lee, Sawada, \&
  Maeda}]{Koda2025}
Koda, J., Egusa, F., Hirota, A., {et~al.} 2025, \bibinfo{title}{{Dynamically
  Driven Evolution of Molecular Gas in the Barred Spiral Galaxy M83 Traced by
  CO J = 2--1/1--0 Line Ratio Variations},} \apj, 986, 29

\bibitem[{J. Koda {et~al.}(2023)Koda, Hirota, Egusa, {et~al.}}]{Koda2023}
Koda, J., Hirota, A., Egusa, F., {et~al.} 2023, \bibinfo{title}{{Diverse
  Molecular Structures across the Whole Star-forming Disk of M83: High-fidelity
  Imaging at 40 pc Resolution},} \apj, 949, 108

\bibitem[{J. Koda {et~al.}(2016)Koda, Scoville, \& Heyer}]{Koda2016}
Koda, J., Scoville, N., \& Heyer, M. 2016, \bibinfo{title}{{Evolution of
  Molecular and Atomic Gas Phases in the Milky Way},} \apj, 823, 76

\bibitem[{J. Koda {et~al.}(2009)Koda, Scoville, Sawada, {et~al.}}]{Koda2009}
Koda, J., Scoville, N., Sawada, T., {et~al.} 2009, \bibinfo{title}{{Dynamically
  Driven Evolution of the Interstellar Medium in M51},} \apjl, 700, L132

\bibitem[{H. Koyama \& S. Inutsuka(2002)Koyama \&
  Inutsuka}]{KoyamaInutsuka2002}
Koyama, H., \& Inutsuka, S. 2002, \bibinfo{title}{{An Origin of Supersonic
  Motions in Interstellar Clouds},} \apjl, 564, L97

\bibitem[{M.~R. Krumholz \& A. Burkert(2010)Krumholz \&
  Burkert}]{KrumholzBurkert2010}
Krumholz, M.~R., \& Burkert, A. 2010, \bibinfo{title}{{On the Dynamics and
  Evolution of Gravitational Instability-Dominated Disks},} \apj, 724, 895

\bibitem[{M.~R. Krumholz {et~al.}(2018)Krumholz, Burkhart, Forbes, \&
  Crocker}]{Krumholz2018}
Krumholz, M.~R., Burkhart, B., Forbes, J.~C., \& Crocker, R.~M. 2018,
  \bibinfo{title}{{A unified model for galactic discs: star formation,
  turbulence driving, and mass transport},} \mnras, 477, 2716

\bibitem[{D. Lynden-Bell \& A.~J. Kalnajs(1972)Lynden-Bell \&
  Kalnajs}]{LyndenBellKalnajs1972}
Lynden-Bell, D., \& Kalnajs, A.~J. 1972, \bibinfo{title}{{On the generating
  mechanism of spiral structure},} \mnras, 157, 1

\bibitem[{M.-M. Mac~Low(1999)Mac~Low}]{MacLow1999}
Mac~Low, M.-M. 1999, \bibinfo{title}{{The Energy Dissipation Rate of
  Supersonic, Magnetohydrodynamic Turbulence in Molecular Clouds},} \apj, 524,
  169

\bibitem[{M.-M. Mac~Low \& R.~S. Klessen(2004)Mac~Low \&
  Klessen}]{MacLowKlessen2004}
Mac~Low, M.-M., \& Klessen, R.~S. 2004, \bibinfo{title}{{Control of star
  formation by supersonic turbulence},} Reviews of Modern Physics, 76, 125

\bibitem[{M.-M. Mac~Low {et~al.}(1998)Mac~Low, Klessen, Burkert, \&
  Smith}]{MacLow1998}
Mac~Low, M.-M., Klessen, R.~S., Burkert, A., \& Smith, M.~D. 1998,
  \bibinfo{title}{{Kinetic Energy Decay Rates of Supersonic and
  Super-Alfv{\'e}nic Turbulence in Star-Forming Clouds},} \prl, 80, 2754

\bibitem[{C.~F. McKee \& J.~P. Ostriker(1977)McKee \&
  Ostriker}]{McKeeOstriker1977}
McKee, C.~F., \& Ostriker, J.~P. 1977, \bibinfo{title}{{A theory of the
  interstellar medium: three components regulated by supernova explosions in an
  inhomogeneous substrate},} \apj, 218, 148

\bibitem[{A. Riols {et~al.}(2017)Riols, Latter, \& Paardekooper}]{Riols2017}
Riols, A., Latter, H., \& Paardekooper, S.-J. 2017,
  \bibinfo{title}{{Gravito-turbulence and the excitation of small-scale
  parametric instability in astrophysical discs},} \mnras, 471, 317

\bibitem[{F. Rizzo {et~al.}(2024)Rizzo, Bacchini, Kohandel, Di~Mascolo,
  Fraternali, Roman-Oliveira, Zanella, Popping, Valentino, Magdis, \&
  Whitaker}]{Rizzo2024}
Rizzo, F., Bacchini, C., Kohandel, M., {et~al.} 2024, \bibinfo{title}{{The
  ALMA-ALPAKA survey. II. Evolution of turbulence in galaxy disks across cosmic
  time: difference between cold and warm gas},} \aap, 689, A273

\bibitem[{F.~J.
  S{\'a}nchez-Salcedo(2001)S{\'a}nchez-Salcedo}]{SanchezSalcedo2001}
S{\'a}nchez-Salcedo, F.~J. 2001, \bibinfo{title}{{On the Formation of Giant
  Holes in the Interstellar Medium by Disk Instabilities},} \apj, 563, 867

\bibitem[{E. Schinnerer \& A.~K. Leroy(2024)Schinnerer \&
  Leroy}]{SchinnererLeroy2024}
Schinnerer, E., \& Leroy, A.~K. 2024, \bibinfo{title}{{Molecular Gas and the
  Star-Formation Process on Cloud Scales in Nearby Galaxies},} \araa, 62, 369

\bibitem[{J.~A. Sellwood \& S.~A. Balbus(1999)Sellwood \&
  Balbus}]{SellwoodBalbus1999}
Sellwood, J.~A., \& Balbus, S.~A. 1999, \bibinfo{title}{{Differential Rotation
  and Turbulence in Extended H I Disks},} \apj, 511, 660

\bibitem[{J.-M. Shi \& E. Chiang(2014)Shi \& Chiang}]{ShiChiang2014}
Shi, J.-M., \& Chiang, E. 2014, \bibinfo{title}{{Gravito-turbulent Disks in
  Three Dimensions: Turbulent Velocities Versus Depth},} \apj, 789, 34

\bibitem[{J.~M. Stone {et~al.}(1998)Stone, Ostriker, \&
  Gammie}]{StoneOstrikerGammie1998}
Stone, J.~M., Ostriker, E.~C., \& Gammie, C.~F. 1998,
  \bibinfo{title}{{Dissipation in Compressible Magnetohydrodynamic
  Turbulence},} \apjl, 508, L99

\bibitem[{J.~M. Stone {et~al.}(2020)Stone, Tomida, White, \&
  Felker}]{Stone2020}
Stone, J.~M., Tomida, K., White, C.~J., \& Felker, K.~G. 2020,
  \bibinfo{title}{{The Athena++ Adaptive Mesh Refinement Framework: Design and
  Magnetohydrodynamic Solvers},} \apjs, 249, 4

\bibitem[{D. Tamburro {et~al.}(2009)Tamburro, Rix, Leroy, Mac~Low, Walter,
  Kennicutt, Brinks, \& de~Blok}]{Tamburro2009}
Tamburro, D., Rix, H.-W., Leroy, A.~K., {et~al.} 2009, \bibinfo{title}{{What is
  Driving the H I Velocity Dispersion?},} \aj, 137, 4424

\bibitem[{K. Tomida \& J.~M. Stone(2023)Tomida \& Stone}]{TomidaStone2023}
Tomida, K., \& Stone, J.~M. 2023, \bibinfo{title}{{The Athena++ Adaptive Mesh
  Refinement Framework: Multigrid Solvers for Self-Gravity},} \apjs, 266, 7

\bibitem[{A. Toomre(1964)Toomre}]{Toomre1964}
Toomre, A. 1964, \bibinfo{title}{{On the gravitational stability of a disk of
  stars},} \apj, 139, 1217

\bibitem[{J.~K. Truelove {et~al.}(1997)Truelove, Klein, McKee, Holliman,
  Howell, \& Greenough}]{Truelove1997}
Truelove, J.~K., Klein, R.~I., McKee, C.~F., {et~al.} 1997,
  \bibinfo{title}{{The Jeans condition: a new constraint on spatial resolution
  in simulations of isothermal self-gravitational hydrodynamics},} \apjl, 489,
  L179

\bibitem[{D. Utomo {et~al.}(2019)Utomo, Blitz, \& Falgarone}]{Utomo2019}
Utomo, D., Blitz, L., \& Falgarone, E. 2019, \bibinfo{title}{{The Origin of
  Interstellar Turbulence in M33},} \apj, 871, 17

\bibitem[{K. Wada {et~al.}(2011)Wada, Baba, \& Saitoh}]{WadaBabaSaitoh2011}
Wada, K., Baba, J., \& Saitoh, T.~R. 2011, \bibinfo{title}{{Interplay between
  Stellar Spirals and the Interstellar Medium in Galactic Disks},} \apj, 735,
  1, \dodoi{10.1088/0004-637X/735/1/1}

\bibitem[{K. Wada \& J. Koda(2004)Wada \& Koda}]{WadaKoda2004}
Wada, K., \& Koda, J. 2004, \bibinfo{title}{{Instabilities of spiral shocks --
  I. Onset of wiggle instability and its mechanism},} \mnras, 349, 270

\bibitem[{K. Wada {et~al.}(2002)Wada, Meurer, \& Norman}]{WadaMeurerNorman2002}
Wada, K., Meurer, G., \& Norman, C.~A. 2002, \bibinfo{title}{{Gravity-Driven
  Turbulence in Galactic Disks},} \apj, 577, 197

\bibitem[{K. Wada \& C.~A. Norman(1999)Wada \& Norman}]{WadaNorman1999}
Wada, K., \& Norman, C.~A. 1999, \bibinfo{title}{{The Global Structure and
  Evolution of a Self-Gravitating Multiphase Interstellar Medium in a Galactic
  Disk},} \apjl, 516, L13

\bibitem[{K. Wada \& C.~A. Norman(2001)Wada \& Norman}]{WadaNorman2001}
Wada, K., \& Norman, C.~A. 2001, \bibinfo{title}{{Numerical Models of the
  Multiphase Interstellar Matter with Stellar Energy Feedback on a Galactic
  Scale},} \apj, 547, 172

\bibitem[{K. Wada \& C.~A. Norman(2007)Wada \& Norman}]{WadaNorman2007}
Wada, K., \& Norman, C.~A. 2007, \bibinfo{title}{{Density Structure of the
  Interstellar Medium and the Star Formation Rate in Galactic Disks},} \apj,
  660, 276

\bibitem[{K. Wada {et~al.}(2009)Wada, Papadopoulos, \&
  Spaans}]{WadaPapadopoulosSpaans2009}
Wada, K., Papadopoulos, P.~P., \& Spaans, M. 2009, \bibinfo{title}{{Molecular
  Gas Disk Structures Around Active Galactic Nuclei},} \apj, 702, 63,
  \dodoi{10.1088/0004-637X/702/1/63}

\bibitem[{K. Wada {et~al.}(2000)Wada, Spaans, \& Kim}]{WadaSpaansKim2000}
Wada, K., Spaans, M., \& Kim, S. 2000, \bibinfo{title}{{Formation of Cavities,
  Filaments, and Clumps by the Nonlinear Development of Thermal and
  Gravitational Instabilities in the Interstellar Medium under Stellar
  Feedback},} \apj, 540, 797

\bibitem[{M.~G. Wolfire {et~al.}(1995)Wolfire, Hollenbach, McKee, Tielens, \&
  Bakes}]{Wolfire1995}
Wolfire, M.~G., Hollenbach, D., McKee, C.~F., Tielens, A. G. G.~M., \& Bakes,
  E. L.~O. 1995, \bibinfo{title}{{The neutral atomic phases of the interstellar
  medium},} \apj, 443, 152

\bibitem[{O. Zier \& V. Springel(2023)Zier \& Springel}]{ZierSpringel2023}
Zier, O., \& Springel, V. 2023, \bibinfo{title}{{Gravito-turbulence in local
  disc models with an adaptive moving mesh},} \mnras, 520, 3097

\end{thebibliography}
\bibliographystyle{aasjournalv7}

\end{document}